\documentclass[amt, manuscript]{copernicus}

\usepackage{booktabs}
\usepackage{adjustbox} 
\usepackage{bm}

\usepackage{xcolor}

\begin{document}
\nolinenumbers

\title{Design of a dedicated solar-occultation satellite for monitoring
stratospheric solid aerosol injection}

\Author[1][doron.k@stardust-initiative.com]{Doron}{Kushnir}
\Author[1][]{Amyad}{Spector}
\Author[2][]{Mark}{Schoeberl}
\Author[1][]{Yoav}{Lederer}

\affil[1]{Stardust Labs, Ness Ziona, Israel; \url{www.stardust-initiative.com}} 
\affil[2]{Science and Technology Corporation} 

\runningtitle{A solar-occultation satellite for aerosol monitoring}
\runningauthor{Kushnir}

\received{}
\pubdiscuss{}
\revised{}
\accepted{}
\published{}

\firstpage{1}

\maketitle

\begin{abstract}
Independent monitoring will be needed to detect and track stratospheric aerosol injection used in potential solar radiation management scenarios, ranging from small outdoor research experiments to sustained programs. Any monitoring program requires distinguishing injected particles from a variable sulfate aerosol background. We develop requirements for a solar-occultation instrument designed for this purpose. The instrument combines visible and near-infrared channels ($0.4$--$1.6~\mu$m) with a low-spectral-resolution spectrograph covering the mid-infrared (long-wave infrared, LWIR) region from $7.8$ to $13~\mu$m. Two spectral regions are needed because sulfate aerosol size changes mimic much of the visible signal expected from solid particles, whereas the mid-infrared lattice bands provide compositional information. Silica serves as the example material. For a reference silica layer, the modeled single-sounding three-standard-deviation mass-equivalent sensitivity is a particle number density of $\approx0.11$~cm$^{-3}$ ($\approx27$~ng\,m$^{-3}$) in a $0.5$-km shell at $20$~km, equivalent to a global burden of $\approx0.12$~Tg. A resident burden of $0.1$~Tg of silica exerts a radiative forcing of only about $-0.014$~W\,m$^{-2}$, about a thirtieth of that of the 2022 Hunga eruption, so this sensitivity detects an injection program while its climate effect is still small. This conditional result follows from a joint gas-and-aerosol retrieval using an explicit covariance model. Atmospheric Chemistry Experiment Fourier Transform Spectrometer (ACE-FTS) residual spectra support the aerosol-separation method and constrain our error estimates. The ACE-FTS full-band null threshold is $\approx0.18$~Tg in the same shell-equivalent convention, consistent with the corresponding mid-infrared-only model. These tests retain the high-resolution gas removal of ACE-FTS and do not validate the proposed instrument end-to-end. We derive requirements for an uncooled LWIR detector and examine spatial sensitivity. The design is not specific to silica. The same band contains a lattice resonance of calcite, dolomite, and alumina, with modeled sensitivities of $\approx0.2$--$0.8$~Tg. Operational monitoring also requires a calibrated false-alarm rate and adequate sampling.
\end{abstract}

\introduction
\label{sec:intro}

Independent observation would be needed to assess stratospheric aerosol injection (SAI) for solar radiation management (SRM), from a research release to a sustained program \citep{Crutzen2006,Robock2008,KravitzMacMartin2020}. The measurement must distinguish added particles from natural variability without relying on information from the injecting party. It must verify announced activities and detect unannounced ones. Independent monitoring is therefore a central element of proposed safety and governance frameworks for SRM \citep{StardustGP2026,Waxman2026,Yahav2026}. Observing a small announced research release is the same measurement as detecting an unannounced injection, so the instrument would serve research as well as verification.

Solid particles, including silica, calcite, dolomite, and alumina, have emerged as alternatives to sulfate because of their potentially more inert chemistry and the control that manufacturing offers over size \citep{Weisenstein2015,Keith2016,Lederer2026,Vattioni2025,Lostier2026}. Their microphysics and chemistry remain uncertain. Monitoring injected aerosols requires separating their signal from natural sulfate, whose abundance and size distribution vary. Balloon observations constrain the background to some extent \citep{Deshler2003}, but its state in an individual sounding must be inferred from the same measurement. We take a resident burden of $0.1$~Tg as the monitoring target, which, for the reference silica size distribution, corresponds to about $0.1$ particles per cm$^3$ at $20$~km. This burden exerts a radiative forcing of about $-0.014$~W\,m$^{-2}$ (Part~2), about one per cent of the forcing a climate-relevant program of $-1$ to $-2$~W\,m$^{-2}$ would aim for. For comparison, the 2022 Hunga eruption produced a global-mean forcing of about $-0.4$~W\,m$^{-2}$ averaged over its first two years, and its estimated surface cooling of about $0.05$~K is indistinguishable from natural variability \citep{APARC2025}. The target burden exerts about a thirtieth of that forcing. A monitor with this sensitivity therefore detects an injection program long before its climate effect becomes significant.

Solar occultation measures transmission relative to the unattenuated Sun, with a long limb path that enhances weak aerosol signals. The Stratospheric Aerosol and Gas Experiment (SAGE)~II, SAGE~III on the International Space Station (ISS), ACE-FTS and the Solar Occultation for Ice Experiment establish the technique's heritage. The SAGE~III Algorithm Theoretical Basis Document (ATBD) and mission papers document these measurements \citep{Chu1989,sage3_atbd,Bernath2005,Marshall2011}. The SAGE records underpin the Global Space-based Stratospheric Aerosol Climatology (GloSSAC), together with the Optical Spectrograph and Infrared Imaging System (OSIRIS) and the Cloud-Aerosol Lidar with Orthogonal Polarization (CALIOP) \citep{Kovilakam2020,Thomason2018}. Extinction measurements do not necessarily determine composition because changes in sulfate size can mimic the visible and near-infrared (NIR) signals from solid particles.

Earlier studies of how SAI could be observed address other tasks. \citet{Lange2025,Lange2026} compare sulfate and solid-aerosol scenarios with stratospheric variability at a single visible wavelength. \citet{Sellitto2026} examine the infrared limb-emission signal of injected sulfur dioxide, and \citet{Smith2026} consider SO$_2$ plumes and the logistics of a program. These studies concern other species, distributions, and strategies, so their detection limits are not comparable with the mass sensitivities derived here. Monitoring SO$_2$ addresses sulfur releases and complements the present measurement, which addresses solid particles. None of these studies uses mid-infrared (long-wave infrared, LWIR) spectra to separate solid particles from sulfate. ACE-FTS already identifies aerosol composition in the infrared, including volcanic ash and sulfate \citep{Lecours2026,Boone2022,Bernath2026}. What is new here is a dedicated instrument design and its sensitivity when the sulfate background is not assumed. Its amount and size distribution are fitted in each sounding together with the injected aerosol. Such a design attributes an added aerosol that is a small fraction of the natural sulfate background (Sect.~\ref{sec:problem}).

We use silica as the worked case because a measured dispersed size distribution \citep{Segev2026} and ACE-FTS spectra across its lattice band are available. The method is not tied to silica. Another solid enters only through its optical constants and density. Section~\ref{sec:problem} shows that a free sulfate background reproduces almost all of the visible/NIR signal of coarse silica. Section~\ref{sec:solution} adds a resolved mid-infrared band across the silica lattice resonance and derives the sensitivity of a joint gas and aerosol retrieval. Section~\ref{sec:demo} tests the aerosol fit on ACE-FTS spectra, and Sect.~\ref{sec:design} derives instrument requirements. Sections~\ref{sec:2d} and \ref{sec:materials} treat a realistic latitude distribution and three other solids, and Sects.~\ref{sec:discussion} and \ref{sec:conclusions} discuss limitations and conclude.

Appendices~\ref{app:notation}--\ref{app:validation} give the notation, the forward model and the visible/NIR errors, and Appendix~\ref{app:fisher} gives the aerosol-only bound and channel comparisons. Appendices~\ref{app:tracegas}--\ref{app:radiometry} treat the gas spectroscopy, the joint retrieval, the vertical resolution, and the radiometry. Appendices~\ref{app:acefloor} and \ref{app:acetests} document the ACE-FTS analysis, and Appendices~\ref{app:sensitivity}--\ref{app:spatial} document the robustness scans, the other materials, and the spatial calculations.

Companion papers address extinction-to-forcing and heating conversion (Part~2) and localized research releases, including how long an injected sulfate increment stays separable from the natural background (Part~3).
\section{The problem: a solid aerosol hidden in the sulfate background}
\label{sec:problem}

Volcanic and wildfire aerosols are routinely detected in occultation extinction spectra \citep{Knepp2022}. Detecting an injected aerosol is therefore not mainly a question of radiometric sensitivity. For the reference silica layer of Appendix~\ref{app:forward}, $0.1$~Tg adds $\approx16\,\%$ to the stratospheric aerosol optical depth (SAOD) of the calibrated background at $525$~nm, far above the few-per-cent errors of a SAGE-class instrument. The same mass is about $0.09$ particles per cm$^3$ ($\approx23$~ng\,m$^{-3}$) at $20$~km, $\approx9\,\%$ of the background particles larger than $0.15~\mu$m in radius. The difficulty is attribution. The stratosphere already carries a sulfate layer whose abundance and particle-size distribution (PSD) vary, and in the visible and NIR, a change in that PSD can reproduce most of a silica spectrum. This section describes the measurement, the sulfate background, and the resulting degeneracy. It concludes that visible/NIR channels alone provide only weak compositional separation once the background is free.

We quote sensitivities as $M_{\min}^{(3\sigma)}=3\sigma_M$. Here $M$ is the mass of the injected aerosol in Tg, retrieved as the amplitude of a prescribed solid-aerosol profile, and $\sigma_M$ is the standard deviation of its retrieved value after marginalizing over all other fitted parameters. Unless stated otherwise, masses refer to the resident burden of the reference layer of Appendix~\ref{app:forward}, and sensitivities are quoted per $0.5$-km shell at $20$~km. This shell-equivalent amplitude is not a measurement of global mass from a single occultation, which would require an assumed spatial distribution; an injection rate also requires transport and removal. The sensitivity is a measurement precision. An operational alarm level must be set higher, because a monitor that tests every sounding makes many trials (Appendix~\ref{sec:design_far}).

\subsection{The occultation measurement}
\label{sec:problem_measurement}

During a solar occultation, the instrument tracks the Sun as it sets or rises behind the limb, and successive lines of sight cross longer slant paths through denser air. Two properties make the geometry suited to an optically thin stratospheric layer. The measurement is self-calibrated, because each sample is divided by an exo-atmospheric reference recorded in the same event \citep{Chu1989,sage3_atbd}. This ratio cancels absolute calibration and slow detector degradation, while within-event gain drift remains in the error budget. The limb path also increases the detection sensitivity. The chord through a $0.5$-km layer at its own tangent altitude is about $160$~km, roughly $300$ times its vertical thickness (Appendix~\ref{app:validation}). Because each line of sight crosses every layer above its tangent point, an onion-peeling inversion recovers the vertical profile.

For the visible/NIR channels we adopt the SAGE~III/ISS Level-2 aerosol-extinction uncertainties at $20$~km, $3$--$9\,\%$ per channel on the native $0.5$-km grid \citep{sage3_l2_data,Wrana2021}. The fractional errors are held fixed across background states. Channel noise is assumed uncorrelated (Appendix~\ref{app:validation}).

The short-wavelength SAGE~III/ISS channels are dominated by Rayleigh scattering, and the mid-visible ones retain ozone Chappuis-band residuals. We therefore use three of its channels, at $448$, $756$ and $1544$~nm, which \citet{Wrana2021} use for their size retrieval (Appendix~\ref{sec:wrana_comparison}). We call them the triplet.

\subsection{The sulfate background}
\label{sec:problem_background}

The size distributions below are assumed lognormal, as in fits to balloon-borne measurements \citep{Deshler2003}, with geometric median radius $r_\mathrm{med}$ and geometric standard deviation $\sigma_\mathrm{psd}$. At tangent altitude $z$, the aerosol extinction in channel $k$ is represented by two sulfate modes and a solid component,
\begin{equation}
\alpha(z,\lambda_k)
\;=\; A_\text{f}\,
   s_k^\text{f}(r_\text{med}^\text{f},\sigma_\text{psd}^\text{f})
   \;+\; A_\text{c}\,
   s_k^\text{c}(r_\text{med}^\text{c},\sigma_\text{psd}^\text{c})
   \;+\; A_\text{sil}\, t_k \;+\; n_k.
\label{eq:fwd_4p}
\end{equation}
The index $k$ labels a spectral channel at wavelength $\lambda_k$, $\alpha(z,\lambda_k)$ (also denoted $\alpha_k$) is its measured aerosol volume-extinction coefficient, and $s_k^{\mathrm f}$ and $s_k^{\mathrm c}$ are the nominal fine- and coarse-mode sulfate spectra. The amplitudes $A_\mathrm{f}$ and $A_\mathrm{c}$ scale the fine and coarse sulfate spectra, with unity denoting the nominal background. Each mode has its own median radius and geometric width, giving six sulfate parameters. The silica amplitude $A_\mathrm{sil}$ is in Tg, its template $t_k$ is per Tg, and $n_k$ represents measurement error. These amplitudes are shared by the visible/NIR and mid-infrared parts of the joint retrieval. Equation~(\ref{eq:fwd_4p}) is written for one tangent altitude. The spectra $s_k^\mathrm{f,c}$ and $t_k$ depend on $z$ through the vertical profiles of the nominal background and of the prescribed silica layer, and the seven aerosol parameters are fitted separately at each altitude in the single-tangent analysis of this paper. Results are quoted at $z=20$~km. Appendix~\ref{app:vertical} treats a retrieval in which part of the state is shared between tangent heights.

Each component is a Mie extinction spectrum integrated over its size distribution \citep{BohrenHuffman1983}. The reference silica distribution is the measured dispersion of \citet{Segev2026}, with median radius $268$~nm and geometric width $1.31$, spread at constant mass mixing ratio between $16$ and $24$~km. Appendix~\ref{app:forward} specifies the normalization, optical constants, and reference temperatures.

We assume that neither the amplitude nor the size distribution of the sulfate is known in a given sounding, so all six sulfate parameters are free in every fit. The observations fix only the nominal state about which the analysis is linearized. That state is calibrated in the visible and in the mid-infrared. GloSSAC fixes its $525$-nm amplitude and vertical profile in the $20$--$25^\circ$N band during the quiet 2016.5--2018.5 epoch, a state between the non-volcanic baseline and the post-Pinatubo peak of a record that spans two orders of magnitude and that this band follows (Fig.~\ref{fig:glossac_saod}), and ACE-FTS spectra of the same band and epoch fix its microphysics (Sect.~\ref{sec:demo}). The background never vanishes, because sulfate is produced continuously from the photolysis of carbonyl sulfide \citep{Crutzen1976}. The result is a fine mode ($r_\mathrm{med}=60$~nm, $\sigma_\mathrm{psd}=1.6$) carrying $\approx82\,\%$ of the $525$-nm extinction and a coarse mode ($1.5~\mu$m, $\sigma_\mathrm{psd}=1.8$) carrying the remaining $\approx18\,\%$. The coarse mode is nearly independent of wavelength in the visible/NIR but matters in the mid-infrared, where the measured background carries two to three times the extinction of a single-mode comparison at the same visible anchor. Appendix~\ref{sec:calibrated_background} gives the calibration and its epoch alternatives.

\subsection{The visible/NIR degeneracy}
\label{sec:problem_degeneracy}\label{sec:rank_deficiency}\label{sec:4param_master}

The detection question is how much silica can be distinguished from the background when the sulfate amplitudes and size parameters are all free. We first answer it with an aerosol-only model, in which the trace gases are treated as removed, and each channel delivers aerosol extinction with an independent error, in a linearized Fisher-information analysis \citep{Rodgers2000}. Let $\hat{\bm t}$ be the silica extinction per Tg divided channel by channel by its measurement error, and $\hat{\bm t}_\perp$ its component orthogonal to the similarly weighted columns of the sulfate spectra and their size derivatives. The marginalized standard deviation of the fitted silica amplitude is then $\sigma_{A_\mathrm{sil}}=1/\|\hat{\bm t}_\perp\|$, with $\|\cdot\|$ the Euclidean norm. Only the part of the silica spectrum that no sulfate adjustment can reproduce counts toward detection, and a target within the span of the sulfate columns is unidentifiable. Appendix~\ref{app:fisher} gives the derivation and the rank criterion.

With the triplet, the silica amplitude is unidentifiable when all six sulfate parameters are free. Adding channels helps only slowly. An idealized set of 16 log-spaced visible/NIR channels with independent $4\,\%$ fractional errors gives $M_{\min}^{(3\sigma)}\approx1.7$~Tg with the nominal optical constants. In that configuration a sulfate re-tune reproduces $99.99\,\%$ of the noise-weighted silica signal power, and the threshold falls only as the inverse square root of the channel count. The small residual is also not robust. The alternative silica optical constants of \citet{Franta2016} raise the 16-channel threshold to $\approx12.3$~Tg. The tested visible/NIR configurations therefore yield weak compositional separation at the assumed noise levels, which are an order of magnitude above the $0.1$-Tg scale targeted here.

\begin{figure*}[t]
\centering
\includegraphics[width=17cm]{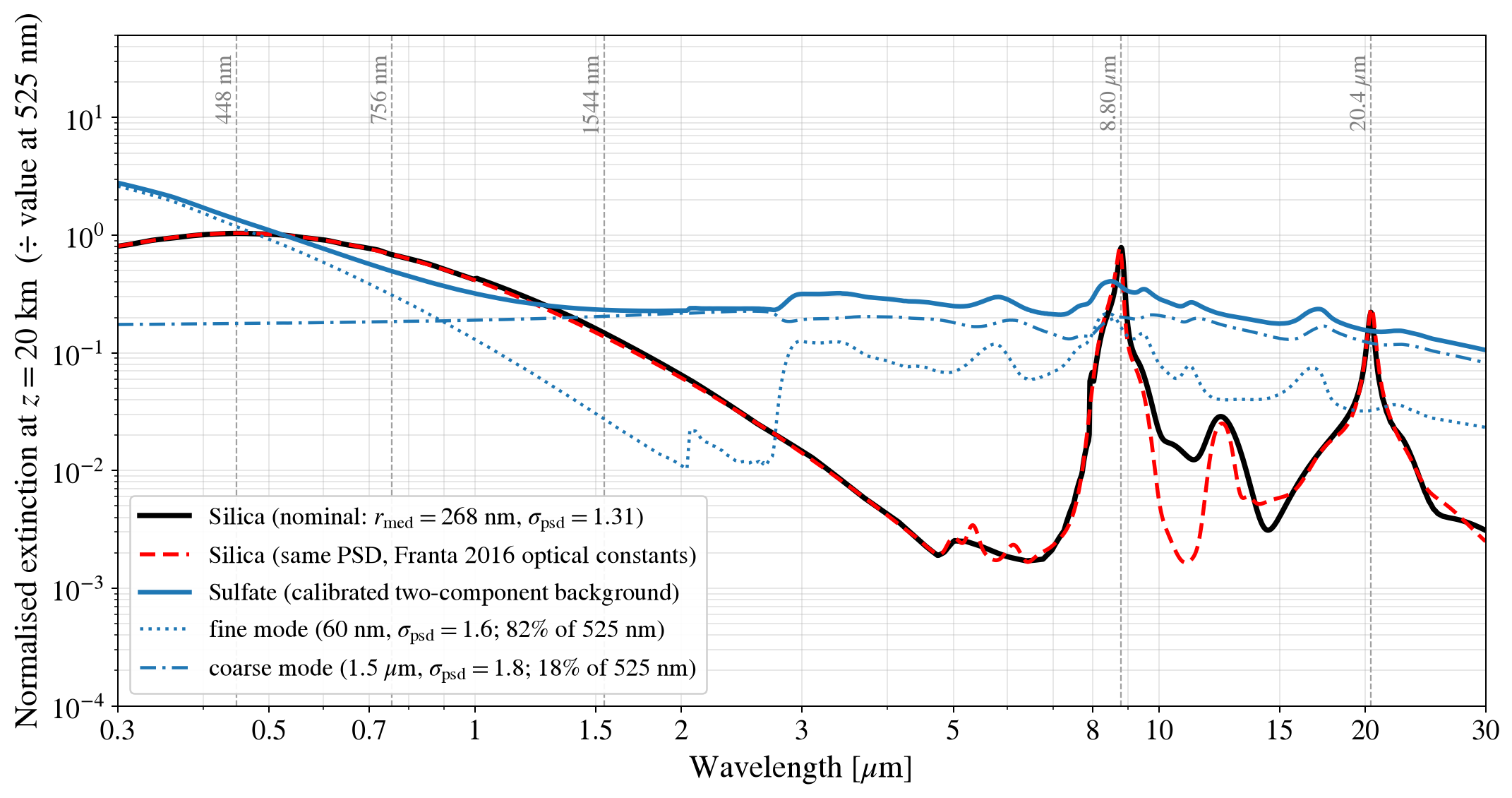}
\caption{Normalized extinction spectra at $z=20$~km of silica (black, nominal optical constants of \citealp{Kitamura2007,Popova1972}; red dashed, \citealp{Franta2016}) for the nominal size distribution ($r_\mathrm{med}=268$~nm, $\sigma_\mathrm{psd}=1.31$) and of the calibrated two-component sulfate background (blue solid, total; dotted and dash-dot, fine and coarse modes), all normalized to the total sulfate value at $525$~nm; sampling interval $\Delta\lambda=0.02~\mu$m in the mid-infrared and $4$--$25$~nm in the visible/NIR. Vertical dashed lines mark the three Wrana channels ($448$, $756$, $1544$~nm) and the two reststrahlen channels ($8.80$ and $20.4~\mu$m) of Sect.~\ref{sec:solution}. In the visible/NIR, the three curves are smooth Mie continua that differ only through particle size; the silica reststrahlen features at $8.80$ and $20.4~\mu$m are the only places where silica departs from every smooth sulfate spectrum. The rise of the sulfate spectra near $3~\mu$m is the onset of the O--H stretching absorption of the sulfuric acid solution, and the small step at $2.05~\mu$m is the junction of two laboratory tabulations (Table~\ref{tab:optical_provenance}).}
\label{fig:spectral_shapes_hires}
\end{figure*}

The degeneracy arises because, in the visible/NIR, the extinction spectrum of a particle depends on its size and hardly on its material. Silica and sulfate have similar real refractive indices there, so the shape of each spectrum is set by the ratio of the particle radius to the wavelength. The fine sulfate particles are much smaller than the wavelength, and their extinction falls steeply with wavelength. The coarse sulfate particles are larger than the wavelength, and their extinction is nearly flat. The silica particles are of intermediate size, and their spectrum has an intermediate slope. A weighted sum of the fine and coarse sulfate spectra therefore reproduces most of the silica spectrum (Fig.~\ref{fig:spectral_shapes_hires}), and adjusting the sulfate sizes reproduces almost all of the rest. A visible/NIR measurement thus constrains particle size, which is free in the background, and not composition. Only a spectral feature fixed by the material can break the degeneracy.

\section{The solution: a resolved mid-infrared band}
\label{sec:solution}

\begin{figure*}[t]
\centering
\includegraphics[width=12cm]{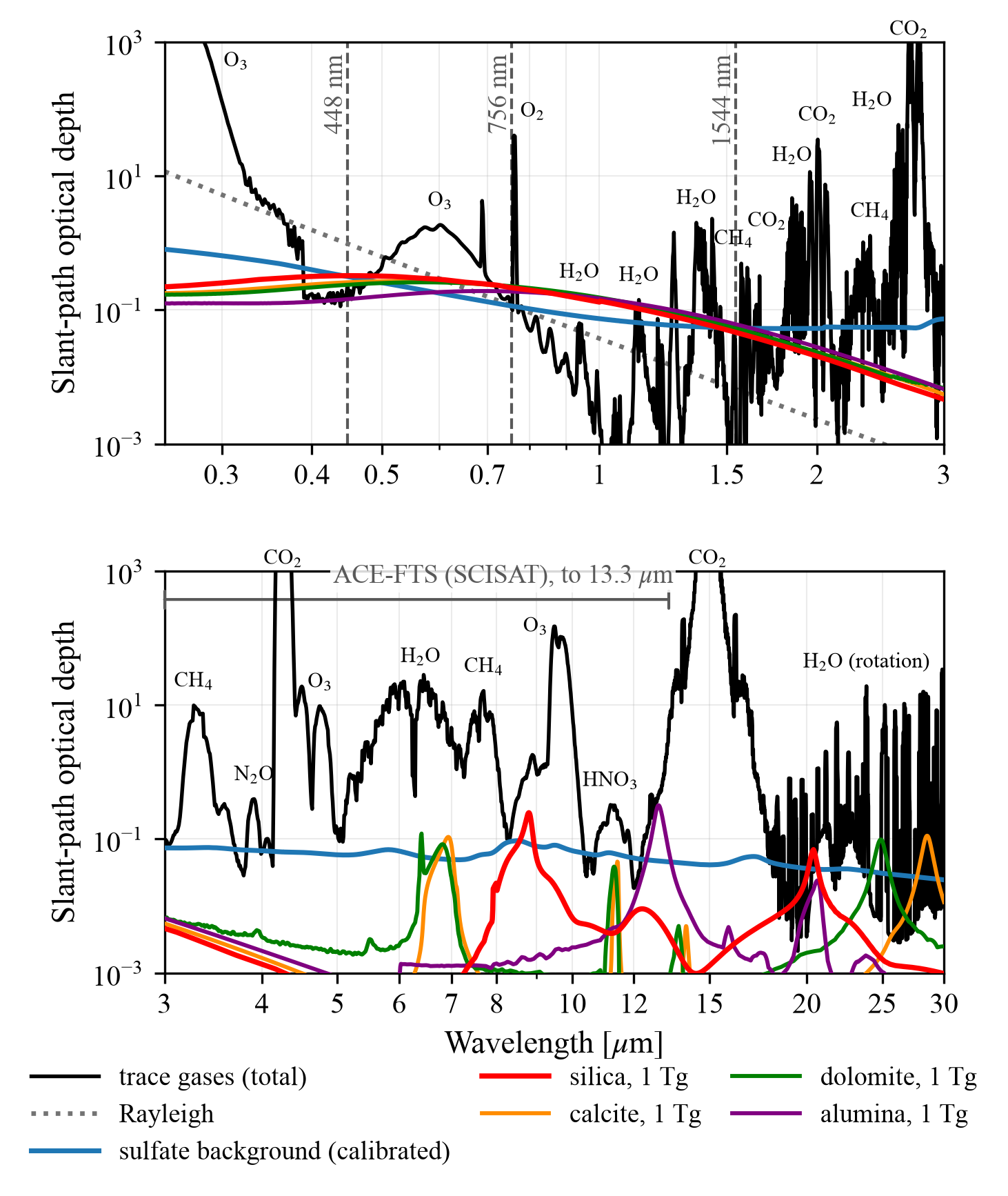}
\caption{Slant-path optical depth along a solar-occultation ray tangent at $20$~km (United States standard atmosphere; sulfate background anchored at $20$--$25^\circ$N). Top, $0.25$--$3~\mu$m at a $2$~nm element; bottom, $3$--$30~\mu$m at a $0.1~\mu$m element. Black, total trace-gas absorption (sources in Appendix~\ref{app:tracegas}); gray dotted, Rayleigh scattering; blue, the calibrated two-component sulfate background; red, orange, green and purple, $1$~Tg of silica, calcite, dolomite and alumina dispersed at the silica reference size distribution ($r_\text{med}=268$~nm, $\sigma_\text{psd}=1.31$). Dashed lines mark the $448$/$756$/$1544$~nm channels of \citet{Wrana2021}; the bar marks the ACE-FTS coverage (to $13.3~\mu$m); labels name the gas carrying most of the optical depth at each peak.}
\label{fig:landscape}
\label{fig:slant_od_tracegas}
\end{figure*}

The degeneracy of Sect.~\ref{sec:problem} arises because every visible/NIR channel sees silica and sulfate through similar, smoothly varying refractive indices. A remedy requires a spectral region in which the material's optical constants depart from those that a sulfate aerosol can imitate. Silica provides such a feature in the mid-infrared, its Si--O--Si reststrahlen bands (Fig.~\ref{fig:spectral_shapes_hires}). These are resonant absorption bands of the solid lattice, crystalline or amorphous, at wavelengths fixed by the material rather than by the particle size. Unfortunately, the feature lies among strong trace-gas absorption bands (Fig.~\ref{fig:landscape}). This section describes the band and how it is sampled, the quantity recorded by an instrument element, the measurement model, and the resulting sensitivity of a joint retrieval of gases, sulfate, and silica.

\subsection{The reststrahlen band and its sampling}
\label{sec:solution_band}

For the reference silica distribution, the primary aerosol-extinction peak lies at $\approx8.80~\mu$m. At this wavelength, the particles are deep in the small-particle regime (size parameter $\approx0.19$ at the median radius), so the peak is an absorption feature of the material rather than a scattering feature. Its position is correspondingly insensitive to the PSD. Across median radii of $100$--$500$~nm and widths of $1.05$--$1.8$, the peak moves by less than $0.06~\mu$m. Appendix~\ref{app:sensitivity} gives the shifts, the broad-distribution cases, and the coating tests.

The peak is narrow, with a full width at half maximum of about $0.26~\mu$m, and the retrieval uses its resolved shape rather than a single number. We sample the nominal $7.8$--$13~\mu$m band with contiguous spectral elements $0.1~\mu$m wide. An element is one spectral sample of the spectrograph, and the band is the whole spectral range. We exclude the photon-saturated $9.3$--$10.0~\mu$m ozone core. The spectral resolving power is $R_\mathrm{spec}=\lambda/\Delta\lambda$, with $\lambda$ the element-center wavelength and $\Delta\lambda$ its width. This leaves 47 usable elements. Section~\ref{sec:design_baseline} specifies the exact grid.

The band must be resolved and must extend beyond the silica peak, for two reasons. The first is the coarse sulfate mode. Its extinction rises smoothly with wavelength across the band, whereas the silica feature peaks at $8.80~\mu$m and falls on both sides. A measurement at the peak alone cannot tell the two apart, because more coarse sulfate raises the extinction there just as silica does. Adding a single $8.80$-$\mu$m element to the triplet leaves the silica amplitude unidentifiable, and adding it to the five- and six-channel sets flown on SAGE~III gives only $\approx40$ and $\approx16$~Tg (Appendix~\ref{app:fisher}). The resolved band instead records the shape of the peak, and its long-wavelength half, away from the peak, measures the coarse mode. The second reason is that the wider band covers the resonances of the other candidate solids (Fig.~\ref{fig:landscape} and Sect.~\ref{sec:materials}).

\subsection{What an element records}
\label{sec:solution_tracegas}

The $8.80$-$\mu$m feature lies on the short-wavelength shoulder of the $9.6$-$\mu$m ozone band, which carries $\approx97\,\%$ of the gas optical depth there, with additional N$_2$O and CFC-12 absorption. The instrument does not resolve individual lines. An element records $y=-\ln\langle \mathcal{T}\rangle$, where $\mathcal{T}$ is the transmitted fraction and angle brackets denote averaging over the element with the response and solar irradiance as weights. Where an element contains many narrow, saturated gas lines, this differs strongly from the mean of the resolved optical depth, because the transmission is set by the gaps between saturated lines. At the $8.80$-$\mu$m element the gas part is $\approx0.41$ in the element observable against $\approx1.19$ in the mean optical depth (Appendix~\ref{app:tracegas}). The forward model therefore averages transmission before taking the logarithm.

The gas is modeled explicitly between $7.8$ and $9.3~\mu$m, where the silica peak sits on the ozone shoulder. There, the ozone, N$_2$O, methane, and water vapor profiles, a temperature offset, CFC-12, and the line-intensity calibration for each spectroscopic source group are retrieved together with the aerosol. Beyond the ozone core, the elements carry no explicit gas model, and the empirical discrepancy term described below represents their gas-removal error. For silica, this is sufficient, because these elements serve only to constrain the coarse sulfate mode, and the sensitivity hardly depends on their error level (Sect.~\ref{sec:solution_threshold}). The other solids, whose resonances lie beyond the ozone core, depend on the discrepancy term directly (Sect.~\ref{sec:materials}). Appendix~\ref{app:tracegas} gives the spectroscopy. Appendix~\ref{app:joint} gives the full retrieval state and shows how the result depends on the priors and on the instrument response.

\subsection{The measurement model and the adopted sensitivity}
\label{sec:solution_threshold}

The baseline combines the triplet with the 47 mid-infrared elements. We retrieve the silica amplitude and the six sulfate parameters jointly with the gas and instrument-response parameters. The seven aerosol parameters have no prior. Table~\ref{tab:error_budget} lists the error terms. Besides radiometric noise and the scatter of the spectroscopic database, the model includes a discrepancy term for the sounding-to-sounding scatter of ACE-FTS residual spectra (Sect.~\ref{sec:demo}), with its measured wavelength dependence and spectral correlation.

\begin{table*}[t]
\centering
\caption{Adopted measurement model at a $20$-km tangent. Optical-depth (OD) scales are slant, per $0.1$-$\mu$m element at $8.80~\mu$m, unless stated otherwise. Here SD denotes standard deviation, $y=-\ln\langle \mathcal{T}\rangle$ is the element optical depth, $\mathcal{T}$ is the transmitted fraction, and $S_\mathrm{ref}=2000$ is the reference SNR of the adopted photon-like radiometric surrogate. This convention differs from the hardware comparison's constant fractional transmission floor in Appendix~\ref{sec:mir_detectors}. The covariance is propagated through the joint retrieval; Appendix~\ref{app:tracegas_element} gives the state, priors, and diagnostics.}
\label{tab:error_budget}
\footnotesize
\begin{tabular}{p{3.0cm}p{3.4cm}p{9.6cm}}
\toprule
Term & Scale & Covariance and provenance \\
\midrule
1. Radiometric noise & $e^{y/2}/2000$; $\approx6.1\times10^{-4}$ OD at $y=0.41$ & Independent between elements and heights. Adopted transmission floor based on occultation heritage. \\
2. Line-intensity scatter & Input marginal standard deviation $\approx3.46\times10^{-4}$ OD at $2\,\%$ per line & Full inter-element covariance across the $7.8$--$9.3~\mu$m elements. One database realization is shared across heights and soundings; source-group scalings are retrieved. \\
3. Model discrepancy & $\approx1.86\times10^{-3}$ OD; wavelength-dependent & ACE-FTS residual scatter with Gaussian spectral correlation length $0.14~\mu$m. Height independence is a scenario, not measured by across-sounding scatter. The residual can overlap radiometric and spectroscopic errors and is not a measure of the proposed instrument's performance. \\
4. Visible/NIR errors & $3$--$9\,\%$, floored at $S_\mathrm{ref}=2000$ & SAGE~III/ISS Level-2 fractional extinction errors, assumed independent between channels. \\
5. State priors & Gas and response priors; no aerosol prior & Gaussian priors detailed in Appendix~\ref{app:tracegas_element}. The seven aerosol parameters are unconstrained. \\
\bottomrule
\end{tabular}
\end{table*}

Under this model the $3\sigma$ mass-equivalent sensitivity per $0.5$-km shell at $20$~km is
\begin{equation}
M_{\min}^{(3\sigma)} \;\approx\; 0.12~\text{Tg}
\label{eq:mmin_band}
\end{equation}
for the full band with the triplet and silica of median radius $268$~nm. The long-wavelength half of the band is what separates the coarse sulfate mode. Restricted to $7.8$--$9.3~\mu$m, the sensitivity degrades to $\approx0.16$~Tg with the triplet and to $\approx0.33$~Tg without any visible/NIR datum, whereas the full band alone reaches $\approx0.17$~Tg. With the coarse mode held known, the $7.8$--$9.3~\mu$m elements alone recover the full-band $\approx0.12$~Tg, so for silica the long-wavelength half adds nothing beyond the coarse mode (Appendix~\ref{app:fisher_rosters}). Its error level matters little, since a threefold larger error beyond the ozone core raises the sensitivity from $\approx0.116$ to only $\approx0.120$~Tg. These are conditional design sensitivities for the prescribed PSD and profile, not measured instrument performance.

The discrepancy term sets most of this number. The radiometric term adds $\approx8\,\%$ ($\approx0.116$~Tg at a reference per-sample transmission signal-to-noise ratio (SNR) of $S_\mathrm{ref}=2000$ against $\approx0.108$~Tg without it), whereas doubling or halving the discrepancy term changes the band threshold by $\approx+66$ and $\approx-33\,\%$. The term is an empirical stand-in for instrument-line-shape, calibration, atmospheric, and spectroscopic residuals. Its transfer to the proposed instrument, its partition from the other terms, and its covariance between tangent heights are model assumptions, not additional measurements. Appendix~\ref{app:joint} gives covariance alternatives.

The joint retrieval also predicts the gas contribution at $8.80~\mu$m, with posterior uncertainty $\approx3.10\times10^{-3}$~OD. This is a gas-prediction uncertainty, not the silica error or a measurement-covariance input, and Appendix~\ref{app:joint} separates it from conditional gas-removal diagnostics. A shared database error remains correlated between soundings and cannot be reduced by treating repeated observations as independent.

In a synthetic closure test with independent truths for the gases, database errors, sulfate state, response, and noise, retrieved with the same estimator, for 100 simulated soundings per injected mass, the scatter of the retrieved silica is $0.037$--$0.041$~Tg against a median posterior $\sigma$ of $\approx0.039$~Tg. A layer of $0.1$~Tg exceeds $3\sigma$ in $\approx31\,\%$ of the soundings and one of $0.2$~Tg in $\approx99\,\%$. Because the discrepancy term is drawn from the covariance that the fit assumes, this is an implementation check of the declared model, not a test against an independent error model or of flight performance (Appendix~\ref{app:joint}).
\section{Testing the aerosol separation on ACE-FTS spectra}
\label{sec:demo}

The silica band is already observed from orbit. On the Canadian SCISAT satellite, ACE-FTS records $2.2$--$13.3~\mu$m spectra at $0.02$~cm$^{-1}$ resolution \citep{Bernath2005,Bernath2017}. ACE-FTS is the only operating solar-occultation spectrometer covering the $8.80$-$\mu$m band. Its resolution is far higher than the aerosol fit requires and is used for gas removal, while its $3$--$4$-km field of view is coarser than the target vertical sampling. We use its gas-processed residual spectra, the measured transmission divided by a line-by-line gas calculation, rather than raw transmission. The tests therefore address the aerosol fit and residual variability, not the proposed low-resolution instrument end-to-end. Our tests ask whether the sulfate background is visible, how large the residual scatter is, whether the retrieval returns zero silica when none is present, and whether it can distinguish sulfate from a real solid aerosol. Table~\ref{tab:ace_control_detailed} in Appendix~\ref{app:ace_controls} summarizes the answers and their limits.

\subsection{The sulfate signal and the residual scale}
\label{sec:scisat_residuals}

\begin{figure*}[tp]
\centering
\includegraphics[width=11cm]{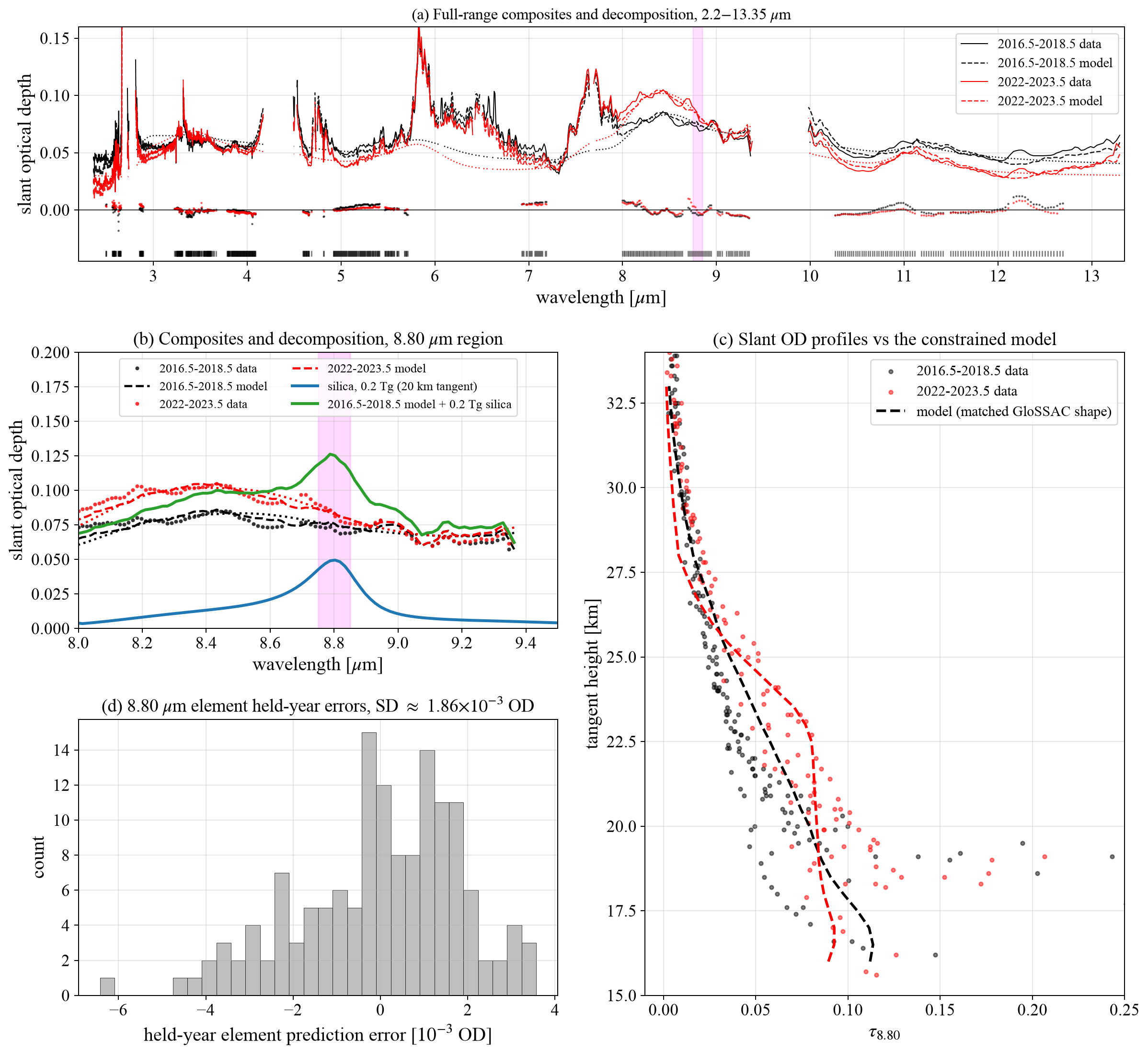}
\caption{ACE-FTS aerosol residuals and fitted sulfate background for 143 occultations at $20.1$--$25.0^\circ$\,N in June--August. Black and red denote the 2016.5--2018.5 and 2022--2023.5 epochs. (a) Full-band composites, intercept-plus-sulfate fits, and residuals on the trusted bins. (b) The silica-band region; dashed lines are the fits and dotted lines the fits without the intercept. Blue shows the reference $0.2$-Tg silica signal alone and green the same signal added to the 2016.5--2018.5 fit, and the shaded band the $8.80$-$\mu$m element. (c) Height dependence of $\tau_{8.80}$, the residual-ratio slant optical depth in the $8.80$-$\mu$m element, and the corresponding sulfate model. (d) Held-year prediction errors for the $0.1~\mu$m element centered at $8.80~\mu$m. The standard deviation is $\approx1.86\times10^{-3}$ in slant optical depth. All panels use slant quantities. Appendix~\ref{app:acefloor} defines the sample, masks, reference construction, background fit, and validation splits.}
\label{fig:ace_mir_aerosol}
\end{figure*}

The ACE-FTS v5.2 residual selection contains 143 occultations at $20.1$--$25.0^\circ$N in June--August of 2004--2024 \citep{ace_v52_residual_data}. The sulfate background is plainly visible across the silica band in the epoch composites (Fig.~\ref{fig:ace_mir_aerosol}). The median element optical depth at $8.80~\mu$m on the $19$--$22$-km spectra is $\approx0.071$ in the 2016.5--2018.5 epoch and $\approx0.082$ after the Hunga Tonga eruption, $38$--$44$ times the per-sounding residual scatter. For scale, a $1$-Tg silica layer gives $0.2$--$0.3$~OD in the same element.

The residual scatter is measured with a held-out estimator. An empirical two-mode background is trained on all but one calendar year, the target element and a spectral guard are excluded from the fit, and the prediction error of the element is evaluated on the held-out year. The scatter is $\approx1.86\times10^{-3}$~OD at $8.80~\mu$m for $0.1$-$\mu$m elements and $19$--$22$-km tangents. Its wavelength dependence and spectral correlations set the adopted discrepancy term of Table~\ref{tab:error_budget}. This scatter is not the measured performance of the proposed instrument and may overlap with modeled radiometric and spectroscopic errors. It applies to a curated northern-subtropical summer sample and degrades strongly below $19$~km (Appendix~\ref{app:acefloor}).

The composites also fix the sulfate microphysics. Two sulfate modes are needed to reproduce the full $2.2$--$13.3~\mu$m composites at the matched GloSSAC visible anchor, whereas a single mode ($r_\mathrm{med}=100$~nm, $\sigma_\mathrm{psd}=1.6$) underpredicts the $8.80$-$\mu$m signal by a factor of $2.0$--$2.9$. The undisturbed-epoch fit supplies the nominal background of Sect.~\ref{sec:problem_background}. Appendix~\ref{app:acefloor_anchor} gives the fits and their degeneracies.

\subsection{An empirical null test}
\label{sec:scisat_fullspectrum}\label{sec:scisat_nulltest}

No silica injection is known to have occurred during the sampled years, so the record is a presumed null sample. We apply the aerosol retrieval to the 101 occultations of the ensemble that have a tangent near $20.5$~km and a self-calibration reference above $30$~km. The full-band fit uses the six sulfate parameters, the silica amplitude and a calibration constant, without visible/NIR data. The robust scatter of the retrieved mass is $\approx0.026$~Tg, a $3\sigma$ threshold of $\approx0.079$~Tg in the slant-fit convention. Converted to the per-shell convention for the prescribed profile, the threshold is $\approx0.18$~Tg, consistent with the modeled mid-infrared-only sensitivity of $\approx0.17$~Tg. The conversion is a change of convention and does not retrieve independent $0.5$-km ACE-FTS layers.

The null level is not perfectly stable. In the slant-fit convention, it drifts by $\approx+0.023$~Tg per decade over the 20-year record, and changes by about $0.01$~Tg when the background representation is changed. A sample of 101 constrains ordinary residual variability but is too small to test the tail near $4.5\sigma$ that an operational decision rule needs. Appendix~\ref{app:ace_null} gives the selection and fit diagnostics.

Silica added synthetically to each spectrum is recovered relative to that spectrum's fitted baseline, with the scatter unchanged and the pre-existing offsets retained. Because the injected and fitted templates are the same, this is an implementation and linearity check, not an independent validation of absolute bias or gas removal (Appendix~\ref{app:ace_injections}).

\subsection{Volcanic impact}
\label{sec:ace_controls}

Two volcanic events test whether the fit attributes composition correctly. The Ruang eruption of 2024 roughly doubled the mid-infrared aerosol optical depth of the June--August 2024 occultations, with the increment independently identified as sulfate \citep{Dodangodage2025}. With the background amplitudes and shapes free, the increment is read as sulfate. Suppressing the shape terms leaves a spurious silica-like residual, which shows why the background must be flexible. This control does not test the detection of a solid injection.

The selected volcanic-ash sample from \citet{Lecours2026} provides a solid aerosol control. The discriminator detects ash in 53 of 56 spectra, while the co-fitted silica is consistent with null. The retrieved columns have the same sign and order of magnitude as published values but do not agree at the formal-error level. Selection, different fitting conventions, and shared ACE-FTS source observations preclude a completeness or mission false-positive claim (Appendix~\ref{app:ace_controls}).

Together, the residual, null, and volcanic tests (Table~\ref{tab:ace_control_detailed}) support the aerosol-separation method and constrain its empirical error scale. They retain the high-resolution gas removal of ACE-FTS, so the response and gas retrieval of the proposed instrument still need to be tested together on measured spectra. ACE-FTS also cannot serve as the monitor itself. It is a high-resolution chemistry mission whose coarse field of view mixes a narrow plume core with surrounding air and whose orbit gives intermittent tropical coverage. These limitations motivate the dedicated instrument of the next section.
\section{A dedicated instrument}
\label{sec:design}

ACE-FTS shows that the aerosol fit works on real spectra, but a monitor needs a different instrument. The design below keeps what flown instruments already provide, a SAGE-class visible/NIR channel set, and adds one new element, a low-resolution mid-infrared spectrograph over the $7.8$--$13~\mu$m band. Table~\ref{tab:design} summarizes the requirements and separates heritage, modeled performance, spectrometer design, and engineering work still to be done. The design target is the conditional single-sounding precision of Sect.~\ref{sec:solution_threshold}.

\subsection{Baseline requirements}
\label{sec:design_baseline}

The triplet constrains the sulfate amplitudes and the fine-mode size, while the spectrograph records the ozone shoulder and the aerosol band shape. One spectral sampling of $0.1~\mu$m serves both gas separation and compositional recovery. Finer elements gain little because neighboring residuals are correlated, and coarser ones degrade the empirical null test (Appendix~\ref{sec:element_width}). Synthetic closure tests the joint gas and aerosol implementation under the declared covariance (Sect.~\ref{sec:solution_threshold}). It does not establish flight performance. The aerosol retrieval uses the three triplet wavelengths. The other channels of a SAGE-class visible/NIR spectrometer and the mid-infrared band also support retrievals of trace gases such as ozone, water vapor, and NO$_2$. An injection would perturb these gases, and they should be measured for consistency. These retrievals will be discussed in a follow-on paper.

An uncooled vanadium-oxide (VO$_x$) microbolometer, temperature-stabilized by a thermoelectric cooler, is the baseline detector. Against the bright solar source, the random term is small. With measured microbolometer detectivities, the transmission SNR after the ratio is $2.9$--$5.1\times10^{4}$ at the $8.80$-$\mu$m element, fifteen to twenty-five times above the adopted systematic floor. The modeled random noise is therefore below the adopted transmission floor, and the offset, nonlinearity, drift, and focal-plane stability remain requirements. Appendix~\ref{sec:mir_detectors} gives the radiometric calculation and detector comparison.

\begin{table*}[t]
\centering
\caption{Baseline requirements for the adopted $0.5$-km-shell sensitivity at $20$~km. Heritage does not establish the integrated instrument performance. Appendix~\ref{sec:mir_detectors} gives the radiometric and stability calculations.}
\label{tab:design}
\footnotesize
\begin{tabular}{p{3cm}p{9.2cm}p{3.8cm}}
\toprule
Element & Specification and basis & Status \\
\midrule
Visible/NIR & Aerosol retrieval at $448$, $756$, $1544$~nm; fractional errors $4.0$, $3.2$, $8.8\,\%$ at $20$~km \citep{Wrana2021} & SAGE~III/ISS heritage \\
mid-infrared band & 47 elements centred on $7.80$, $7.90$, \ldots, $13.20~\mu$m, outer edges $7.75$--$13.25~\mu$m, excluding the $9.3$--$10.0~\mu$m ozone core & Adopted requirement \\
Spectral response & $0.1~\mu$m elements, $R_\mathrm{spec}\approx80$--$130$; registration and edge softness fitted & Adopted; response to be validated \\
Detector & Uncooled VO$_x$ microbolometer & Proposed baseline \\
Transmission precision & Per-sample $S_\mathrm{ref}\approx2000$; modeled random detector noise below this floor & Adopted; systematic stability unverified \\
Calibration & Same-event solar reference; within-event gain drift allocation $7\times10^{-6}$~s$^{-1}$ & Ratio has flight heritage; drift is a requirement \\
Vertical sampling & $0.5$-km grid; response must account for field of view, pointing, integration and retrieval smoothing & Adopted sampling; resolution not demonstrated \\
Stability and resources & Offset, nonlinearity and focal-plane stability; mass, power, thermal and duty cycle & Engineering budgets outstanding \\
Orbit & ISS-like, $51.6^\circ$, approximately $420$~km; $30.2$ occultations per day to $\pm70^\circ$ & Scenario based on flight heritage \\
Modeled sensitivity & $0.12$~Tg for band plus triplet & Conditional $3\sigma$ precision \\
\bottomrule
\end{tabular}
\end{table*}

Common sampling across the band preserves the coarse-mode sulfate information needed alongside the silica feature. Vertically, the transport example of Sect.~\ref{sec:2d} has a $\approx0.9$-km core, which motivates a $0.5$-km grid. Sampling is not resolution. Field of view, pointing, scan integration, and retrieval smoothing must together meet a response requirement that remains to be engineered. A $1$-km vertical response already raises the core threshold of that example by $\approx16\,\%$ (Appendix~\ref{app:spatial}), and a multi-tangent retrieval with an explicit field of view is examined in Appendix~\ref{app:vertical}.

\subsection{Sensitivity to model assumptions}
\label{sec:design_robustness}\label{sec:scalings}

Table~\ref{tab:robust_summary} collects the robustness scans under the adopted model. Perturbing the sulfate background within its family changes the band sensitivity by less than $1\,\%$ (loading, post--Hunga Tonga microphysics, optics member), as does a factor of four in the visible/NIR noise. A free third sulfate mode, which enlarges the family, raises it by a factor of $\approx1.5$. The silica properties matter more. A width of $1.8$ instead of $1.31$ costs $\approx70\,\%$, a median radius of $600$~nm $\approx55\,\%$, and a sulfate coating $\approx24\,\%$ at a tenth of the silica mass and $\approx68\,\%$ at three tenths, because the shell's absorption is partly degenerate with the free background. A coating does not turn the particle into a sulfate aerosol for the measurement. Even a shell of three times the silica mass moves the peak by only $\approx0.13~\mu$m and leaves a sensitivity of $\approx0.35$~Tg of silica (Table~\ref{tab:coating_scans}). Across $16.5$--$23.5$~km the threshold runs from $\approx0.078$ to $\approx0.187$~Tg with the discrepancy term held at its $19$--$22$-km level. The empirical discrepancy term remains a major driver of the result, and its transfer to a new instrument is unvalidated. 
\section{Latitude-resolved performance}
\label{sec:2d}

The sensitivities above assume a layer spread uniformly over the globe. A realistic sustained injection concentrates material near its injection latitudes and allows it to subside toward the poles, thereby raising the signal in some soundings and lowering it in others. We use the steady-state zonal transport field of \citet{Lederer2026} for equal sustained injections at $\pm41^\circ$ and approximately $20.5$~km. The distribution is specific to this scenario. Material injected at mid-latitudes concentrates there and spreads poleward, so little of it reaches the tropics. Material injected near the equatorial tropopause instead concentrates in the tropics, where the lower tangent heights then give the best sensitivity (Appendix~\ref{app:spatial_geometry}). Comparisons hold the total resident mass fixed relative to the homogeneous reference layer. The field's material occupies an $\approx0.9$-km-thick injection level and sediments downward, so the vertical response is important. Appendix~\ref{app:spatial} specifies the transport assumptions, the native grid and the sampling calculation.

Let $\phi$ be latitude and $z$ altitude. The local silica mass density is $\rho_\mathrm{sil}(\phi,z)$ and the total resident mass is $M_\mathrm{tot}$. Superscript 1D denotes the homogeneous reference layer, whose density is evaluated at the reference altitude $z_a=20$~km and whose total mass is $M^\mathrm{1D}$. The local enhancement relative to that profile is
\begin{equation}
f_\mathrm{spatial}(\phi,z) \;\equiv\;
\frac{\rho_\text{sil}(\phi,z)\,/\,M_\text{tot}}
     {\rho_\text{sil}^\text{1D}(z_a)\,/\,M^\text{1D}}.
\label{eq:f_def}
\end{equation}
With the reference spectral shape, the single-sounding mass-equivalent threshold is
\begin{equation}
M_{\min}^{(3\sigma)}(\phi,z) \;=\;
\frac{3\,\sigma_{A_\text{sil}}\bigl(b_\mathrm{bg}(\phi,z),\,z\bigr)}{f_\mathrm{spatial}(\phi,z)}.
\label{eq:2d_master}
\end{equation}
The numerator is the single-sounding uncertainty of Sect.~\ref{sec:solution_threshold} re-evaluated at tangent altitude $z$. Here $\sigma_{A_\mathrm{sil}}$ is the local uncertainty in the fitted silica amplitude under the adopted model. It depends on latitude through the background multiplier $b_\mathrm{bg}(\phi,z)$, the dimensionless factor applied to the nominal sulfate background at altitude $z$ ($b_\mathrm{bg}=1$ for the reference background), and, in the measured-ozone scenarios, through the ozone load in the forward model. The factor $f_\mathrm{spatial}$ describes the signal geometry, not a change in instrument precision. The dependence on $b_\mathrm{bg}$ is small, because a uniform rescaling of the background leaves the span of its columns unchanged (Appendix~\ref{sec:2d_invariance}).

\begin{figure*}[t]
\centering
\includegraphics[width=15cm]{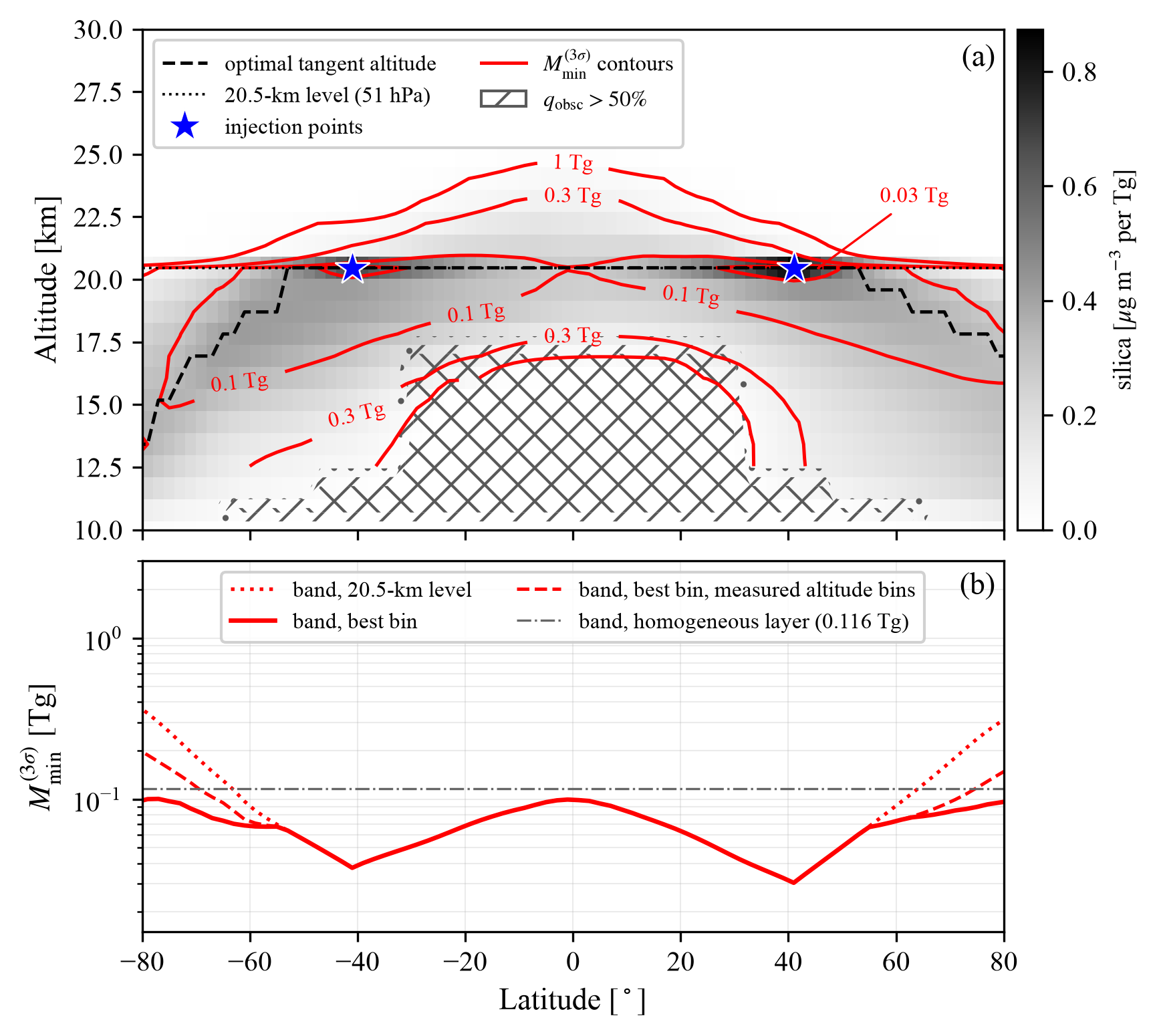}
\caption{Material is injected continuously at $\pm41^\circ$ and $51$~hPa, so it concentrates at mid-latitudes and not in the tropics. Single-sounding mass-equivalent sensitivity in the $\pm41^\circ$ / $51$~hPa sustained-injection field of \citet{Lederer2026}, baseline design, calibrated undisturbed background with the six background parameters free, the measurement model of Table~\ref{tab:error_budget} evaluated at each tangent height. (a)~Steady-state silica concentration per Tg of resident burden (gray scale) with contours of $M_{\min}^{(3\sigma)}(\phi,z)$ in Tg. The dashed curve shows the optimal tangent altitude at each latitude, and the dotted line shows the $20.5$-km level ($51$~hPa, the injection level). Blue stars mark the two injection points; $q_\mathrm{obsc}$ is the line-of-sight tropopause obscuration probability, with hatching for $q_\mathrm{obsc}>\!10/50/90\,\%$ (dots/single/double). (b)~Per-latitude thresholds at equal total mass, showing the $20.5$-km level (dotted) and the best tangent bin within $12$--$28$~km with the discrepancy term at its $19$--$22$-km level (solid) and with the term at the measured altitude bins (dashed), all for the band (red); the dash-dotted line shows the homogeneous-layer threshold ($\approx0.12$~Tg).}
\label{fig:2d_mass_contours}
\end{figure*}

On the $20.5$-km level the enhancement reaches $f_\mathrm{spatial}\approx3.80$ over the northern injection latitude and $\approx3.07$ over the southern one. The threshold there falls to $\approx0.030$ and $\approx0.037$~Tg (Fig.~\ref{fig:2d_mass_contours}). Poleward of the cores, the layer subsides. A fixed $20.5$-km tangent then loses sensitivity, rising to $\approx0.50$~Tg at $87^\circ$S, whereas selecting the best tangent height follows the layer downward. On the fixed level the threshold stays below $0.1$~Tg over $61^\circ$S--$61^\circ$N ($\approx69\,\%$ of the $2^\circ$ latitude bins), and with the best tangent height $\approx98\,\%$ of the latitude bins reach $0.1$~Tg. The polar best-height result depends strongly on the residual scale below $19$~km. With the measured $16$--$19$-km scatter, the polar best bin rises to $\approx0.21$~Tg. The core gain also depends on the vertical response, and a $1$-km response raises the core threshold by $\approx16\,\%$.

The empirical residual and ozone information covers restricted latitude--season samples. Extending it elsewhere in latitude, altitude, or season is a scenario assumption, not year-round empirical validation. Figure~\ref{fig:2d_mass_contours} contrasts a constant residual scale with scaling by the measured altitude bins, and Appendix~\ref{app:spatial_scenarios} gives the complete scenario matrix, its support and the contiguous coverage intervals.

A monitoring campaign combines many soundings, so the revisit time matters as well. An ISS-like orbit gives $\approx11{,}000$ occultations per year. About $2000$ of them fall within $20^\circ$ of the equator, where the occultation latitude returns about every $18$ days, and almost none fall poleward of $70^\circ$. A $70^\circ$ orbit reaches $87^\circ$ and gives $\approx1500$ soundings per year poleward of $70^\circ$, but only $\approx900$ within $20^\circ$ of the equator. A low inclination therefore revisits tropical and mid-latitude injections more often at the expense of high-latitude coverage. Combining a year of simulated events with a matched filter in latitude, under independent event errors, gives gains of $\approx1.90$ for an ISS-like orbit and $\approx1.57$ for a $70^\circ$ orbit relative to a homogeneous layer. The ISS-like orbit does better because its turning latitudes lie on the plume cores. The latitude structure is therefore worth more per sounding than per campaign. A sounding on a plume core gains a factor of about four, whereas a campaign keeps a factor of $1.6$--$1.9$. These gains depend on the injection geometry and describe campaign precision, not detection probability or latitude coverage. Because the campaign gain is set by how often the sparse occultation sampling meets the plume, several small satellites of this design would raise it directly, to the extent that their errors are independent. Shared database or calibration errors do not average down and must be accounted for in the full-event covariance (Appendix~\ref{app:spatial_campaign}).

The example favors sampling that intersects the plume core while retaining enough vertical information to follow the subsiding layer. Its local gains remain conditional on the prescribed field, response, and covariance.
\section{Other injected materials}
\label{sec:materials}

The band was chosen for silica, but a monitor should not depend on knowing the injected material in advance. The $7.8$--$13~\mu$m band contains a usable lattice resonance for each of the four studied solids. Because the design is not tied to a single material, it can serve as a shared monitoring infrastructure for the field as a whole, consistent with the commitment to share research infrastructure beyond one's own technology \citep{StardustGP2026}. Table~\ref{tab:materials} gives their modeled thresholds under the same measurement model. No coverage claim is made for materials whose bands lie under saturated atmospheric absorption.

The comparison isolates spectral composition. It applies the silica reference PSD to every material, because no measured stratospheric dispersion exists for the others, and uses spherical volume-equivalent particles with laboratory optical constants. It does not predict material-specific atmospheric size distributions. Calcite, dolomite, and alumina are optically uniaxial \citep{Keith2016,Weisenstein2015}. We approximate orientation averaging through the mean polarizability, which reproduces Rayleigh absorption. Its error beyond the Rayleigh limit is unquantified. Appendix~\ref{sec:uniaxial_optics} gives the optical derivation, source tables, and perturbation tests.

\begin{table}[t]
\centering
\caption{Four-material comparison under the adopted model, with the triplet and full band. Thresholds are $3\sigma$ per $0.5$-km shell at $20$~km for the common silica reference PSD and profile. The elements beyond the ozone core, where the alternatives' resonances lie, have no explicit gas model (Sect.~\ref{sec:solution_tracegas}). Uniaxial optical-model error beyond the Rayleigh limit is unquantified.}
\label{tab:materials}
\begin{tabular}{lcc}
\toprule
Material & Usable peak [$\mu$m] & Adopted threshold [Tg] \\
\midrule
Silica & 8.80 & 0.12 \\
Calcite & 11.4 & 0.40 \\
Dolomite & 11.3 & 0.77 \\
Alumina & 12.9 & 0.18 \\
\bottomrule
\end{tabular}
\end{table}

The ranking follows from where each resonance falls and how strong it is. Calcite and dolomite have usable bending modes near $11.4$ and $11.3~\mu$m, where HNO$_3$ and CFC absorption can interfere, and their stronger bands lie under water-vapor and carbon-dioxide absorption. Their usable peaks carry a sixth and a twelfth of the silica extinction per teragram. Alumina has a broad feature near $12.9~\mu$m with half the silica peak extinction, at the long-wave edge of the band where the residual scale is largest. The carbonate and alumina resonances lie beyond the ozone core, where the band has no explicit gas model, so their thresholds rest on the empirical discrepancy term. Appendix~\ref{sec:uniaxial_optics} gives the detailed comparison and shows that silica stays below both carbonates when the optical constants are perturbed, whereas the order of alumina, calcite, and dolomite is not resolved.

All four materials have further lattice bands beyond $13~\mu$m, at $\approx20.4~\mu$m for silica, $\approx20.0~\mu$m for alumina, and $\approx24.6$ and $\approx28.5~\mu$m for dolomite and calcite. An optional far-infrared band across them would improve the sensitivity, especially for the carbonates. Because the lattice bands are fixed by the material, such a band could in principle also identify, or deliberately tag, an injected particle by its lattice signature. At the calculated gas-removal floors, the combined thresholds would be $\approx0.025$~Tg for calcite and $\approx0.030$~Tg for dolomite, but this scenario erodes quickly if the floors are higher. The far-infrared bands lack an empirical error floor, because ACE-FTS stops at $13.3~\mu$m, and a detector with the required noise has not been demonstrated there (Appendices~\ref{app:secondband} and \ref{sec:mir_detectors}).
\section{Implications for monitoring}
\label{sec:discussion}

The proposed instrument would add compositional information to extinction measurements while fitting the variable sulfate background. Under the assumed particle and spatial models, it would constrain a mass-equivalent amplitude of a solid at each sounding. It would not by itself monitor an intervention. A monitoring system also needs observations of atmospheric response and transport. Part~2 converts the measured extinction into radiative forcing and heating on scenes built from the Clouds and the Earth's Radiant Energy System (CERES) record \mbox{\citep{Loeb2018}}, and tests the conversion against reference radiative-transfer calculations. Global Navigation Satellite System (GNSS) radio occultation measures temperature at the same altitudes \citep{Kursinski1997,Anthes2008,Steiner2020}. Trace-gas measurements from ACE-FTS and from the Microwave Limb Sounder (MLS) record the chemical response \citep{Solomon2023,WangSolomon2024,Santee2023}, and in situ sampling identifies the particles collected \citep{Deshler2003}.

The principal uncertainty is the transfer from the declared model to a real instrument. The sensitivity is set primarily by the discrepancy term, which ACE-FTS residuals constrain to serve as an empirical scale. They do not determine the proposed instrument's discrepancy, its covariance between tangent heights within an event, or a persistent error shared between soundings. The synthetic closure tests verify the implementation within that model. They do not replace tests of the instrument response and gas retrieval together on measured spectra, which is the next development step.

Particle shape is another limitation. Volume-equivalent spheres do not establish the reststrahlen response of realistic agglomerates, and the uniaxial approximation has unquantified error outside the Rayleigh limit. Discrete-dipole calculations of realistic agglomerates are the next test of the first assumption. Release concentration and dilution history affect whether isolated particles or agglomerates reach the sampled layer. Appendix~\ref{sec:res_psd} gives the size and coagulation calculations without treating them as a shape validation.

Higher-resolution chemistry measurements could complement aerosol monitoring by measuring reactive species and tracers in the same sounding. They would test in flight whether the particle surfaces activate chlorine, which depletes ozone, a major open safety question for solid particles. Such an extension would require a line-resolving configuration beyond the baseline. It is an option, not a requirement, of the present design.
\label{sec:disc_chemistry}
\conclusions
\label{sec:conclusions}

Monitoring a solid stratospheric aerosol is an attribution problem rather than a sensitivity problem. The measurement principle is not specific to silica. Each of the four solids studied here has a lattice resonance fixed by its material, and the analysis changes only through the optical constants and the density. In the visible and NIR, a free-sulfate background reproduces almost all of the coarse silica signal, because both spectra are smooth Mie continua governed by particle size. The visible/NIR configurations tested here, therefore, give weak compositional separation when the sulfate microphysics is free, with thresholds of $1$~Tg or more.

A resolved mid-infrared band across the silica lattice resonance supplies the missing compositional information. Fitted jointly with the visible/NIR triplet, the sulfate background and the interfering gases, the $7.8$--$13~\mu$m band gives a modeled $3\sigma$ mass-equivalent sensitivity of $\approx0.12$~Tg per $0.5$-km shell at $20$~km for silica of median radius $268$~nm in the specified profile. Its long-wavelength half is needed to separate the coarse sulfate mode; the fifteen elements around the silica peak alone give $\approx0.16$~Tg. The same band covers usable resonances of calcite, dolomite and alumina.

ACE-FTS residual spectra support the aerosol-separation method and set its empirical error scale. The sulfate background is clearly measured in the band; a presumed-null record returns a shell-equivalent threshold of $\approx0.18$~Tg, consistent with the corresponding model; and volcanic controls are read with the correct composition. The gas absorption was removed from these spectra at the full ACE-FTS spectral resolution, which the proposed low-resolution instrument will not have. The tests therefore validate the aerosol fit but not the gas removal of the proposed instrument. The sensitivity remains conditional on the background family, the particle model, and the covariance assumptions, and, above all, on the transfer of the empirical discrepancy term to a new instrument.

The calculation motivates an uncooled mid-infrared spectrograph alongside SAGE-class visible/NIR channels, with a $0.1$-$\mu$m sampling and a $0.5$-km vertical grid. Synthetic closure supports the implementation within the declared model. The next development step is to test instrument response and gas retrieval together on measured spectra. Operational monitoring will also require adequate sampling and alarm levels with calibrated false-alarm rates. Beyond verification, the capability would support research by providing an independent record of the stratosphere as outdoor experiments scale up. It should be in place well before any decision on deployment is considered.

\codedataavailability{The retrieval pipeline, the analysis scripts, and the derived data behind every figure, table, and quoted number of this paper, including the per-element ACE-FTS residual floors of Appendix~\ref{app:acefloor}, are available at \url{https://github.com/DoronKushnir/stardust-sai-monitor} (code under the Massachusetts Institute of Technology (MIT) license, derived data under Creative Commons Attribution 4.0 (CC~BY~4.0)). The state that matches this manuscript is the annotated tag \texttt{rc14-round118}, archived at Zenodo (\url{https://doi.org/10.5281/zenodo.24723226}). Its \texttt{MANIFEST.md} links every figure, table, and quoted number to the script, the inputs and the archived output that produce it, with the command that regenerates it, and \texttt{CHECKSUMS.sha256} covers every shipped data and reference file. The optical-constant files in Table~\ref{tab:optical_provenance} are shipped in \texttt{data/optics/} along with their source records. Third-party files keep the terms of their sources, which the repository lists file by file. Data from the proposed mission should likewise be openly available in near real time to all parties, so that any state or research group can independently interrogate the record. GloSSAC data are available from the National Aeronautics and Space Administration (NASA) Atmospheric Science Data Center; the ACE-FTS v5.2 Level-2 data, including the residual spectra and the ozone profiles used here, are distributed by the ACE-FTS team \mbox{\citep{ace_v52_residual_data}} and are not redistributed with the repository. The repository lists the 143 ensemble and 42 ash-flagged occultations and provides the script that rebuilds the extracts from the team's release. It ships the derived products of our analysis, namely the residual matrix of the ensemble on the common $2$~cm$^{-1}$ grid at $19$--$22$~km, the per-element residual floors, and the fit results; high-resolution transmission molecular absorption database (HITRAN) line data from hitran.org, downloaded by a script of the repository.}

\appendix
\section{Notation and conventions}
\label{app:notation}

This appendix collects the conventions used throughout the paper and the two notation tables. The appendices that follow use them without restating them.

\label{app:sampling_convention}

The term mean optical depth, $\langle\tau\rangle$, denotes the element average of resolved optical depth. It is the quantity used in the landscape and spectral-shape figures. Element optical depth is the measured $-\ln\langle \mathcal{T}\rangle$, with the response weighting the transmitted signal. Equal sub-elements with optical depths zero and four give $\approx0.675$ for the element observable and two for the mean optical depth.

The attenuated sample's photon-noise contribution grows as $e^{y/2}$. Detector specific detectivity $D^{*}$ is in cm\,Hz$^{1/2}$\,W$^{-1}$. Visible/NIR errors are fractional aerosol-extinction errors; mid-infrared floors are absolute optical depths or extinctions.

Altitudes are geometric. Tables~\ref{tab:notation_physical} and \ref{tab:notation_retrieval} collect the physical and retrieval notation, including quantities first introduced in tables. The background multiplier $b_\mathrm{bg}$, spatial enhancement $f_\mathrm{spatial}$, onion-peeling gain $g_\mathrm{peel}$, gas-prediction row $\bm h_\mathrm{gas}$ and visible/NIR noise multiplier $c_\mathrm{vis}$ have distinct roles. Cross sections $\sigma_R$, $\sigma_\mathrm{ext}$, $\langle\sigma_\mathrm{ext}\rangle$, $\sigma_{o,e}$ and $\sigma(\nu)$ have units of area. The geometric width $\sigma_\mathrm{psd}$ is dimensionless. Uncertainty symbols such as $\sigma(M)$, $\sigma_\alpha$ and $\sigma_{\mathrm{disc},i}$ instead carry the units of the quantity whose scatter they describe.

\begin{table*}[tp]
\centering\footnotesize
\caption{Physical notation. A unit of 1 denotes a dimensionless quantity. Length units are converted consistently within each expression. Chemical, mode, and wavelength subscripts qualify the same physical quantity; ordinary summation indices are local.}
\label{tab:notation_physical}
\begin{tabular}{p{7.2cm}p{5.0cm}p{3.7cm}}
\toprule
Quantity & Symbol & Units \\
\midrule
Wavelength; wavenumber & $\lambda$; $\nu$ & $\mu$m; cm$^{-1}$ \\
Temperature; pressure & $T$; $p$ & K; Pa (or stated hPa, atm) \\
Air number density; standard-air value & $n_\mathrm{air}$; $n_\mathrm{std}$ & m$^{-3}$ \\
Particle number density & $n_\mathrm{p}$ & m$^{-3}$ \\
Particle radius; geometric median radius & $r$; $r_\mathrm{med}$ & nm or $\mu$m \\
Geometric size-distribution width & $\sigma_\mathrm{psd}$ & 1 \\
Mean particle volume; material mass density & $\langle V\rangle$; $\rho$ & m$^3$; kg\,m$^{-3}$ \\
Aerosol burden; silica amplitude & $M$; $A_\mathrm{sil}$ & Tg (kg for $M_\mathrm{tot}$) \\
Acid mass fraction; Lorentz--Lorenz factor & $w_\mathrm{acid}$; $L_\mathrm{LL}$ & 1 \\
Complex material refractive index & $m_\mathrm{opt}=n+ik$ & 1 \\
Standard-air refractive index & $n_s$ & 1 \\
Extinction efficiency & $Q_\mathrm{ext}$ & 1 \\
Rayleigh; particle extinction cross sections & $\sigma_R$; $\sigma_\mathrm{ext}$ & m$^2$ \\
Size-averaged extinction cross section & $\langle\sigma_\mathrm{ext}\rangle$ & m$^2$ \\
Ordinary/extraordinary-ray cross sections & $\sigma_o$, $\sigma_e$ & m$^2$ \\
Gas absorption cross section; element mean & $\sigma(\nu)$; $\bar\sigma$ & cm$^2$ per molecule \\
Volume extinction; sulfate-channel extinction & $\alpha$; $s_k$ & m$^{-1}$ \\
Injected-aerosol extinction per burden & $t_k$ & m$^{-1}$\,Tg$^{-1}$ \\
Resolved optical depth; element optical depth & $\tau$; $y_i$ & 1 (quoted as OD) \\
Transmission; empirical residual ratio & $\mathcal{T}$; $\mathcal{T}_{\mathrm{res},i}$ & 1 \\
Solar spectral irradiance & $F_\odot(\lambda)$ & W\,m$^{-2}$\,$\mu$m$^{-1}$ \\
Line intensity, spectral-line index $l$ & $\mathcal{S}_l(T)$ & cm per molecule \\
Molecular mass; relative molecular mass & $m_\mathrm{mol}$; $\mu_\mathrm{mol}$ & kg; 1 \\
Doppler/Lorentz half-widths & $\gamma_\mathrm{D}$, $\gamma_\mathrm{L}$ & cm$^{-1}$ \\
Air-broadening temperature exponent & $n_\mathrm{br}$ & 1 \\
Geocentric radius; Earth's radius & $R_\mathrm{geo}$; $R_\oplus$ & m or km \\
Shell boundary/tangent geocentric radii & $R_\mathrm{bot}$, $R_\mathrm{top}$, $R_\mathrm{tan}$ & m or km \\
Ray chord length; ray--layer path matrix entry & $L_\mathrm{chord}$; $P_{ik}$ & m \\
Latitude; altitude & $\phi$; $z$ & degrees; km \\
Spatial signal enhancement; background multiplier & $f_\mathrm{spatial}$; $b_\mathrm{bg}$ & 1 \\ Monomer count & $N_\mathrm{mon}$ & 1 \\
Agglomeration mixing parameter & $a_\mathrm{agg}$ & 1 \\
Polarizability component, volume convention & $\alpha_{\mathrm{pol},j}$ & m$^3$ \\
\bottomrule
\end{tabular}
\end{table*}

\begin{table*}[tp]
\centering\footnotesize
\caption{Retrieval and diagnostic notation. OD is dimensionless. Mixed optical-depth and extinction rows retain their own units, so a covariance entry has the product of its row and column units. The units of a gain entry are output units divided by input units. Table-specific symbols retain the same definitions in the text.}
\label{tab:notation_retrieval}
\begin{tabular}{p{7.0cm}p{5.5cm}p{3.4cm}}
\toprule
Quantity & Symbol & Units \\
\midrule
Reference SNR of adopted radiometric surrogate & $S_\mathrm{ref}$ & 1 \\
Attenuated-sample SNR, hardware comparison & $S_\mathrm{att}=\mathcal{T}/\sigma_{\mathcal{T}}$ & 1 \\
Attenuated SNR of photon-like term alone & $S_{\mathrm{att,rad}}=S_\mathrm{ref}e^{-y/2}$ & 1 \\
Detector-only SNR & $S_\mathrm{det}$ & 1 \\
Onion-peeling noise amplification & $g_\mathrm{peel}$ & 1 \\
Gas-prediction gain row & $\bm h_\mathrm{gas}$ & output/input units \\
Unit selector row for element $i$ & $\bm u_i$ & 1 \\
Visible/NIR noise multiplier & $c_\mathrm{vis}$ & 1 \\
Fractional line-intensity error & $\epsilon_\mathrm{line}$ & 1 \\
Fractional visible/NIR extinction error & $\epsilon_\mathrm{vis}(\lambda)$, $\epsilon_{\mathrm{vis},k}$ & 1 \\
Measured discrepancy scatter at element $i$ & $\sigma_{\mathrm{disc},i}$ & OD \\
Independent per-line intensity scatter & $\sigma_\eta$ & 1 \\
Line-error covariance; entries & $\mathbf C_\mathrm{line}$; $C_{\mathrm{line},ij}$ & row-unit products \\
Discrepancy covariance entries & $C_{\mathrm{disc},ij}$ & OD$^2$ \\
Empirical spectral covariance & $\mathbf C_\mathrm{emp}$ & OD$^2$ \\
Spectral correlation length & $\ell_\lambda$ & $\mu$m \\
Empirical prediction error & $\epsilon_{\mathrm{pred},i}$ & OD \\
Ozone-profile scale & $a_{\mathrm{O}_3}$ & 1 \\
Empirical slant-to-shell conversion & $c_\mathrm{sh}$ & 1 \\
Detection significance multiplier & $z_\mathrm{det}$ & 1 \\
State and nuisance dimensions & $N_\mathrm{state}$, $N_\mathrm{nuis}$ & counts \\
Channel and spectral-element counts & $N_\mathrm{ch}$, $N_\mathrm{el}$ & counts \\
Occultations contributing to a floor estimate & $N_\mathrm{occ}$ & count \\
Soundings contributing to a seasonal statistic & $N_\mathrm{season}$ & count \\
Spectral resolving power & $R_\mathrm{spec}$ & 1 \\
Squared multiple correlation with background & $R_\mathrm{bg}^2$ & 1 \\
Silica/sulfate extinction contrast per burden & $\chi_k=t_k/s_k$ & Tg$^{-1}$ \\
Element spectral response & $w_i(\lambda)$ & relative response \\
Normalized spectral-bin weights & $\bm\omega_\mathrm{bin}$ & 1 \\
Normalized seasonal weights & $\bm\omega_\mathrm{season}$ & 1 \\
Mass standard deviation for occultation event $e$ & $\sigma_{M,e}$ & Tg \\
Standard deviations of mass, extinction, transmission & $\sigma(M)$, $\sigma_\alpha$, $\sigma_{\mathcal{T}}$ & Tg, m$^{-1}$, 1 \\
General retrieved parameter; transpose & $\theta$; $\top$ & parameter units; operator \\
\bottomrule
\end{tabular}
\end{table*}

\section{The forward model}
\label{app:forward}

This appendix specifies the forward model underlying each per-channel coefficient in the paper. It gives the transmission, the injected solid-aerosol layer and its normalization, the optical constants, and the calibrated sulfate background.

\subsection{Transmission and Rayleigh scattering}
The transmission at tangent altitude $z_i$ and wavelength $\lambda_j$ is $\mathcal{T}=\exp(-\tau)$, with the slant optical depth $\tau(z_i,\lambda_j)=\sum_k P_{ik}\,\alpha(z_k,\lambda_j)$, where $P_{ik}$ is the geometric path length of the ray through atmospheric layer $k$ and $\alpha$ is the total volume extinction coefficient of aerosol, Rayleigh scattering and the absorbing gases. The Rayleigh cross section $\sigma_R$ follows \citet{Bodhaine1999}, with the refractive index of standard air of \citet{PeckReeder1972} and the King factor of \citet{Bates1984}.

\subsection{Atmosphere model}

The United States Standard Atmosphere 1976 \citep{COESA1976} provides temperature and pressure profiles using the standard seven-layer piecewise-lapse-rate definition. Number density follows from the ideal gas law, $n_\mathrm{air}=p/(k_B T)$, where $n_\mathrm{air}$ is molecular number density, $p$ pressure, $T$ temperature and $k_B$ Boltzmann's constant. Two conventions follow from this choice and bound the results. Pressure--altitude--density conversions use the United States Standard Atmosphere at all latitudes, and the trace-gas absorption is evaluated with the Air Force Geophysics Laboratory (AFGL) United States standard gas profiles (a mid-latitude annual-mean ozone loading) at all latitudes; the slant ozone load above the $20$-km tangent, measured with the ACE-FTS ozone retrievals, is $\approx0.92$--$0.94$ of that profile in the subtropics and mid-latitudes and $\approx0.50$ inside the Antarctic vortex (Sect.~\ref{sec:2d}). Bins below $12$~km are excluded as cirrus-contaminated (the cloud-obscuration probability of Fig.~\ref{fig:2d_mass_contours} refines this cut in Sect.~\ref{sec:2d}).

\subsection{Solid-aerosol layer model}
\label{sec:sai_forward_model}

The thresholds use two sets of per-channel coefficients, the sulfate background $s_k = \alpha_\text{sulf}(z,\lambda_k)$ (Sect.~\ref{sec:sulfate_background_forward}) and the injected-aerosol response $t_k = \alpha_\text{sil}(z,\lambda_k)$ in m$^{-1}$\,Tg$^{-1}$, specified here.

\subsubsection{Lognormal particle size distribution}

\begin{figure*}[t]
\centering
\includegraphics[width=12cm]{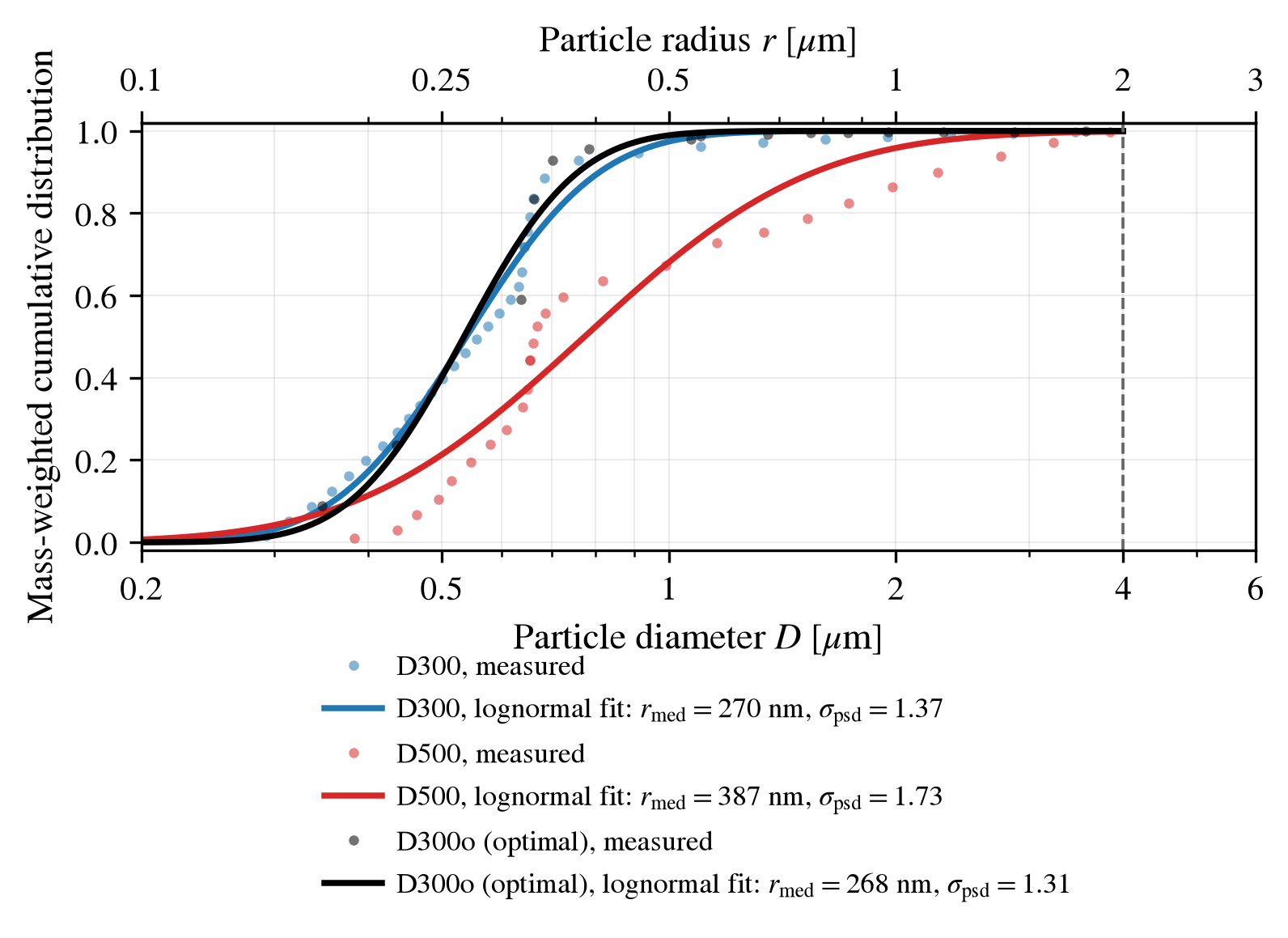}
\caption{Measured silica-dispersion size distributions of
\citet{Segev2026} (cases D300, D500 and D300o) as mass-weighted cumulative
distributions versus particle diameter, truncated at $4~\mu$m (removing $\approx10.0\,\%$ of the mass for D300, $\approx11.2\,\%$ for D500 and $\approx1.4\,\%$ for D300o) and renormalized, with their single-mode lognormal fits (parameters in the legend). The D300o fit ($r_\text{med}=268$~nm, $\sigma_\text{psd}=1.31$) is the baseline used throughout. The abscissa is the particle diameter, whereas the fitted $r_\text{med}$ in the legend is a radius.}
\label{fig:segev_psd}
\end{figure*}

The injected solid aerosol is described by a single-mode lognormal number distribution,
\begin{equation}
\frac{\mathrm{d}n_\mathrm{p}}{\mathrm{d}r}(r;\,r_\text{med},\sigma_\text{psd})
\;=\;
\frac{n_\mathrm{p}}{\sqrt{2\pi}\,r\,\ln\sigma_\text{psd}}
\exp\!\left[-\,\frac{\bigl(\ln(r/r_\text{med})\bigr)^2}
                     {2\,\ln^2\sigma_\text{psd}}\right],
\label{eq:lognormal}
\end{equation}
where $r$ is particle radius, $n_\mathrm{p}$ the total particle number density, and $\mathrm{d}n_\mathrm{p}/\mathrm{d}r$ its radius distribution. It is parametrized by the geometric median radius $r_\text{med}$ and the dimensionless width $\sigma_\text{psd}$. The baseline adopts the measured dispersed-silica size distribution of \citet{Segev2026} (their narrowest, ``optimal'' D300o dispersion),
\begin{equation}
r_\text{med}^\text{sil} = 268~\text{nm}, \qquad
\sigma_\text{psd}^\text{sil} = 1.31,
\end{equation}
obtained by fitting a single-mode lognormal to the measured mass-weighted cumulative distribution after truncating the large-particle tail above $4~\mu$m (Fig.~\ref{fig:segev_psd}), which holds $\approx1.4\,\%$ of the mass for the D300o dispersion ($\approx10.0\,\%$ for D300 and $\approx11.2\,\%$ for D500). At fixed spectral shape, restoring the removed tail at the same total mass lowers the per-teragram $8.80$-$\mu$m extinction by the removed fraction, $\approx1.4\,\%$ for the baseline dispersion and $\approx10$--$11\,\%$ for the others, because the tail contributes $\approx6$--$30$ times less extinction per kilogram at $8.80~\mu$m than the submicron mode; the thresholds rise by the same factors. The particles that hold the removed mass are larger than $10~\mu$m and leave a $1$-km shell within $\approx1.2$~days at $20$~km by Stokes settling with the Cunningham slip correction ($\approx5.7$~days for $4$-$\mu$m particles), so the tail is present only immediately after release. Calcite, dolomite and alumina reuse the same distribution, since no measured stratospheric dispersion exists for them (Sect.~\ref{sec:materials}). The mean particle volume follows from the third moment of
the lognormal,
\begin{equation}
\langle V\rangle
\;=\;
\frac{4\pi}{3}\,r_\text{med}^3 \,
\exp\!\bigl(\tfrac{9}{2}\,\ln^2\sigma_\text{psd}\bigr)
\;\approx\;
1.12\!\times\!10^{-19}~\text{m}^3
\qquad (268~\text{nm},\,1.31) .
\label{eq:meanV}
\end{equation}

\subsubsection{Vertical profile and mass closure}

The SAI layer is assumed to follow a \emph{constant mass mixing ratio} from the tropopause $z_\text{trop}=16$~km up to the pressure level $p_\text{top}=30$~hPa (which lies at $z_\text{top}\approx 24$~km in the United States Standard Atmosphere), so that
\begin{equation}
n_\mathrm{p}(z) \;=\; \kappa \cdot n_\text{air}(z)\,\mathbf{1}_{z_\text{trop}\le z\le
z_\text{top}}\,,
\label{eq:N0_shape}
\end{equation}
where $n_\text{air}(z)$ is the United States Standard Atmosphere number density and $\kappa$ is a dimensionless mixing-ratio constant fixed by mass closure. The indicator $\mathbf{1}$ is one inside the stated altitude interval and zero outside it; $R_\oplus$ below is Earth's radius. With the particle density $\rho$ of the material ($2200$~kg\,m$^{-3}$ for amorphous silica, $2710$ for calcite, $2860$ for dolomite and $3980$ for corundum alumina), the total stratospheric burden of the layer is
\begin{equation}
M_\text{tot}
\;=\;
4\pi\,
\rho\,
\langle V\rangle
\int_{z_\text{trop}}^{z_\text{top}}\! (R_\oplus+z)^2\,n_\mathrm{p}(z)\,\mathrm{d}z,
\label{eq:mass_closure}
\end{equation}
which is constrained to $M_\text{tot}=M^{\text{Tg}}\!\cdot\!10^{9}$~kg, with $M^{\mathrm{Tg}}$ the numerical burden in teragrams.
Solving Eq.~(\ref{eq:mass_closure}) for $\kappa$,
\begin{equation}
\kappa
\;=\;
\frac{M_\text{tot}}{
4\pi \rho\langle V\rangle
\int_{z_\text{trop}}^{z_\text{top}}\! (R_\oplus+z)^2\,n_\text{air}(z)\,\mathrm{d}z},
\end{equation}
which scales as $1/\rho$ between materials and, for silica, yields $\kappa \approx 5.0\!\times\!10^{-19}$ per Tg, fixing $n_\mathrm{p}(z\!=\!20~\text{km}) \approx
9.3\!\times\!10^{5}$~m$^{-3}$ per Tg.

For the reference silica distribution (median radius $268$~nm, geometric width $1.31$), $0.1$~Tg spread over the globe is about $0.09$ particles per cm$^3$ at $20$~km, a column of $\approx8\times10^{4}$ particles per cm$^2$ and $\approx9\,\%$ of the quiet background's particles larger than $0.15~\mu$m in radius at that altitude \citep{Deshler2003}; it adds $\approx16\,\%$ to the background's vertical optical depth at $525$~nm and $\approx33\,\%$ at the $8.80~\mu$m element, and corresponds to a global radiative forcing of $\approx-0.014$~W\,m$^{-2}$ (from the net conversion of Part~2, quoted for orientation; no result of this paper depends on it). At the sensitivity of $\approx0.12$~Tg per shell, the reference layer holds about $0.11$ particles per cm$^3$ at $20$~km and a column of $\approx9\times10^{4}$ particles per cm$^2$. A plume in the first one or two weeks after a release holds its mass in a much smaller volume, so its particle densities are far higher. Part~3 treats the detection of such a release.

\subsubsection{Mie integral and the $t_k$ coefficients}

For a polydisperse aerosol of number density $n_\mathrm{p}$ obeying Eq.~(\ref{eq:lognormal}), the volume extinction coefficient at wavelength $\lambda$ is the size-integrated Mie cross section,
\begin{equation}
\alpha(\lambda) \;=\; n_\mathrm{p}\, \langle\sigma_\text{ext}\rangle(\lambda),
\qquad
\langle\sigma_\text{ext}\rangle(\lambda)
\;=\;
\int_0^\infty\!\! \pi r^2\, Q_\text{ext}(x,m_\mathrm{opt})\,
\frac{1}{n_\mathrm{p}}\frac{\mathrm{d}n_\mathrm{p}}{\mathrm{d}r}\,\mathrm{d}r,
\label{eq:miekext}
\end{equation}
with size parameter $x=2\pi r/\lambda$ and complex refractive index $m_\mathrm{opt}=n+ik$ of the material. Here $n$ and $k$ are its real and imaginary parts and $i^2=-1$; $Q_\mathrm{ext}$ is the dimensionless extinction efficiency. These uses of $n$, $k$ and $i$ are distinct from the atmospheric density and discrete indices above. For silica this is the dataset used by \citet{Lederer2026}, comprising the \citet{Kitamura2007} optical constants ($0.1$--$20~\mu$m) extended into the far infrared by the \citet{Popova1972} tabulation ($7$--$50~\mu$m), stitched at $20~\mu$m, so no extrapolation is needed across the detection channels; the \citet{Franta2016} tabulation agrees to a few per cent and is retained as a sensitivity check (Appendix~\ref{app:sensitivity}). The three alternative materials are uniaxial crystals, entered through the effective index whose Clausius--Mossotti factor is the orientation average of the ordinary- and extraordinary-ray factors, $[2(\varepsilon_o-1)/(\varepsilon_o+2)+(\varepsilon_e-1)/(\varepsilon_e+2)]/3$, with $\varepsilon_o$ and $\varepsilon_e$ the ordinary- and extraordinary-axis relative permittivities (Sect.~\ref{sec:materials}). We use calcite from the Lorentz-oscillator fits of \citet{Long1993} (evaluated from $0.1$ to $1000~\mu$m, whose visible indices are those of the oscillator model, $n_o\approx1.62$ and $n_e\approx1.47$ at $589$~nm against the handbook $1.66$ and $1.49$), dolomite from \citet{Querry1987} ($2.5$--$40$ and $2.5$--$50~\mu$m for the two rays, likewise extended), and alumina from the sapphire study of \citet{Querry1985} ($0.21$--$55.6~\mu$m, with the Kramers--Kronig noise floor of $k$ set to zero below $6~\mu$m, where sapphire is transparent).

\begin{figure*}[t]
\centering
\includegraphics[width=17cm]{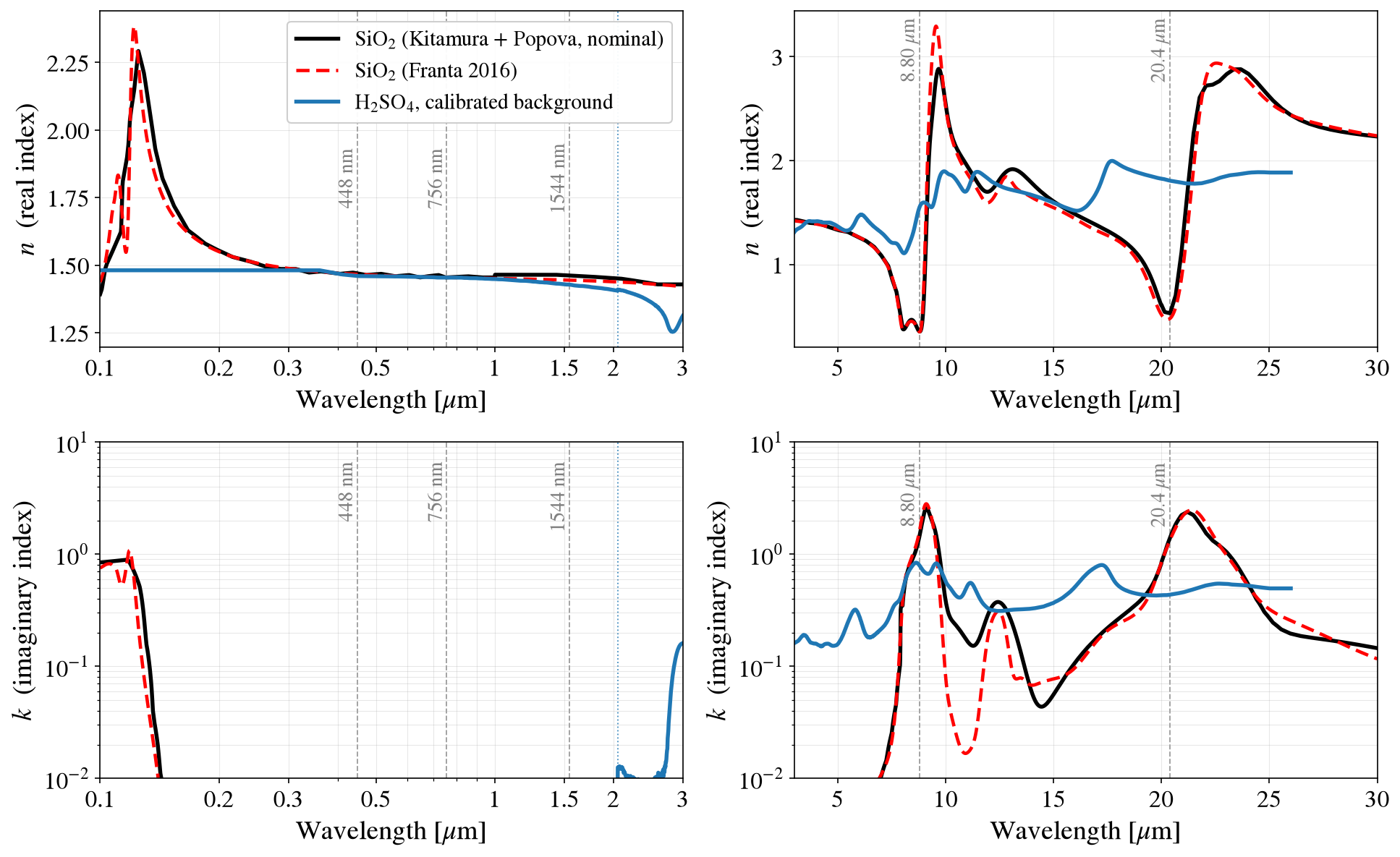}
\caption{Real ($n$, top) and imaginary ($k$, bottom) parts of the refractive index of silica (black; Kitamura to $20~\mu$m, Popova beyond; Franta red dashed) and of the sulfuric-acid optics of the calibrated background (blue; Lund Myhre $65$ weight percent (wt\,\%), $223$~K above $2.05~\mu$m, Palmer--Williams corrected to $215$~K below), in the visible/NIR (left) and the mid-infrared (right). Vertical dashed lines mark the three Wrana channels and the two silica reststrahlen bands.}
\label{fig:ri_compare}
\end{figure*}

Figure~\ref{fig:ri_compare} shows the silica and sulfuric-acid optical constants as the model uses them.

Table~\ref{tab:optical_provenance} records the source, file, wavelength range, measurement temperature, interpolation, and density of every optical-constant set in the paper.

\begin{table*}[t]
\centering
\caption{Optical constants and densities of the forward model, with source tabulation, file in the repository, tabulated wavelength range, measurement temperature, interpolation/extrapolation as implemented, and the solid density used in the mass closure. All mineral tabulations are room-temperature laboratory data; the three uniaxial minerals enter through their ordinary ($o$) and extraordinary ($e$) ray tables (Sect.~\ref{sec:materials}). Interpolation is linear in wavelength for the real and imaginary parts of the refractive index, $n$ and $k$, separately. Here $T$ is temperature, $\rho$ is material density; ``held'' means the end value is used outside the table.}
\label{tab:optical_provenance}
\scriptsize
\setlength{\tabcolsep}{3pt}
\begin{tabular}{>{\raggedright\arraybackslash}p{1.5cm} >{\raggedright\arraybackslash}p{4.4cm} >{\raggedright\arraybackslash}p{3.6cm} >{\raggedright\arraybackslash}p{1.8cm} >{\raggedright\arraybackslash}p{1.1cm} >{\raggedright\arraybackslash}p{2.2cm} r}
\toprule
Material & Source & File (\texttt{data/optics/} of the public repository; \texttt{CSVFiles/} in the working tree) & Range [$\mu$m] & $T$ [K] & Interp./extrap. & $\rho$ [kg\,m$^{-3}$] \\
\midrule
Silica (amorphous) & \citet{Kitamura2007} $0.1$--$20$ + \citet{Popova1972} $7$--$50$, stitched at $20$ & \texttt{SiO2\_KitamuraPopova.yml} & 0.1--50 & room & linear; linear beyond ends (unused) & 2200 \\
 & alternative \citet{Franta2016} & \texttt{SiO2\_Franta2016.yml} & 0.0248--125.1 & room & linear & -- \\
Sulfuric acid & \citet{LundMyhre2003} $65$~wt\,\% (quiet); $72$~wt\,\% (post--Hunga Tonga bracket) & \texttt{myhreh2so4set4.dat}, \texttt{set3.dat} & 2.05--26 (used) & 223; 213 & linear; held beyond $26~\mu$m & -- \\
 & \citet{Biermann2000} $70$~wt\,\% (optics bracket) & \texttt{h2so4T215.biermann} & 2.05--26 (used) & 215 & linear & -- \\
 & \citet{PalmerWilliams1975}, Lorentz--Lorenz to $215$~K & \texttt{palmer\_williams\_75\_*.csv} & 0.30--2.04 & 300$\to$215 & linear & -- \\
Calcite & \citet{Long1993} oscillator fits, $o$ and $e$ rays & \texttt{calcite\_optical\_*Ray.csv} & 0.1--1000 & room & linear; held beyond ends & 2710 \\
Dolomite & \citet{Querry1987}, $o$ ($2.5$--$40$) and $e$ ($2.5$--$50$) rays; flat visible at handbook indices & \texttt{dolomite\_optical\_*Ray.csv} & 0.2--40 ($o$), 0.2--50 ($e$) & room & linear; held beyond ends & 2860 \\
Alumina & \citet{Querry1985} sapphire, $o$ and $e$ rays; $k=0$ below $6~\mu$m & \texttt{alumina\_optical\_*Ray.csv} & 0.21--55.56 & room & linear; held beyond ends & 3980 \\
\bottomrule
\end{tabular}
\end{table*} 

The Mie efficiency $Q_\text{ext}(x,m_\mathrm{opt})$ is evaluated with the Bohren--Huffman series \citep{BohrenHuffman1983}, truncated at $N_\mathrm{stop} = \lfloor x + 4x^{1/3} + 2\rfloor$ \citep{Wiscombe1980}, and the size integral of Eq.~(\ref{eq:miekext}) is evaluated by trapezoid quadrature on a logarithmic radius grid from $1$~nm to $10~\mu$m. Combining Eqs.~(\ref{eq:N0_shape})--(\ref{eq:miekext}),
\begin{equation}
t_k(z) \;\equiv\;
\frac{\partial\alpha(z,\lambda_k)}{\partial M^{\text{Tg}}}
\;=\;
\Bigl[\,\kappa\,n_\text{air}(z)\,\Bigr]\,
\langle\sigma_\text{ext}\rangle(\lambda_k;\,r_\text{med}^\text{sil},
\sigma_\text{psd}^\text{sil},\,m_\mathrm{opt}(\lambda_k))\,.
\label{eq:tk}
\end{equation}
Here $\kappa$ is evaluated for $M_\text{tot}=1$~Tg; since $\kappa\propto M_\text{tot}$ by Eq.~(\ref{eq:mass_closure}), $t_k$ is the extinction per teragram and depends only on the vertical-profile \emph{shape} ($z_\text{trop}$, $z_\text{top}$), the size-distribution parameters $(r_\text{med}^\text{sil},\sigma_\text{psd}^\text{sil})$, and the material's density and refractive index; its spectral shape is a Mie cross-section ratio and its magnitude scales as $1/\rho$.

\subsection{The sulfate background $s_k$}
\label{sec:sulfate_background_forward}

Bimodal size distributions of sulfate and smoke have been retrieved from the SAGE~III/ISS channels \citep{Bagadia2026}. The sulfate background enters Eq.~(\ref{eq:fwd_4p}) as two columns, $s_k^\text{f}$ and $s_k^\text{c}$, each an analogous Mie integral over its own lognormal mode, the fine mode ($r_\text{med}=60$~nm, $\sigma_\text{psd}=1.6$) and the coarse mode ($1.5~\mu$m, $\sigma_\text{psd}=1.8$) of the calibrated two-component background (Sect.~\ref{sec:calibrated_background}), with two differences from the injected layer. First, the absolute amplitude of each mode is not free. It is calibrated by requiring the mode to reproduce its prescribed share ($\approx82.1$ and $\approx17.9\,\%$) of the GloSSAC $525$-nm extinction profile at every altitude,
\begin{equation}
n_\mathrm{p}^{\text{f,c}}(z) \;=\;
\frac{f_{\text{f,c}}\;\alpha^\text{GloSSAC}(z,\lambda_\text{ref}=525~\text{nm})}
     {\langle\sigma_\text{ext}\rangle\bigl(525~\text{nm};\, r_\text{med}^{\text{f,c}},
                                          \sigma_\text{psd}^{\text{f,c}},
                                          m_{\mathrm{opt,H_2SO_4}}\bigr)},
\label{eq:N0_sulf}
\end{equation}
Here $f_\mathrm{f,c}$ are the fine/coarse extinction fractions, $\alpha^\mathrm{GloSSAC}$ is the measured extinction, $\lambda_\mathrm{ref}$ the reference wavelength and $m_{\mathrm{opt,H_2SO_4}}$ the droplet refractive index. Thus, the two modes share the observed vertical shape and partition the observed $525$-nm extinction, and the spectral dependence elsewhere, in particular the mid-infrared spectrum, which fixes the partition (Appendix~\ref{app:acefloor_anchor}), is predicted by the Mie integral. Second, the droplet optical constants $m_{\mathrm{opt,H_2SO_4}}(\lambda)$ are a splice of two laboratory tables. Above $2.05~\mu$m the $65$~wt\,\%, $223$-K member of \citet{LundMyhre2003} (the member selected by the mid-infrared calibration; the $72$~wt\,\%, $213$-K member and the \citealp{Biermann2000} $70$~wt\,\%, $215$-K tabulation are the brackets of Appendix~\ref{app:sensitivity}), and below it the visible/near-infrared table of \citet{PalmerWilliams1975}, measured at $300$~K and corrected to the lower-stratospheric $215$~K by the Lorentz--Lorenz relation \citep{SteeleHamill1981}. Writing $L_\mathrm{LL}=(n^2-1)/(n^2+2)$, the molar refraction $L_\mathrm{LL}/\rho$ is approximately temperature-independent at fixed composition, so
\begin{equation}
    L_\mathrm{LL}(T) = L_\mathrm{LL}(300\,\mathrm{K})\,\frac{\rho(T)}{\rho(300\,\mathrm{K})},
    \qquad
    n(T) = \sqrt{\frac{1 + 2L_\mathrm{LL}(T)}{1 - L_\mathrm{LL}(T)}},
    \label{eq:lorentz_lorenz}
\end{equation}
where only the density ratio enters, taken from the low-temperature polynomial of \citet{Myhre1998} (whose published $j=4$ coefficients must be read as $\times10^{-9}$, not the printed $\times10^{-7}$, to reproduce their own tabulated densities). The imaginary part is negligible across the visible/near-infrared channels \citep{PalmerWilliams1975}. The temperature mismatch across the splice ($215$ K versus $ 223$ K) changes the visible index by less than $1\,\%$.

\subsection{Anchors and brackets of the calibrated two-component background}
\label{sec:glossac_anchors}
\label{sec:empirical_calibration}
\label{sec:mass_integration}
\label{sec:calibrated_background}
 
\begin{figure}[t]
    \centering
    \includegraphics[width=12cm]{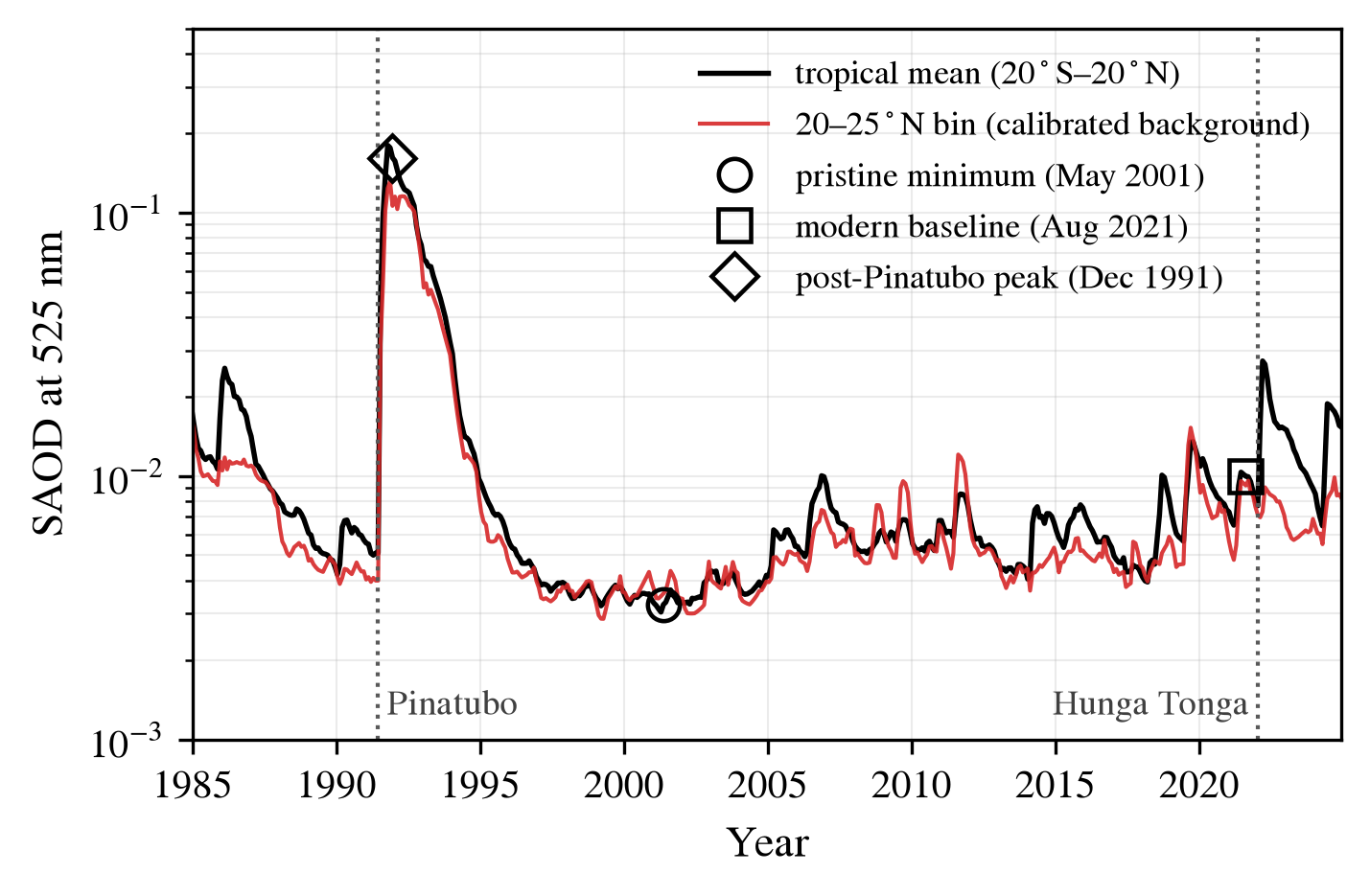}
    \caption{GloSSAC~V2.23 stratospheric aerosol optical depth at
             525~nm \citep{Thomason2018}, tropical mean ($20^\circ$N--$20^\circ$S) and the
             $20$--$25^\circ$\,N bin that anchors the calibrated background. The markers show the pristine
             minimum, a modern baseline and the post-Pinatubo peak; dotted
             lines mark the Pinatubo (June 1991) and Hunga Tonga (January 2022) eruptions.}
    \label{fig:glossac_saod}
\end{figure}

The stratospheric aerosol reservoir spans roughly two orders of magnitude in optical depth depending on recent volcanic activity. In the deseasonalized, area-weighted tropical stratospheric aerosol optical depth (SAOD) of GloSSAC~V2.23 \citep{glossac_v223_data} \citep[$20^\circ$N--$20^\circ$S, integrated from the climatological tropopause upward;][Fig.~\ref{fig:glossac_saod}]{Thomason2018} the pristine minimum (May 2001) is $\mathrm{SAOD}_{525}\approx0.003$, a modern baseline modulated by moderate volcanic activity (August 2021) $\approx0.010$, and the peak following the Mt.~Pinatubo eruption (December 1991) $\approx0.161$. The $20$--$25^\circ$N bin that anchors the calibrated background follows the tropical record through these states (Fig.~\ref{fig:glossac_saod}). The band is also a relevant place to monitor, because it lies on the populated flank of the steady-state silica field of Sect.~\ref{sec:2d} rather than in the deep tropics where that field is thinnest. In the post--Hunga Tonga years, it saw about half the tropical-mean loading, which is why the post--Hunga Tonga fit in Appendix~\ref{app:acefloor_anchor} serves as a microphysics bracket rather than a second nominal state.

The background of the detection analysis is the two-component model of Sect.~\ref{sec:sulfate_background_forward}, calibrated at both ends of the spectrum. Its $525$-nm amplitude and vertical profile are the GloSSAC~V2.23 median at $20$--$25^\circ$\,N over the quiet 2016.5--2018.5 epoch \citep{glossac_v223_data}, all calendar months, $\mathrm{SAOD}_{525}\approx0.0045$ (zero below $16$~km), through Eq.~(\ref{eq:N0_sulf}); its mid-infrared spectrum is fitted to the ACE-FTS residual record of Appendix~\ref{app:acefloor}, which fixes the partition between the modes (Appendix~\ref{app:acefloor_anchor}). The band is where the microphysics is calibrated. Over the quiet epoch, it tracks the tropical mean of Fig.~\ref{fig:glossac_saod} to $\approx2\,\%$ (medians $\approx0.0045$ against $\approx0.0046$), and the June--August median, the ACE-FTS sampling season, differs from the all-month value by $\approx4\,\%$. Only the $525$-nm amplitude and profile are taken from GloSSAC, not its size information. Restricting the epoch to 2017.5--2018.5, after SAGE~III/ISS entered the record, leaves the median unchanged at $\approx0.0045$.

Two closure checks tie the assembled model back to its two calibration records. At a $20.5$-km tangent, its $525$-nm slant optical depth is $\approx0.217$, within $6\,\%$ of the matched GloSSAC anchor of the ACE-FTS quiet epoch ($\approx0.206$), and its $8.80$-$\mu$m element optical depth per unit $525$-nm anchor agrees with the anchor-constrained ACE-FTS fit to $\approx6\,\%$. It carries the factor $\approx2.0$--$2.9$ mid-infrared excess over a single-mode model that Sect.~\ref{sec:demo} measures (Fig.~\ref{fig:ace_mir_aerosol}).

\begin{sloppypar}
The calibration brackets used in Appendix~\ref{app:sensitivity} are the post--Hunga Tonga microphysics (the $72$~wt\,\%, $213$-K member; $100$-nm, $\sigma_\text{psd}=1.5$ fine mode carrying $\approx95.6\,\%$ of the $525$-nm extinction, coarse share $\approx4.4\,\%$) and the member-optics swap (\mbox{\citealp{Biermann2000}}, $70$~wt\,\%, $215$~K, with the quiet modes and split), both evaluated on the same quiet profile so that the differences isolate the microphysics; the loading itself is scanned separately in Appendix~\ref{app:sensitivity}.
\end{sloppypar}

\label{app:fisher_band}

\section{The visible/near-infrared error model}
\label{app:validation}

This appendix gives the visible/near-infrared error model. It covers the transmission floor of a self-calibrated occultation, its propagation through the onion-peel inversion, and the Level-2 uncertainties of the SAGE~III/ISS product adopted as the per-channel errors, following the SAGE~III ATBD \citep{sage3_atbd}.

\label{sec:refractive_index}
\subsection{Slant-path optical-depth error}
\label{sec:slant_error}

Following the ATBD Level~1B specification of $0.05\,\%$ transmission precision, we adopt $\mathrm{SNR}=2000$ for all channels and all $0.5$-km bins. This is a systematic floor rather than a photon limit; the solar flux would support a far higher SNR, and the floor is set by instrument systematics whose attribution is not established \citep{Chu1989,sage3_atbd}. Following \citet{Wrana2021,Wrana2023}, the errors are taken uncorrelated between altitude bins and channels, $\sigma_{\mathcal{T}_i}/\mathcal{T}_i = 1/\mathrm{SNR}$, with $\mathcal{T}_i$ the transmission of sample $i$ and $\sigma_{\mathcal{T}_i}$ its standard deviation; a systematic of this kind is likely correlated in both, which would change the scaling with bin size, and quantifying that needs its power spectrum. Independent channel errors are an idealization that favors visible/NIR separation, since part of a focal plane's systematic floor is likely common to its channels. The visible/NIR channel errors themselves are the Level-2 uncertainties of Table~\ref{tab:combined}.

The aerosol slant-path optical depth is obtained from the measured transmission $\mathcal{T} = I/I_0$, with $I$ the attenuated and $I_0$ the reference intensity, by subtracting the known Rayleigh contribution.
\begin{equation}
    \tau_\mathrm{aer} = -\ln \mathcal{T} - \tau_\mathrm{Ray}.
    \label{eq:tau_aer}
\end{equation}
Two error sources enter. Measurement noise gives a constant absolute error $\sigma_{\tau_\mathrm{aer}}^\mathrm{noise} = 1/\mathrm{SNR}$. The Rayleigh term carries the fractional error $\varepsilon_R$ of the atmospheric density; the ATBD does not specify it, and we adopt $\varepsilon_R = 0.4\,\%$, inferred from the Rayleigh-dominated $384$ and $448$~nm channels of the Level-2 product (Table~\ref{tab:combined}, Sect.~\ref{sec:wrana_comparison}). In quadrature,

\begin{equation}
    \sigma_{\tau_\mathrm{aer}} =
    \sqrt{
        \left(\frac{1}{\mathrm{SNR}}\right)^2
        +
        \left(\varepsilon_R\,\tau_\mathrm{Ray}\right)^2
    },
    \label{eq:sigma_delta}
\end{equation}
and the fractional error is
\begin{equation}
    \frac{\sigma_{\tau_\mathrm{aer}}}{\tau_\mathrm{aer}} =
    \sqrt{
        \left(\frac{1}{\mathrm{SNR}\cdot\tau_\mathrm{aer}}\right)^2
        +
        \left(\frac{\varepsilon_R\,\tau_\mathrm{Ray}}{\tau_\mathrm{aer}}\right)^2
    }.
    \label{eq:error_formula}
\end{equation}

\subsection{Vertical extinction-profile error}
\label{sec:vertical_error}

The vertical extinction profile is retrieved from the slant-path optical depths by onion-peeling from the top \citep{sage3_atbd}, $\boldsymbol{\alpha}=\mathbf{G}\boldsymbol{\tau}_\mathrm{aer}$, with $\mathbf{G}=\mathbf{P}^{-1}$ the inverse of the matrix of chord lengths through the spherical shells (Appendix~\ref{app:forward}). For slant errors independent between tangent heights, the extinction error of shell $k$ is
\begin{equation}
    \sigma_{\alpha_k} \approx \frac{g_\mathrm{peel}\,\sigma_{\tau_k}}{P_{kk}},
    \qquad g_\mathrm{peel} \approx 1.10,
    \qquad
    P_{kk} \approx 2\sqrt{2\,R_\oplus\,\Delta z},
    \label{eq:ext_error}
\end{equation}
where $P_{kk}=2\sqrt{2R_\oplus\Delta z}\approx160$~km is the self-layer path for $\Delta z=0.5$~km and $R_\oplus=6371$~km, about $300$ times the shell thickness and independent of altitude, and $g_\mathrm{peel}$ is the amplification of independent slant errors by onion-peeling. The adjacent-shell gain ratio is exactly $G_{k,k+1}/G_{kk}=-P_{k,k+1}/P_{k+1,k+1}$. In the thin-shell limit, $P_{k,k+1}/P_{kk}=\sqrt{2}-1\approx0.414$, independent of altitude, shell thickness, and wavelength, so the two dominant terms give a factor $\approx1.082$, and the remaining off-diagonal terms add a further $\approx2.7\,\%$ of the variance. The exact row norm of $\mathbf{G}$ from the inverted path matrix, $|G_k|\approx6.86\times10^{-6}$~m$^{-1}$ per unit optical depth at $20$~km, gives $g_\mathrm{peel}=P_{kk}\,|G_k|\approx1.10$, the value adopted throughout. Equation~(\ref{eq:ext_error}) with this $g_\mathrm{peel}$ agrees with the full numerical propagation to $\approx2\,\%$ at all altitudes.

\subsection{Comparison with the operational SAGE~III/ISS data product}
\label{sec:wrana_comparison}

Table~\ref{tab:combined} lists the Level-2 relative extinction uncertainties of the SAGE~III/ISS product at $20$~km \citep[version~5.1, as tabulated by][]{Wrana2021}, the visible/NIR per-channel errors adopted throughout (Table~\ref{tab:input}), beside the prediction of Eqs.~(\ref{eq:error_formula}) and (\ref{eq:ext_error}) with $g_\mathrm{peel}\approx1.10$. The two Rayleigh-dominated channels agree with the prediction ($\approx5.0$ and $\approx3.4\,\%$ predicted, $\approx5.3$ and $\approx4.0\,\%$ observed) and fix $\varepsilon_R=0.4\,\%$; the other channels lie above it, which is why the observed values are used. The derivation supplies what the product table cannot, the transmission floor of Eq.~(\ref{eq:alpha_min}) for channels the product does not have and the onion-peel conversion of every optical-depth floor. The version~6.0 release of March 2025 \citep{sage3_rn6} raises the Level-2 uncertainties by $\approx5$--$20\,\%$ (an exoatmospheric-scan term and pixel-group covariances) and mitigates, within the scope stated in its release notes, the Chappuis-band bias behind the $602$ and $676$~nm entries; the thresholds are insensitive to this (a factor of four in the visible/NIR errors moves the band threshold by less than one per cent, Appendix~\ref{app:sensitivity}), and the visible/NIR-only thresholds of Sect.~\ref{sec:problem} scale in proportion. The version~6.0 files also include the aerosol/cloud flags from \citet{Kovilakam2023} and the particle-size products from \citet{Knepp2024}.

\begin{table*}[t]
    \centering
    \caption{SAGE~III/ISS aerosol retrieval channels, observed Level~2
             fractional extinction uncertainties at 20~km \citep{Wrana2021} (version~5.1; the version~6.0 product raises them by $\approx5$--$20\,\%$ and mitigates the Chappuis-band aerosol bias behind the $602$ and $676$~nm entries, Sect.~\ref{sec:wrana_comparison}), and the analytical prediction of the budget of Sects.~\ref{sec:slant_error}--\ref{sec:vertical_error} ($\mathrm{SNR}=2000$, $\varepsilon_R=0.4\%$, $P_{kk}\approx160$~km, $g_\mathrm{peel}\approx1.10$). The extinction $\alpha_k$ is read from the ATBD profile at 20~km using the altitude-dependent \r{A}ngstr\"om relation (exponent $\approx 1.73$ at 20~km); $\tau_\mathrm{Ray}$ is the full spherical limb integral at 20~km tangent altitude. All $\alpha_k$, $\tau_\mathrm{Ray}$ and percentage entries are rounded model results or measured statistics.}
    \label{tab:combined}
    \begin{tabular}{rrrrrl}
        \toprule
        $\lambda$ (nm) & $\alpha_k$ (m$^{-1}$) & $\tau_\mathrm{Ray}$ &
        Predicted (\%) & Observed (\%) & Comment \\
        \midrule
        384  & $1.0\times10^{-6}$ & 1.83 &  5.0 & 5.3  & Rayleigh-dominated \\
        448  & $7.8\times10^{-7}$ & 0.96 &  3.4 & 4.0  & Rayleigh-dominated \\
        521  & $6.0\times10^{-7}$ & 0.52 &  2.5 & 5.7  & \\
        602  & $4.7\times10^{-7}$ & 0.29 &  1.8 & 15.9 & O$_3$ Chappuis band \\
        676  & $3.8\times10^{-7}$ & 0.18 &  1.6 & 9.1  & O$_3$ Chappuis band \\
        756  & $3.2\times10^{-7}$ & 0.11 &  1.4 & 3.2  & \\
        869  & $2.5\times10^{-7}$ & 0.065&  1.5 & 4.0  & \\
        1021 & $1.9\times10^{-7}$ & 0.034&  1.9 & 4.5  & \\
        1544 & $9.1\times10^{-8}$ & 0.006&  3.8 & 8.8  & Indium gallium arsenide detector \\
        \bottomrule
    \end{tabular}
\end{table*}

\subsubsection[Channel selection]{Channel selection}
\label{app:fisher_measurement} 

For the three channels of Sect.~\ref{sec:problem_measurement} ($448$, $756$, $1544$~nm; \citealp{Wrana2021}), the per-channel absolute extinction errors at $z=20$~km are
\begin{equation}
\sigma_k \;\approx\; \bigl(\,2.47\!\times\!10^{-8},\; 7.19\!\times\!10^{-9},\;
                       9.26\!\times\!10^{-9}\,\bigr)~\text{m}^{-1},
\label{eq:sigma_k}
\end{equation}
taken as is from the observed \citet{Wrana2021} Level~2 fractional uncertainties at $z=20$~km ($\approx4\,\%$, $\approx3\,\%$, and $\approx9\,\%$, Table~\ref{tab:combined}) multiplied by the background extinction at each channel. These are aerosol-extinction errors of the SAGE~III/ISS Level-2 product, not its transmission noise alone, taken on the native $0.5$-km grid and not rescaled with SNR or vertical bin.

The analysis retains its observed errors rather than assigning identical errors to all flown bands. Treating channels as independent favors the visible/NIR comparison because part of a focal plane's systematic floor can be common.

\subsection{Detection limit and minimum detectable aerosol optical depth}
\label{sec:detection}

One number from this budget is used throughout. At high altitudes, where Rayleigh uncertainty is negligible and $\sigma_{\tau_k} \approx 1/\mathrm{SNR}$, the minimum resolvable extinction per layer at an $z_\mathrm{det}$-standard-deviation significance level is
\begin{equation}
    \alpha_k^\mathrm{min} = \frac{g_\mathrm{peel}\,z_\mathrm{det}}{\mathrm{SNR}\cdot P_{kk}}
    \approx \frac{1.10\,z_\mathrm{det}}{\mathrm{SNR}\cdot 2\sqrt{2\,R_\oplus\,\Delta z}},
    \label{eq:alpha_min}
\end{equation}\label{eq:alpha_floor}
giving $\alpha^\mathrm{min} \approx 3.4\times10^{-9}$~m$^{-1}$ for $\mathrm{SNR}=2000$, $\Delta z = 0.5$~km, and $z_\mathrm{det}=1$, the floor below which no channel error is allowed to fall (Table~\ref{tab:input}).

The floor is independent of altitude and scales as $\sigma_\alpha \propto \mathrm{SNR}^{-1}\,(\delta z)^{-1/2}$, where $\delta z=\Delta z$ is the shell thickness. The same per-sample noise, $\sigma_\tau = 1/\mathrm{SNR} = 5\times10^{-4}$ at $\mathrm{SNR}=2000$, sets the scale of the radiometric term of the mid-infrared model (Table~\ref{tab:error_budget}).
\section{The aerosol-only marginalized bound and channel comparisons}
\label{app:fisher}

This appendix defines the aerosol-only measurement and estimation model, in which the trace gases are taken as removed, and each channel delivers an aerosol extinction with an independent error, used for the channel comparisons of Sect.~\ref{sec:problem_degeneracy} and of this appendix. It gives the linearized forward model and its inputs (the per-channel errors are in Appendix~\ref{app:validation}), and the Fisher-information derivation of the marginalized bound, Eq.~(\ref{eq:tperp}), in which the six parameters of the two-component sulfate background (Sect.~\ref{sec:calibrated_background}) are free nuisance parameters. It then compares visible/NIR and mid-infrared channel rosters, including a single mid-infrared element and a mid-infrared continuum channel.

\subsection{Linearized forward model}
\label{app:fisher_forward}

At each channel, the measured aerosol extinction is modeled as the multi-component superposition of Eq.~(\ref{eq:fwd_4p}) (Sect.~\ref{sec:problem_background}), with $n_k \sim \mathcal{N}(0,\sigma_k^2)$ (a normal distribution of zero mean and variance $\sigma_k^2$), independent measurement noise with the errors of Eq.~(\ref{eq:sigma_k}). The parameter vector is $\bm{x}=(\bm{b},\,A_\text{sil})$ of length $N_\mathrm{state}=N_\mathrm{nuis}+1$, where $\bm{b}$ collects the $N_\mathrm{nuis}$ free background (nuisance) parameters of the fit convention in use (Sect.~\ref{sec:problem_background}). For the calibrated two-component background $\bm{b}=(A_\text{f},\,\allowbreak A_\text{c},\,\allowbreak r_\text{med}^\text{f},\,\allowbreak \sigma_\text{psd}^\text{f},\,r_\text{med}^\text{c},\, \sigma_\text{psd}^\text{c})$, $N_\mathrm{nuis}=6$, six nuisance parameters; with the silica amplitude the fit has seven, and the ACE-FTS null test of Sect.~\ref{sec:demo} adds a self-calibration constant as an eighth. The general-$N_\mathrm{nuis}$ notation is kept because the degenerate cases discussed in the text (a single-amplitude background, or the amplitudes without shape terms) are the same construction with fewer columns. Linearizing about the nominal background gives the Jacobian
\begin{equation}
\mathbf{J}
\;=\;
\Bigl[\,
\bm{s}_\text{f}\;\big|\;\bm{s}_\text{c}\;\big|\;
\partial_{r_\mathrm{med}}\bm{s}_\text{f}\;\big|\;\partial_{\sigma_\mathrm{psd}}\bm{s}_\text{f}
\;\big|\;\cdots\;\big|\;\bm{t}\,
\Bigr]
\;\in\;\mathbb{R}^{N_\mathrm{ch}\times N_\mathrm{state}},
\qquad
\mathbf{F} = \mathbf{J}^{\top}\!\,\mathbf{C}_n^{-1}\,\mathbf{J},
\end{equation}
where $N_\mathrm{ch}$ is the number of channels and $N_\mathrm{state}$ the state dimension. Superscript $\top$ denotes transpose and $\mathbb{R}^{N_\mathrm{ch}\times N_\mathrm{state}}$ real matrices of that size. The columns $\partial_{r_\mathrm{med}}\bm s$ and $\partial_{\sigma_\mathrm{psd}}\bm s$ are derivatives with respect to median radius and geometric width, respectively; The noise covariance is $\mathbf{C}_n=\mathrm{diag}(\sigma_k^2)$; $\mathbf{F}$ is the Fisher information matrix, $\bm{s}_\text{f}$ and $\bm{s}_\text{c}$ are the per-channel extinction spectra of the fine and coarse components at their nominal amplitudes, and the PSD columns are finite-difference derivatives at fixed $525$-nm extinction share. The whitened columns are unit-normalized before the Fisher matrix is formed and the silica normalization is undone on the marginal error. Table~\ref{tab:input} collects the numerical inputs at $z=20$~km for the calibrated background, the reference case of Sects.~\ref{sec:problem} and \ref{sec:solution}. The table also lists the $869$, $1021$ and $1250$~nm extensions of the triplet; the channel-count scan uses the log-spaced sets of Appendix~\ref{app:fisher_logspaced}.

\begin{table*}[t]
\centering
\caption{Forward-model inputs at $z=20$~km for the calibrated two-component background (Sect.~\ref{sec:calibrated_background}), giving fine-mode, coarse-mode, and total sulfate extinction, per-Tg silica extinction, and the adopted errors. Here $s_k=s_k^\mathrm{f}+s_k^\mathrm{c}$ is the total sulfate extinction and $\sigma_k$ its adopted measurement error; $t_k$ is silica extinction per Tg at wavelength $\lambda_k$. The visible/NIR errors are the measured fractional uncertainties applied to the total, bounded below by the $\mathrm{SNR}=2000$ floor; the $8800$-nm row gives the extinctions of the single $0.1$-$\mu$m element at the reststrahlen peak for reference; the threshold analysis of Sect.~\ref{sec:solution_threshold} uses the resolved-band elements and their errors (Table~\ref{tab:error_budget}, Appendix~\ref{app:tracegas_measured}). The last column is the silica-to-total-sulfate extinction ratio; its non-monotonic arc across the visible/NIR ($\approx1.4\to2.6\to1.2$) arises because the coarse mode grays the background toward the red, and is the spectral contrast of Sect.~\ref{sec:problem_degeneracy}, largely reabsorbed once the component amplitudes and PSD are left free. All entries except $\lambda_k$ are rounded model results.}
\label{tab:input}
\begin{tabular}{rcccccc}
\toprule
$\lambda_k$ (nm) &
$s_k^\text{f}$ [m$^{-1}$] &
$s_k^\text{c}$ [m$^{-1}$] &
$s_k$ [m$^{-1}$] &
$t_k$ [m$^{-1}$/Tg] &
$\sigma_k$ [m$^{-1}$] &
$\chi_k \equiv t_k / s_k$[Tg$^{-1}$] \\
\midrule
448  & $5.374\!\times\!10^{-7}$ & $8.061\!\times\!10^{-8}$
     & $6.180\!\times\!10^{-7}$ & $8.797\!\times\!10^{-7}$
     & $2.472\!\times\!10^{-8}$ & $1.423$ \\
756  & $1.408\!\times\!10^{-7}$ & $8.376\!\times\!10^{-8}$
     & $2.245\!\times\!10^{-7}$ & $5.799\!\times\!10^{-7}$
     & $7.185\!\times\!10^{-9}$ & $2.583$ \\
869  & $9.259\!\times\!10^{-8}$ & $8.489\!\times\!10^{-8}$
     & $1.775\!\times\!10^{-7}$ & $4.692\!\times\!10^{-7}$
     & $7.099\!\times\!10^{-9}$ & $2.644$ \\
1021 & $5.505\!\times\!10^{-8}$ & $8.642\!\times\!10^{-8}$
     & $1.415\!\times\!10^{-7}$ & $3.535\!\times\!10^{-7}$
     & $6.366\!\times\!10^{-9}$ & $2.499$ \\
1250 & $2.719\!\times\!10^{-8}$ & $8.911\!\times\!10^{-8}$
     & $1.163\!\times\!10^{-7}$ & $2.226\!\times\!10^{-7}$
     & $7.327\!\times\!10^{-9}$ & $1.914$ \\
1544 & $1.248\!\times\!10^{-8}$ & $9.277\!\times\!10^{-8}$
     & $1.053\!\times\!10^{-7}$ & $1.252\!\times\!10^{-7}$
     & $9.262\!\times\!10^{-9}$ & $1.190$ \\
8800 & $7.440\!\times\!10^{-8}$ & $9.155\!\times\!10^{-8}$
     & $1.660\!\times\!10^{-7}$ & $6.274\!\times\!10^{-7}$
     & -- & $3.781$ \\
\bottomrule
\end{tabular}

\end{table*}

\subsection{Rank deficiency at low channel count}
\label{app:fisher_rank}

With $N_\mathrm{ch}<N_\mathrm{state}$ measurements the Fisher matrix is singular,
\begin{equation}
\mathrm{rank}\bigl(\mathbf{J}\bigr)
\;\le\;
\min(N_\mathrm{ch},N_\mathrm{state}) \;=\; N_\mathrm{ch} \;<\; N_\mathrm{state},
\label{eq:rank_arg}
\end{equation}
so the full parameter vector is not identifiable. The silica amplitude can nonetheless be determined if the degeneracy lies solely among the background parameters. The silica amplitude is unidentifiable exactly when its noise-weighted template lies in the span of the nuisance columns, $\hat{\bm{t}}_\perp=\bm{0}$ in Eq.~(\ref{eq:tperp}). The projector onto that span is built from the singular value decomposition of the whitened, unit-normalized nuisance block, retaining the singular directions above $10^{-10}$ of the largest singular value, so dependent or redundant nuisance columns are handled by the rank, not by the count, and nuisance columns of zero norm are dropped; the amplitude is reported as unidentifiable when the component of its whitened template outside that span is below $10^{-8}$ of its norm. For the triplet ($N_\mathrm{ch}=3$), for the triplet plus one mid-infrared element ($N_\mathrm{ch}=4$) and for six generic visible/NIR channels ($N_\mathrm{ch}=6$) against the six background columns the whitened nuisance block has rank $N_\mathrm{ch}$, its span is the whole measurement space and the silica component outside it is below $10^{-15}$ of its norm; the first finite seven-parameter value of the log-spaced scan is at $N_\mathrm{ch}=7$ ($\approx47$~Tg), then $\approx4.6$~Tg at $N_\mathrm{ch}=8$. 

\subsection{The marginalized bound}
\label{app:fisher_marginal}

When the full Jacobian has full column rank, the Fisher matrix is invertible, and the marginalized Cram\'er--Rao bound on the silica amplitude admits a transparent geometric form; the projector form below remains valid when the nuisance columns are dependent, in which case the inverse of the nuisance block is read as a pseudoinverse. Define noise-weighted versions of the $N_\mathrm{state}$ Jacobian columns,
\begin{equation}
\hat{\bm{n}}_m \,\equiv\, (J_{km}/\sigma_k),\;\; m=1,\dots,N_\mathrm{nuis},\qquad
\hat{\bm{t}} \,\equiv\, (t_k/\sigma_k),
\end{equation}
all in $\mathbb{R}^{N_\mathrm{ch}}$; in this weighting
$\mathbf{F} = \hat{\mathbf{J}}^\top\hat{\mathbf{J}}$ with
$\hat{\mathbf{J}} = \mathbf{C}_n^{-1/2}\mathbf{J}
= [\,\hat{\mathbf{N}}\;\big|\;\hat{\bm{t}}\,]$, where
$\hat{\mathbf{N}} \equiv [\,\hat{\bm{n}}_1\;\big|\;\cdots\;\big|\;
\hat{\bm{n}}_{N_\mathrm{nuis}}\,]$
collects the $N_\mathrm{nuis}$ nuisance columns. Let
\begin{equation}
\mathcal{V}_\text{bg} \;\equiv\; \mathrm{span}\bigl\{\hat{\bm{n}}_1,
\dots,\hat{\bm{n}}_{N_\mathrm{nuis}}\bigr\}
\;\subset\;\mathbb{R}^{N_\mathrm{ch}}
\end{equation}
be the nuisance subspace, of dimension $\mathrm{rank}(\hat{\mathbf{N}})\le N_\mathrm{nuis}$, $\mathsf{P}_\parallel$ the orthogonal projector onto it,
$\mathsf{P}_\parallel = \hat{\mathbf{N}}
(\hat{\mathbf{N}}^\top\hat{\mathbf{N}})^{-1}\hat{\mathbf{N}}^\top$ (the pseudoinverse when the nuisance columns are dependent, which leaves $\mathsf{P}_\parallel$ well defined at any $N_\mathrm{ch}$), and
$\mathsf{P}_\perp = \mathbf{I}-\mathsf{P}_\parallel$, with $\mathbf I$ the identity matrix and $\mathsf P_\perp$ the projector onto the orthogonal complement. In block form the Fisher matrix reads
\begin{equation}
\mathbf{F} \;=\;
\begin{pmatrix}
\hat{\mathbf{N}}^\top\hat{\mathbf{N}} & \hat{\mathbf{N}}^\top\hat{\bm{t}}\\[2pt]
\hat{\bm{t}}^\top\hat{\mathbf{N}} & \hat{\bm{t}}^\top\hat{\bm{t}}
\end{pmatrix},
\end{equation}
and, for a nuisance block of full rank, the marginal variance of the silica amplitude is the inverse of the Schur complement of the nuisance block,
\begin{equation}
\sigma_{A_\text{sil}}^{-2}
\;=\;
\bigl(\bigl[\mathbf{F}^{-1}\bigr]_{N_\mathrm{state}N_\mathrm{state}}\bigr)^{-1}
\;=\;
\hat{\bm{t}}^\top\hat{\bm{t}}
\;-\;
\hat{\bm{t}}^\top\hat{\mathbf{N}}
(\hat{\mathbf{N}}^\top\hat{\mathbf{N}})^{-1}
\hat{\mathbf{N}}^\top\hat{\bm{t}}
\;=\;
\hat{\bm{t}}^{\!\top}\,\mathsf{P}_\perp\,\hat{\bm{t}}\,.
\end{equation}
Decomposing
$\hat{\bm{t}} = \hat{\bm{t}}_\parallel+ \hat{\bm{t}}_\perp$ with
$\hat{\bm{t}}_\perp = \mathsf{P}_\perp\hat{\bm{t}}$, this is
\begin{equation}
\sigma_{A_\text{sil}}
\;=\;
\frac{1}{\bigl\|\hat{\bm{t}}_\perp\bigr\|}
\;=\;
\frac{1}{\sqrt{\,\hat{\bm{t}}^{\!\top}\,\mathsf{P}_\perp\,\hat{\bm{t}}\,}}
\;=\;
\frac{1}{\sqrt{\,\sum_k(t_k/\sigma_k)^2\;(1-R_\mathrm{bg}^2)\,}}\,,
\label{eq:tperp}
\end{equation}
where
\begin{equation}
R_\mathrm{bg}^2 \;\equiv\;
\frac{\|\hat{\bm{t}}_\parallel\|^2}{\|\hat{\bm{t}}\|^2}
\;=\;
\frac{\hat{\bm{t}}^{\!\top}\mathsf{P}_\parallel\hat{\bm{t}}}{\hat{\bm{t}}^{\!\top}\hat{\bm{t}}}
\;\in\,[0,1]
\label{eq:R2}
\end{equation}
is the squared multiple correlation of the noise-weighted silica spectrum on the nuisance basis. Thus $\sigma_{A_\text{sil}}$ is set by the component of the noise-weighted silica spectrum that \emph{cannot} be reproduced by any linear combination of the nuisance columns, and the $3\sigma$ minimum detectable mass is $M_{\min}^{(3\sigma)} = 3\,\sigma_{A_\text{sil}} = 3/\|\hat{\bm{t}}_\perp\|$. Equation~(\ref{eq:tperp}) is applied to the aerosol-only channel comparisons. Appendix~\ref{app:tracegas_element} propagates the full covariance through the adopted joint retrieval.

\subsection[The idealized log-spaced channel sets]{The idealized log-spaced channel sets}
\label{app:fisher_logspaced}

The channel-count scan of Sect.~\ref{sec:problem_degeneracy} takes $N_\mathrm{ch}$ channels log-spaced across $385$--$1550$~nm with a fractional error $\epsilon_\mathrm{vis} = 4\,\%$ on the total sulfate extinction, $\sigma_k = \epsilon_\mathrm{vis}\,s_k$, the value measured from $448$ to $1021$~nm; interpolating $\epsilon_\mathrm{vis}(\lambda)$ through the measured values, including the $\approx8.8\,\%$ at $1544$~nm, raises the thresholds by about $20\,\%$. With fractional errors, the threshold scales linearly with $\epsilon_\mathrm{vis}$ and with the background loading, and the noise-weighted silica signal is $(1/\epsilon_\mathrm{vis})(t_k/s_k)$, the ratio listed in Table~\ref{tab:input}.

At $N_\mathrm{ch}=16$ the squared multiple correlation of $\hat{\bm{t}}$ on the nuisance basis (Eq.~\ref{eq:R2}) is $R_\mathrm{bg}^2\approx1-7.5\times10^{-5}$, independent of the error amplitude. Beyond $N_\mathrm{ch}\approx12$ the threshold falls as $M_{\min}^{(3\sigma)}\approx6.4\,\mathrm{Tg}/\sqrt{N_\mathrm{ch}}$, to about $0.64$~Tg for $100$ independent channels, which is optimistic because part of the error budget of Sect.~\ref{sec:problem_measurement} is common-mode.

\subsection{Mid-infrared channel rosters}
\label{app:fisher_rosters}

A single $0.1$-$\mu$m element at $8.80~\mu$m is not a detection method under the adopted model. With the triplet and all six background parameters free, the silica amplitude is unidentifiable; the flown five- and six-channel rosters ($448$, $756$, $1021$, $1250$, $1544$~nm, and adding $869$~nm) give $\approx40$ and $\approx16$~Tg, and fixing the coarse mode or tying the two amplitudes still leaves $\approx8$--$21$~Tg.

The long-wavelength half of the band supplies the lever on the coarse mode that the $7.8$--$9.3~\mu$m elements around the peak must borrow from the visible/NIR channels. With the three coarse-mode parameters held known, those elements and the triplet give $\approx0.116$~Tg, the full-band value, so the coarse mode is all that the long-wavelength half supplies for silica. Its error level matters little. A threefold or tenfold larger error beyond the ozone core gives $\approx0.120$ or $\approx0.141$~Tg, and any one of the sub-bands $10$--$11$, $11$--$12$ or $12$--$13.3~\mu$m added to the $7.8$--$9.3~\mu$m elements gives $\approx0.119$--$0.120$~Tg. This is why the elements beyond the ozone core need no explicit gas model for silica. With any one channel between $448$ and $1021$~nm in place of the triplet, the $7.8$--$9.3~\mu$m elements give $\approx0.32$--$0.35$~Tg, against $\approx0.33$~Tg with none, because one datum fixes one combination of the six background parameters while the fine-mode PSD terms are constrained by the color across the visible/NIR that the triplet supplies.

A gray offset common to all mid-infrared elements, added as a further parameter, costs the band nothing under the adopted model ($\approx0.117$~Tg), because its long-wavelength half separates a gray pedestal from the coarse mode, whereas the $7.8$--$9.3~\mu$m elements alone would lose a factor $\approx1.3$ ($\approx0.213$~Tg). Uniform discrepancy floors at the $8.80$-$\mu$m level give $\approx0.105$~Tg (Table~\ref{tab:robust_summary}), so the wavelength dependence of the errors affects the result.

\subsection[A mid-infrared continuum channel as an alternative]{A mid-infrared continuum channel as an alternative}
\label{sec:solution_continuum}

Above ${\sim}3~\mu$m the sulfate mass-specific extinction is nearly independent of particle size, but the calibrated background has two modes, so one continuum point constrains only one combination of their amplitudes. With the measured ACE-FTS scatter at $3.8~\mu$m as the error, the extended six-channel roster plus a $3.8$-$\mu$m element reaches only $\approx6.0$~Tg, compared with $\approx0.147$~Tg with the $7.8$--$9.3~\mu$m elements instead. A continuum channel can help the sulfate product by constraining the mode partition, but it is not a detection route.
\section{Trace-gas spectroscopy and gas removal}
\label{app:tracegas}

This appendix describes the trace-gas absorption that underlies the mid-infrared band and the optimal-estimation (OE) co-retrieval that removes it. It gives the line-broadening and element-averaging physics, with the $8.80~\mu$m band as the worked example. Within the $7.8$--$13~\mu$m band, the silica, carbonate, and alumina bands carry the measured per-element floors (Appendix~\ref{app:tracegas_measured}); beyond $13.3~\mu$m, no measured floor exists, and the far-infrared bands carry the calculated floors of the same co-retrieval (Appendix~\ref{app:secondband}). The adopted joint retrieval on the element observable is in Appendix~\ref{app:joint}.

\subsection[The reststrahlen features sit on trace-gas bands]{The reststrahlen features sit on trace-gas bands}

Figure~\ref{fig:slant_od_tracegas} (in Sect.~\ref{sec:solution}) shows the slant-path optical depth at a $20$~km tangent across $0.25$--$30~\mu$m for every gas implemented from HITRAN (plus the Max Planck Institute for Chemistry (Mainz) ultraviolet/visible cross sections), with the candidate material and sulfate aerosol curves overplotted. Neither of the silica detection bands lies within a clean window. The $8.80~\mu$m channel sits on the short-wavelength (blue) wing of the O$_3$ $9.6~\mu$m $\nu_3$ band (a subscript on $\nu$ identifies the molecular vibrational mode); the secondary absorbers there are N$_2$O ($\sim\!3\%$ of the gas optical depth) and CFC-12 ($\sim\!1.5\%$); the element sits deep in the ozone wing, so ozone carries $\approx97\,\%$ of the gas optical depth. The $20.4~\mu$m channel sits in the H$_2$O pure-rotation line forest, just redward of the H$_2$O$\,\to\,$HNO$_3$ crossover near $20.0~\mu$m (Sect.~\ref{sec:materials}).

The O$_3$ $9.6~\mu$m core ($9.3$--$10.0~\mu$m) is photon-saturated at a $20$~km tangent, where $\tau_{\text{O}_3}$ runs from $\sim\!48$ to $\sim\!150$ and back, so it carries no information. The usable part is the rising shoulder $7.8$--$9.3~\mu$m, where $\tau_{\text{O}_3}\lesssim2$; its fifteen elements are the ones that carry the explicit gas model (Sect.~\ref{sec:solution_tracegas}).

\subsection{The optimal-estimation co-retrieval}

The gases are co-retrieved from the same spectrum that carries the silica signal, in a linear OE framework \citep{Rodgers2000}. The state vector is augmented, for each retrieved gas, with a set of number-density profile multipliers on an altitude-node grid (hat basis), one or two line-intensity ``band'' scaling parameters (the HITRAN band-coherent systematic, which cancels in same-band ratios), and a shared effective-temperature offset. The predictand is the \emph{total} gas optical depth to subtract at the silica channel, $\sum_g\tau_g(\lambda_\text{target})$, where $g$ indexes gases, $\tau_g$ is their slant optical depth and $\lambda_\mathrm{target}$ is the target wavelength. The propagated error on this sum is the gas-removal contribution to $\sigma_\alpha$. Channel noise is photon-limited, $\sigma\!\propto\!e^{\tau/2}$, with $\sigma$ the optical-depth noise and $\tau$ the total slant optical depth, so saturated channels carry no weight. Cross sections are HITRAN line-by-line (Voigt) for the infrared gases \citep{Gordon2022}, the Max Planck Institute for Chemistry (Mainz) Chappuis table for the O$_3$ visible constraint, and the measured HITRAN cross-section file for CFC-12, all band-averaged to the instrument element. Within the $7.8$--$13~\mu$m band the adopted model replaces this co-retrieval by the element-observable joint retrieval of Appendix~\ref{app:joint}. Beyond $13.3~\mu$m, where no measured floor exists, the propagated gas-removal error of this co-retrieval, bounded below by the $\mathrm{SNR}=2000$ transmission floor, is the calculated per-element floor of the far-infrared bands (Appendix~\ref{app:secondband}). 

Co-retrieval is essential because climatology subtraction is fragile. Its residual is $\tau_g\!\times\!\sigma^\text{clim}_g$, with $\sigma^\mathrm{clim}_g$ the fractional climatological uncertainty of gas $g$, and stratospheric profile uncertainties are large. For N$_2$O at $8.80~\mu$m the residual is $\approx8\!\times\!10^{-4}$ at a $2\%$ column uncertainty but $\sim\!3\!\times\!10^{-3}$ if the profile gradient above the tangent is known to only $8\%$, larger than the $8.80$-$\mu$m discrepancy term of Table~\ref{tab:error_budget}. Fitting the gas spectra removes this dependence. The OE result is insensitive to the gas priors, which is the fundamental reason a spectrum is required.

\subsection{Line broadening and the element average}
\label{app:broadening}

The trace-gas slant optical depths of this appendix are built from HITRAN line data evaluated at a single representative $(T,p)$, the gas-column-weighted mean above $16$~km \citep[HITRAN2020;][]{Gordon2022}. The question is how the line widths enter the element-averaged observable.

Each line has a Voigt profile. At $20$~km, its Doppler and pressure half-widths are comparable, about $9\times10^{-4}$ and $4\times10^{-3}$~cm$^{-1}$ for an O$_3$ line at $8.80~\mu$m, and HITRAN supplies the parameters from which both are synthesized at any $(T,p)$.

The instrument does not resolve individual lines. In wavenumber space, the element width is $\Delta\nu$, and $\sigma(\nu)$ below is the molecular absorption cross section. Stratospheric lines ($\sim\!4\times10^{-3}$~cm$^{-1}$) are hundreds to thousands of times narrower than a $0.1~\mu$m element ($\Delta\nu\approx13$~cm$^{-1}$ at $8.80~\mu$m, $\approx2.4$~cm$^{-1}$ at $20.4~\mu$m). The observable is the transmission averaged over the element, weighted by the instrument response, and is quoted as $-\ln\langle \mathcal{T}\rangle$ (Appendix~\ref{app:sampling_convention}). The element average of the resolved optical depth uses the response-weighted mean cross section,
\begin{equation}
\bar{\sigma} = \frac{1}{\Delta\nu}\int_{\Delta\nu}\sigma(\nu)\,\mathrm{d}\nu
= \frac{1}{\Delta\nu}\sum_{i}\mathcal{S}_i(T),
\label{eq:boxcar}
\end{equation}
where the second equality holds because the integral of each line profile is its intensity $\mathcal{S}_i$, with $i$ now indexing spectral lines (HITRAN line-intensity and broadening conventions, \url{https://www.hitran.org/docs/definitions-and-units/}), so that the line widths enter $\bar{\sigma}$ only through the wings of lines just outside the element, which the evaluation pads for. This mean-cross-section approximation is exact for the element-averaged optical depth $\langle\tau\rangle$ but not for the observable, because $-\ln\langle e^{-\tau}\rangle\ne\langle\tau\rangle$ once lines within the element are optically thick. The relevant condition is on the unresolved variation of the optical depth within the element, including saturated line cores, not on the element mean alone; the $8.80$-$\mu$m element, whose observable is $\approx0.406$ against a mean optical depth of $\approx1.186$, shows the distinction, and this is why the element observable of Eq.~(\ref{eq:element_observable}) replaces the mean optical depth in the adopted model. Its effect at the design element is quantified from the measured atlas in Sect.~\ref{sec:scisat_874} ($\langle\tau\rangle\approx0.53$ against $-\ln\langle \mathcal{T}\rangle\approx0.45$ at $8.80~\mu$m).
\section{The adopted joint retrieval and its closure tests}
\label{app:joint}
\label{app:tracegas_element}

This appendix specifies the joint gas and aerosol retrieval that gives the adopted sensitivities of Sect.~\ref{sec:solution}. It defines the observable element, the state, the measurement covariance in Table~\ref{tab:error_budget}, and the diagnostics, and reports the synthetic closure and model-mismatch tests. The per-element discrepancy floors close the appendix.

\subsection{Element observable}

The quantity an element records is the transmission-weighted one,
\begin{equation}
y_i \;=\; -\ln\frac{\int w_i(\lambda)\,F_\odot(\lambda)\,\mathcal{T}(\lambda)\,\mathrm{d}\lambda}{\int w_i(\lambda)\,F_\odot(\lambda)\,\mathrm{d}\lambda},
\qquad
\frac{\partial y_i}{\partial \theta} \;=\; \Bigl\langle \frac{\partial\tau}{\partial \theta}\Bigr\rangle_i
\;\equiv\; \frac{\int w_i F_\odot\,\mathcal{T}\,\partial\tau/\partial \theta\,\mathrm{d}\lambda}{\int w_i F_\odot\,\mathcal{T}\,\mathrm{d}\lambda},
\label{eq:element_observable}
\end{equation}

Here $\theta$ is a retrieved atmospheric parameter. The operator $\langle\cdot\rangle_i$ is the transmission-weighted average defined by the right-hand integral. The function $\mathcal{T}(\lambda)$ is the line-resolved transmitted fraction. The exo-atmospheric solar spectral irradiance is $F_\odot(\lambda)$, and $w_i(\lambda)$ is the response of element $i$.

The source is a $5772$-K disk, featureless at this resolution. Each response is a $0.1$-$\mu$m boxcar in wavelength with edges softened by a Gaussian of $0.005~\mu$m, five per cent of the width, to represent a pixel or slit response. Integration in wavenumber carries the $\mathrm{d}\lambda/\mathrm{d}\nu$ weight. The derivative in Eq.~(\ref{eq:element_observable}) applies to parameters that enter $\tau$, holding the response and solar spectrum fixed. A saturated line core transmits nothing and contributes neither signal nor error to the element. The model is evaluated on the cached native Voigt grids of O$_3$, N$_2$O, CH$_4$ and H$_2$O at $0.0025$~cm$^{-1}$ (the lines are $\approx0.003$~cm$^{-1}$ wide at $20$~km) at the five altitude nodes of the gas state, with CFC-12 from its measured cross sections, the silica column and the six columns of the calibrated sulfate background on the same grid, over the $7.8$--$9.3~\mu$m range at a $20$-km tangent. The atlas comparison of Sect.~\ref{sec:scisat_874} is made in the element observable on both sides.

\subsection{Instrument-response derivatives}

For the two parameters of the response itself, the wavelength registration and the edge softness, $\tau$ does not move, and the derivative is instead
\begin{equation}
\frac{\partial y_i}{\partial \theta} \;=\; -\,\frac{\int (\partial w_i/\partial \theta)\,F_\odot\,\mathcal{T}\,\mathrm{d}\lambda}{\int w_i F_\odot\,\mathcal{T}\,\mathrm{d}\lambda}
\;+\;\frac{\int (\partial w_i/\partial \theta)\,F_\odot\,\mathrm{d}\lambda}{\int w_i F_\odot\,\mathrm{d}\lambda},
\label{eq:response_derivative}
\end{equation}

the two response terms of the general derivative \begingroup\small $\langle\partial\tau/\partial \theta\rangle_i-\int[\partial(w_i F_\odot)/\partial \theta]\,\mathcal{T}\,\mathrm{d}\lambda/\int w_i F_\odot \mathcal{T}\,\mathrm{d}\lambda+\int[\partial(w_i F_\odot)/\partial \theta]\,\mathrm{d}\lambda/\int w_i F_\odot\,\mathrm{d}\lambda$\endgroup. The element observable is continuous in the registration for a step-edged response as well; the softening only makes the derivative smoother (its root-mean-square (rms) over $\pm4$~nm at the $8.80$-$\mu$m element is $\approx0.93$~OD per $\mu$m for the declared response against $\approx4.2$ for a step).

\subsection{Spectroscopic covariance}

The spectroscopic error model uses the HITRAN2020 uncertainty codes and source references of every line in the $7.8$--$9.3~\mu$m range, parsed from the line tables. Intensity code 5, which denotes an uncertainty range of $5$ to $10\,\%$, applies to $\approx97\,\%$ of the O$_3$ line intensity of the $8.80$-$\mu$m element, and $\approx99.9\,\%$ of that intensity comes from one source group; the N$_2$O lines carry code 6 ($2$--$5\,\%$) from two groups. The codes do not determine how that uncertainty is divided between a common-source calibration and independent line errors.

A coherent error in a source group is indistinguishable from the retrieved gas amount and cancels in the removal; it enters the state as a per-group scaling, with the code midpoint as the prior. The independent scatter of individual lines about their group calibration, $\sigma_\eta$, enters the measurement covariance through the element response of every line, $C_{\mathrm{line},ij}=\sigma_\eta^{2}\sum_l a_{li}a_{lj}$ with $i,j$ indexing elements, $C_{\mathrm{line},ij}$ their line-error covariance, and $a_{li}$ the transmission-weighted contribution of line $l$ to element $i$ (lines straddling two elements correlate them), and the budget is quoted conditional on it, for $\sigma_\eta$ from $0$ to $7.5\,\%$ with $2\,\%$ as the working value.

In the element observable, the independent scatter matters less than in the mean optical depth, because the strong lines that would carry it are saturated; at $\sigma_\eta=2\,\%$ the input covariance has $\sqrt{C_{\mathrm{line},ii}}\approx3.46\times10^{-4}$~OD at $8.80~\mu$m. The $\approx2.29\times10^{-4}$~OD value is the conditional post-fit line contribution to the known-aerosol removal diagnostic, not the input covariance diagonal.

What survives the joint fit is the line-by-line scatter of the spectroscopic database. The band-coherent scaling of the integrated O$_3$ band strength (${\sim}5\,\%$) is absorbed by the fitted band scalings, and the temperature extrapolation away from the laboratory reference (${\sim}3\,\%$ per $10$~K) by the fitted temperature offset.

\subsection{Joint state and priors}

Table~\ref{tab:parameter_counts} lists the parameter counts across configurations. Table~\ref{tab:element_closure} specifies the joint state, priors, and gas diagnostics; Table~\ref{tab:element_closure_sens} gives its sensitivities.

\begin{table}[t]
\centering
\caption{Fitted parameters of the configurations used in this paper. The sulfate background contributes six nuisance parameters; the injected material contributes one target amplitude. The aerosol-only comparison analyses (Appendix~\ref{app:fisher}) fit seven parameters; the ACE-FTS null, injection-recovery and composition tests (Sect.~\ref{sec:demo}) add a self-calibration constant and fit eight, and the ash positive control adds an ash column and fits nine; the gray mid-infrared offset is a nuisance parameter added only in the robustness tests of Appendix~\ref{app:sensitivity}. The joint retrieval that gives the adopted sensitivities (Appendix~\ref{app:tracegas_element}) fits the same seven aerosol parameters together with 39 gas, temperature, database and instrument-response parameters, 46 in all (Table~\ref{tab:element_closure}).}
\label{tab:parameter_counts}
\small
\begin{tabular}{llcc}
\toprule
Parameter & Role & Thresholds & ACE-FTS tests \\
\midrule
$A_\text{f}$, $A_\text{c}$ (fine and coarse sulfate amplitudes) & nuisance & 2 & 2 \\
$r_\text{med}^\text{f}$, $\sigma_\text{psd}^\text{f}$ (fine-mode size distribution) & nuisance & 2 & 2 \\
$r_\text{med}^\text{c}$, $\sigma_\text{psd}^\text{c}$ (coarse-mode size distribution) & nuisance & 2 & 2 \\
$A_\text{sil}$ (injected-material amplitude, Tg) & target & 1 & 1 \\
self-calibration constant (Sect.~\ref{sec:scisat_residuals}) & nuisance & -- & 1 \\
ash column (positive control only, Sect.~\ref{sec:demo}) & nuisance & -- & (1) \\
gray mid-infrared offset (robustness test only) & nuisance & (1) & -- \\
gas, temperature, database and response parameters of the joint retrieval (Appendix~\ref{app:tracegas_element}) & nuisance & (39) & --  \\
\midrule
aerosol-only comparison total & & 7 & 8 \\
adopted joint-retrieval total & & 46 & -- \\
\bottomrule
\end{tabular}
\end{table}

The joint state is $\bm{x}=$ [O$_3$, N$_2$O, CH$_4$ and H$_2$O profile multipliers on the five nodes, the shared temperature offset, the CFC-12 amplitude, the fifteen source-group scalings (five for O$_3$, two each for N$_2$O and CH$_4$, six for H$_2$O), the silica amplitude, the six sulfate parameters, the wavelength registration and the edge softness of the response], 46 parameters, with the priors of Table~\ref{tab:element_closure}. The seven aerosol parameters carry no prior.

\subsection{Measurement rows and covariance}
The rows are the 47 design elements as slant optical depths at the $20$-km tangent, the fifteen of $7.8$--$9.3~\mu$m with the full gas state and the 32 beyond the ozone core with the aerosol columns only, and the three visible/NIR channels as per-shell extinction rows with the Level-2 fractional errors and no gas columns; the two row types are consistent because every aerosol parameter is the same in both, the silica amplitude being the mass of the prescribed vertical profile (Appendix~\ref{app:forward}). The measurement covariance is the one in Table~\ref{tab:error_budget}.

It comprises the radiometric term, $e^{y/2}/S_\mathrm{ref}$ per element at $S_\mathrm{ref}=2000$; the per-line covariance $C_{\mathrm{line},ij}$ on the $7.8$--$9.3~\mu$m elements; and the discrepancy term, the measured sounding-to-sounding scatter $\sigma_{\mathrm{disc},i}$ of the ACE-FTS residual product on the design's elements (Appendix~\ref{app:acefloor}; $\approx1.86\times10^{-3}$~OD at $8.80~\mu$m, $\approx1.9$--$4.1\times10^{-3}$ across $7.8$--$9.3~\mu$m and up to $10.5\times10^{-3}$ at $13.2~\mu$m) with the inter-element correlation $\exp[-(\lambda_i-\lambda_j)^2/\ell_\lambda^2]$, with element centers $\lambda_i,\lambda_j$ and correlation length $\ell_\lambda=0.14~\mu$m, which reproduces the measured neighbour correlations of the null-test residuals ($\approx0.61$ at $0.1~\mu$m, $\approx0.14$ at $0.2~\mu$m, $\approx0.03$ at $0.3~\mu$m; an exponential cannot, giving $\approx0.20$ and $\approx0.10~\mu$m from the two pairs, and is kept as a bracket). We assume independent discrepancy errors between tangent heights in the baseline scenario. The scatter across ACE-FTS soundings does not determine this within-event covariance; Appendix~\ref{app:vertical_crossheight} examines correlated alternatives.

The residual can contain instrument-line-shape, calibration, atmospheric and spectroscopic errors. Its partition from the radiometric and database terms is unmeasured, so the adopted sum can count part of their variance twice. It is an empirical stand-in for the proposed instrument, not its measured error.

\subsection{Prediction and removal diagnostics}
In a separate known-aerosol, known-response diagnostic with the $7.8$--$9.3~\mu$m rows, spectroscopic covariance and the gas, temperature, CFC and source-group priors of Table~\ref{tab:element_closure}, the gas-removal error at $8.80~\mu$m is $\approx5.1\times10^{-4}$~OD at the adopted signal-to-noise ratio ($\approx4.1\times10^{-4}$ photon-driven, $\approx2.3\times10^{-4}$ line-driven including the element's own database error and its covariance with the fitted elements, $\approx2.1\times10^{-4}$ prior-driven), $\approx2.1\times10^{-4}$~OD at infinite signal-to-noise ratio, and $\approx0.45$ to $\approx1.09\times10^{-3}$~OD for $\sigma_\eta$ from $0$ to $7.5\,\%$. The final joint retrieval instead predicts the gas part of the element with posterior uncertainty $\approx3.10\times10^{-3}$~OD. With $\bm{h}_\mathrm{gas}$ the gas-prediction gain row, $\bm{u}_i$ the unit row selecting element $i$, and $\mathbf{C}_\mathrm{line}$ the matrix of line-error covariances $C_{\mathrm{line},ij}$, the line contribution to the prediction is $\sqrt{\bm{h}_\mathrm{gas} \mathbf{C}_\mathrm{line}\bm{h}_\mathrm{gas}^\top}\approx0.397\times10^{-3}$~OD, whereas $\sqrt{(\bm{h}_\mathrm{gas}-\bm{u}_i)\mathbf{C}_\mathrm{line}(\bm{h}_\mathrm{gas}-\bm{u}_i)^\top}\approx0.563\times10^{-3}$~OD is a removal-residual diagnostic.

Only the former belongs in the prediction-variance decomposition. The Jacobians (slant OD per unit of each state parameter for the mid-infrared rows, m$^{-1}$ per unit for the triplet rows), the prior covariance with its units, the measurement covariance, the gain matrix and the averaging kernel are archived with the analysis code; the retrieval has $\approx13.1$ degrees of freedom for signal, and the averaging-kernel row of the silica amplitude is $\approx1.00$ on itself with the largest cross-term, $\approx0.14$, on the edge softness.

Table~\ref{tab:element_closure} gives the results. Under the adopted model the marginal silica uncertainty of the joint fit is $\approx0.116$~Tg per shell ($3\sigma$) for the band with the triplet and $\approx0.169$~Tg for the band alone; these are the sensitivities of Sect.~\ref{sec:solution_threshold} (restricted to $7.8$--$9.3~\mu$m, $\approx0.165$ and $\approx0.330$~Tg, the comparison made there). The spectroscopic model alone (no discrepancy term) gives $\approx0.060$~Tg for the band with the elements beyond the ozone core on the adopted floors.

The priors move the adopted values by $\approx-7$ to $\approx+8\,\%$ for the band when every gas prior is halved or doubled, the temperature prior set to $1$ or $4$~K, the source-group priors halved or doubled, or the response priors halved or doubled, and by less than $1\,\%$ for gas correlation lengths of $3$ or $12$~km; the flat aerosol prior is converged (a prior of $10^{4}$, $10^{5}$ or $10^{8}$ in the parameters' own units leaves the band at $\approx0.116$~Tg).

The silica amplitude is retrieved as the mass of the prescribed profile and converted to the per-shell convention of Sect.~\ref{sec:problem} with the factor $\approx2.55$ of a $20$-km tangent, the ratio of the slant optical depth per teragram at that tangent to the shell extinction per teragram times the self-layer path; Appendix~\ref{app:ace_null} uses $\approx2.27$ at $20.5$~km in its own convention. The factor is a shell-equivalent normalization for the prescribed profile, and the multi-tangent check of Sect.~\ref{app:tracegas_geometry} reproduces it from the rows; the multi-tangent inverse of Appendix~\ref{app:vertical} retrieves the shells themselves and finds the convention conservative ($\approx0.056$--$0.090$~Tg per shell at $20$~km, depending on the field of view, under its own common state and covariance).

\subsection{Noise and response sensitivity}

The signal-to-noise scan of the adopted model, on the fifteen non-overlapping elements with the triplet, runs from $\approx0.244$~Tg at a per-sample signal-to-noise ratio of $400$ through $\approx0.180$ at $1000$ and $\approx0.165$ at $2000$ to $\approx0.159$~Tg at $10^{4}$ and beyond; the radiometric term adds $\approx4\,\%$ at the adopted value, and the plateau is set by the discrepancy and database terms, whose covariance between events must be specified separately from their spectral and within-event height covariance. A shared database or calibration component does not average down. The independent-event campaign scenarios of Sect.~\ref{sec:2d} instead assume independent event errors for the component being averaged, and explicitly test a separate shared component.

Separating the radiometric term into additive detector noise ($e^{y}/S_\mathrm{det}$ with detector-only reference SNR $S_\mathrm{det}\approx1.4\times10^{4}$), the systematic transmission floor ($5\times10^{-4}$ per sample and element) and the shared exo-atmospheric reference changes the band value by $\approx2\,\%$ ($\approx0.114$~Tg). The vertical conversion follows the assumed covariance of each term. The radiometric and baseline discrepancy terms are treated independently across tangent heights and use the white onion-peel gain; the database and smoothing terms are coherent; Sect.~\ref{sec:dz_scaling} gives the crossover.

The instrument response is part of the state because the observable is sensitive to it. An unretrieved wavelength registration error of $0.001$, $0.003$ and $0.01~\mu$m (one, three and ten per cent of an element) changes element optical depths by up to $0.003$, $0.009$ and $0.032$~OD and biases the retrieved silica by $\approx+0.008$, $\approx+0.020$ and $\approx+0.073$~Tg per shell; an edge-softness error of $0.003~\mu$m biases it by $\approx+0.016$~Tg.  Co-retrieved, the registration is determined to $\approx0.35$~nm from the $7.8$--$9.3~\mu$m elements themselves, the shoulder elements carrying it, which is why the registration is a retrieved parameter and not a knowledge requirement in Table~\ref{tab:design}.

\subsection{Synthetic closure and retained draws}

The closure test draws independent truths and retrieves them with the final estimator, the 47 design elements, and the triplet under the adopted covariance with the flat aerosol prior, so that the synthetic test and the quoted sensitivities share a single retrieval. The truths are drawn as follows.

Gas profiles from the priors, the temperature offset, the CFC amplitude, the source-group scalings at their code midpoints, the independent per-line scatter through the line profiles, the sulfate amplitudes over a factor $0.5$--$2$ and its size parameters over $\pm20$ and $\pm10\,\%$, a wavelength registration error of $0.003~\mu$m and an edge-softness error of $0.001~\mu$m, the radiometric noise at the adopted signal-to-noise ratio, the discrepancy term from its declared Gaussian covariance, and injected silica of $0$, $0.05$, $0.1$ and $0.2$~Tg per shell; the retrieval is a damped iterated optimal-estimation fit from the prior with the declared nominal response, 25 iterations at most, with the seeds and convergence counts of Table~\ref{tab:element_mc}.

Because the discrepancy term is drawn from the covariance that the fit assumes, this is an implementation closure of the declared model, not a test against an independent discrepancy model, and it does not establish flight performance.

With $100$ draws per injected mass the band estimator recovers the injected masses with a median bias between $\approx-0.008$ and $\approx+0.006$~Tg per shell, a scatter of $\approx0.037$--$0.041$~Tg against a median posterior $\sigma$ of $\approx0.039$~Tg (ratio $\approx0.94$--$1.06$), $\approx65$--$69\,\%$ of the draws within $1\sigma$ and $\approx97\,\%$ within $2\sigma$ of the truth; no null draw exceeds $3\sigma$, which bounds the exceedance probability below $3.0\,\%$ (exact one-sided $95\,\%$) and says nothing about the $4.54\sigma$ tail; $0.1$~Tg is detected above $3\sigma$ in $\approx31\,\%$ of the draws and $0.2$~Tg in $\approx99\,\%$, with $\approx61\,\%$ above the $4.54\sigma$ rule of Appendix~\ref{sec:design_far}, as the Gaussian arithmetic of that section predicts for a $3\sigma$ sensitivity of $\approx0.116$~Tg; $\approx97$--$98$ of every $100$ draws satisfy the initial gas-step and silica-step stopping rule.

Every summary includes all draws, including those that fail this rule; the line-width and fixed-database rows retain their difficult draws. The spectroscopic-only diagnostic ($7.8$--$9.3~\mu$m rows, radiometric and line terms, flat prior) gives $\approx0.026$--$0.030$~Tg against $\approx0.030$~Tg.

\subsection{Model-mismatch tests}
The misspecification tests with $33$ draws (Table~\ref{tab:element_mc_variants}) show what the posterior does not cover. Truths at twice the prior widths widen the scatter to $\approx0.049$--$0.051$~Tg against the unchanged posterior ($\approx55$--$58\,\%$ within $1\sigma$); a truth with the Biermann $70$~wt\,\% member in place of the retrieval's Lund Myhre member is retrieved with a bias of $\approx+0.02$~Tg per shell, air-broadening widths $10\,\%$ larger than the database's with $\approx+0.013$ to $\approx+0.016$~Tg, and three fixed database realizations held over the draws give null median biases between $\approx-0.021$ and $\approx+0.013$~Tg. The corresponding mean biases are $\approx+0.00226$, $\approx+0.00031$ and $\approx-0.01493$~Tg, with sample standard deviation $\approx0.00941$~Tg against $\approx0.041$~Tg within databases.

This is the observed spread across three tests, not a well-determined mission-systematic uncertainty; a shared database component remains correlated across events.

\begin{table*}[tp]
\centering
\caption{The joint element-observable retrieval of Appendix~\ref{app:tracegas_element} ($20$-km tangent, per-sample transmission signal-to-noise ratio $2000$, independent per-line intensity scatter $\sigma_\eta=2\,\%$ unless stated). The state and its priors, and the gas-prediction and removal diagnostics at the $8.80$-$\mu$m element via its propagation; the sensitivities and scans follow in Table~\ref{tab:element_closure_sens}. All diagnostic values, including the parenthesized parts, are rounded model results.}
\label{tab:element_closure}
\footnotesize
\begin{tabular}{p{6.4cm}p{10.2cm}}
\toprule
\multicolumn{2}{l}{Joint state (46 parameters) and priors; units in parentheses} \\
\midrule
Gas profile multipliers, five nodes ($14$--$40$~km) (dimensionless) & O$_3$ $30\,\%$, N$_2$O $5\,\%$, CH$_4$ $10\,\%$, H$_2$O $30\,\%$ per node, $6$-km correlation length \\
Shared temperature offset (K); CFC-12 amplitude (dimensionless) & $2$~K; $3\,\%$ \\
Source-group intensity scalings, 15 (five O$_3$, two N$_2$O, two CH$_4$, six H$_2$O; dimensionless) & HITRAN code midpoint per group (O$_3$ $7.5\,\%$ for the dominant group; N$_2$O $3.5\,\%$) \\
Silica amplitude (Tg of the prescribed profile); fine and coarse sulfate amplitudes (dimensionless), median radii (nm), geometric widths (dimensionless) & the final retrieval uses an effectively flat prior on the seven aerosol parameters; a coarse-radius prior of $1000$~nm, a comparison that quantifies the sensitivity to regularization, changes the band value by less than $0.1\,\%$ under the adopted covariance ($\approx0.1163$ against $\approx0.1164$~Tg) \\
Wavelength registration; edge softness ($\mu$m) & $0.005~\mu$m; $0.002~\mu$m about the declared $0.005~\mu$m \\
Measurement covariance (Table~\ref{tab:error_budget}) & radiometric term $e^{y/2}/S_\mathrm{ref}$ per element; per-line scatter $\sigma_\eta^{2}\sum_l a_{li}a_{lj}$ on the $7.8$--$9.3~\mu$m elements; discrepancy term $\sigma_{\mathrm{disc},i} \sigma_{\mathrm{disc},j}\exp[-(\lambda_i-\lambda_j)^2/\ell_\lambda^2]$ with the measured $\sigma_{\mathrm{disc},i}$ and $\ell_\lambda=0.14~\mu$m; triplet rows with the Level-2 fractional errors \\
Rows & 47 mid-infrared elements as slant optical depths at the $20$-km tangent (the 15 of $7.8$--$9.3~\mu$m with the gas state, the 32 beyond the ozone core with the aerosol columns only) and the three visible/NIR channels as per-shell extinctions; Jacobians, covariances, gain and averaging kernel archived with the analysis code \\
Degrees of freedom for signal; averaging kernel of the silica amplitude & $\approx13.1$ of 46; $\approx1.00$ (the largest cross-term, $\approx0.14$, is the edge softness) \\
\midrule
\multicolumn{2}{l}{Gas prediction and removal diagnostics at the $8.80$-$\mu$m element, uncertainty [OD], by its conditioning} \\
\midrule
Known-aerosol removal diagnostic ($7.8$--$9.3~\mu$m rows, spectroscopic covariance, gas, temperature, CFC and source-group priors listed above; the seven aerosol and two response parameters held known) (photon-, line-, prior-driven) & $\approx5.12\times10^{-4}$ ($4.08$, $2.29$, $2.06\times10^{-4}$) \\
The same diagnostic with the aerosol and response parameters in the state (coarse-radius prior $1000$~nm) & $\approx4.64\times10^{-3}$ ($3.34$, $1.89$, $2.61\times10^{-3}$) \\
Through the gain of the final retrieval (47 rows, triplet, adopted covariance, flat aerosol prior; aerosol and response parameters co-retrieved). Posterior uncertainty of the gas part of the observable & $\approx3.10\times10^{-3}$; propagated measurement covariance $\approx2.67\times10^{-3}$ (discrepancy term $2.52$, radiometric $0.75$, line $0.397$, triplet $0.25\times10^{-3}$), prior contribution $\approx1.56\times10^{-3}$ \\
Line contribution to the removal residual, $\sqrt{(\bm{h}_\mathrm{gas}-\bm{u}_i)\mathbf{C}_\mathrm{line}(\bm{h}_\mathrm{gas}-\bm{u}_i)^\top}$, separate from the prediction decomposition & $\approx0.563\times10^{-3}$~OD \\
Measured ACE-FTS scatter at the element (the discrepancy term) & $\approx1.86\times10^{-3}$ \\
\bottomrule
\end{tabular}
\end{table*}

\begin{table*}[tp]
\centering
\caption{The joint retrieval of Table~\ref{tab:element_closure}, continued. The symbol $\oplus$ denotes addition in quadrature. The marginal silica uncertainty under the adopted measurement model of Table~\ref{tab:error_budget} and under the spectroscopic model alone, the signal-to-noise scan, the prior-width scan, and the registration sensitivity. Masses are $3\sigma$ per $0.5$-km shell at $20$~km, the slant amplitude of the prescribed profile times the slant-to-shell factor $\approx2.55$ (a shell-equivalent normalization for that profile, Appendix~\ref{app:tracegas_geometry}). All entries are rounded model results.}
\label{tab:element_closure_sens}
\footnotesize
\begin{tabular}{p{6.4cm}p{10.2cm}}
\toprule
\multicolumn{2}{l}{Marginal silica uncertainty and its sensitivities, band with the triplet unless stated; masses in Tg per shell, $3\sigma$ unless stated} \\
\midrule
Posterior $1\sigma$ per shell, band, propagated measurement covariance $\oplus$ prior contribution (discrepancy, radiometric, line, triplet parts of the first) & $0.0388 \approx 0.0349\oplus0.0169$ ($0.0312$, $0.0138$, $0.0073$, $0.0014$) \\
Adopted model, band, with the triplet / alone & $0.116$ / $0.169$ \\
Spectroscopic model alone (no discrepancy term), band with the elements beyond the ozone core on the adopted floors & $0.060$ \\
Signal-to-noise scan, adopted model (band with the triplet), $S_\mathrm{ref}=400$, $1000$, $2000$, $10^{4}$, $\infty$ & $0.192, 0.133, 0.116, 0.108, 0.108$ \\
Prior widths halved / doubled (all gases; temperature $1$ / $4$~K; source groups; response), band & $0.114$ / $0.121$, $0.109$ / $0.126$, $0.115$ / $0.117$, $0.116$ / $0.116$ \\
Gas correlation length $3$ / $12$~km, band & $0.117$ / $0.116$ \\
Unretrieved registration error $0.001$ / $0.003$ / $0.01~\mu$m, silica bias & $+0.008$ / $+0.020$ / $+0.073$; retrieved registration $\sigma\approx0.35$~nm \\
Element observable versus mean optical depth of the gas at $8.80~\mu$m & $0.406$ against $1.186$ \\
\bottomrule
\end{tabular}
\end{table*}

\begin{table*}[tp]
\centering
\caption{Synthetic-truth closure test of the final retrieval (Appendix~\ref{app:tracegas_element}). The 47 design elements and the triplet, the adopted covariance of Table~\ref{tab:error_budget} and the flat aerosol prior, i.e., the estimator that gives the quoted sensitivities; and the spectroscopic-only diagnostic ($7.8$--$9.3~\mu$m rows, radiometric and line terms only, flat aerosol prior). Truths are drawn as described in the text, the per-line scatter through the line profiles, the radiometric noise per element, and the discrepancy term from its declared Gaussian covariance, so the test closes the implementation of the declared model, not an independent discrepancy model; seed $76$, $100$ draws per injected mass, damped Gauss--Newton from the prior state. Here $M$ is the injected silica mass per shell. The columns give median bias and standard deviation of the retrieved mass per $0.5$-km shell, median posterior mass standard deviation $\sigma$, the fraction of draws within $1\sigma$ and $2\sigma$ of the truth (Gaussian $68$ and $95\,\%$), the fraction detected above $3\sigma$ and above the $4.54\sigma$ decision rule of Sect.~\ref{sec:design_far}, each with its two-sided Clopper--Pearson $95\,\%$ interval as the offsets above and below the value, and the number of draws satisfying the initial gas-step and silica-step rule within 25 iterations. Every summary includes all draws, including those not satisfying that rule. The per-draw uncertainty and convergence flags are archived. All entries are rounded statistics of the synthetic draws.}
\label{tab:element_mc}
\scriptsize
\setlength{\tabcolsep}{2.5pt}
\begin{tabular}{>{\raggedright\arraybackslash}p{3.6cm}ccccccccc}
\toprule
Closure test & $M$ [Tg] & bias [Tg] & SD [Tg] & post.\ $\sigma$ [Tg] & $\le1\sigma$ [\%] & $\le2\sigma$ [\%] & $>3\sigma$ [\%] & $>4.54\sigma$ [\%] & initial \\
\midrule
final estimator, band, adopted covariance, flat aerosol prior & 0.0 & +0.0026 & 0.0397 & 0.0393 & 69$^{+9}_{-10}$ & 97$^{+2}_{-6}$ & 0$^{+4}_{-0}$ & 0$^{+4}_{-0}$ & 98/100 \\
 & 0.05 & +0.0061 & 0.0415 & 0.0395 & 66$^{+9}_{-10}$ & 97$^{+2}_{-6}$ & 8$^{+7}_{-4}$ & 0$^{+4}_{-0}$ & 98/100 \\
 & 0.1 & +0.0029 & 0.0372 & 0.0394 & 66$^{+9}_{-10}$ & 97$^{+2}_{-6}$ & 31$^{+10}_{-9}$ & 1$^{+4}_{-1}$ & 97/100 \\
 & 0.2 & -0.0077 & 0.0386 & 0.0392 & 65$^{+9}_{-10}$ & 97$^{+2}_{-6}$ & 99$^{+1}_{-4}$ & 61$^{+10}_{-10}$ & 98/100 \\
\midrule
spectroscopic-only diagnostic, $7.8$--$9.3~\mu$m rows, flat aerosol prior & 0.0 & +0.0068 & 0.0265 & 0.0298 & 74$^{+8}_{-10}$ & 99$^{+1}_{-4}$ & 0$^{+4}_{-0}$ & 0$^{+4}_{-0}$ & 95/100 \\
 & 0.05 & +0.0038 & 0.0299 & 0.0296 & 64$^{+9}_{-10}$ & 97$^{+2}_{-6}$ & 13$^{+8}_{-6}$ & 0$^{+4}_{-0}$ & 99/100 \\
 & 0.1 & +0.0028 & 0.0276 & 0.0296 & 72$^{+9}_{-10}$ & 95$^{+3}_{-6}$ & 71$^{+9}_{-10}$ & 10$^{+8}_{-5}$ & 97/100 \\
 & 0.2 & +0.0095 & 0.0276 & 0.0298 & 77$^{+8}_{-9}$ & 96$^{+3}_{-6}$ & 100$^{+0}_{-4}$ & 99$^{+1}_{-4}$ & 97/100 \\
\midrule
\multicolumn{10}{>{\raggedright\arraybackslash}p{16.2cm}}{Zero exceedances above $3\sigma$ in the $100$ null draws of the final band estimator bound the exceedance probability below $3.0\,\%$ (exact one-sided $95\,\%$ bound); this is not a test of the $4.54\sigma$ tail.} \\
\bottomrule
\end{tabular}
\end{table*}

\begin{table*}[tp]
\centering
\caption{Model-misspecification tests of the final band estimator of Table~\ref{tab:element_mc} ($33$ draws per row; the number satisfying the initial stopping rule in the last column; all draws included). Truths drawn at twice the prior widths, the Biermann $70$~wt\,\% member optics in the truth, air-broadening widths $1.1$ times the database's in the truth, and three fixed realizations of the spectroscopic database held over all draws. Columns as in Table~\ref{tab:element_mc}; the two rows of each test are the null and the $0.1$-Tg injection. All entries are rounded statistics of the synthetic draws.}
\label{tab:element_mc_variants}
\scriptsize
\setlength{\tabcolsep}{2.5pt}
\begin{tabular}{>{\raggedright\arraybackslash}p{3.6cm}ccccccccc}
\toprule
Closure test & $M$ [Tg] & bias [Tg] & SD [Tg] & post.\ $\sigma$ [Tg] & $\le1\sigma$ [\%] & $\le2\sigma$ [\%] & $>3\sigma$ [\%] & $>4.54\sigma$ [\%] & initial \\
\midrule
truths at $2\times$ the prior widths & 0.0 & -0.0067 & 0.0487 & 0.0393 & 58$^{+17}_{-18}$ & 85$^{+10}_{-17}$ & 0$^{+11}_{-0}$ & 0$^{+11}_{-0}$ & 32/33 \\
 & 0.1 & -0.0077 & 0.0511 & 0.0396 & 55$^{+17}_{-18}$ & 88$^{+9}_{-16}$ & 27$^{+18}_{-14}$ & 3$^{+13}_{-3}$ & 32/33 \\
Biermann member in the truth & 0.0 & +0.0152 & 0.0430 & 0.0393 & 58$^{+17}_{-18}$ & 91$^{+7}_{-15}$ & 0$^{+11}_{-0}$ & 0$^{+11}_{-0}$ & 31/33 \\
 & 0.1 & +0.0219 & 0.0451 & 0.0395 & 70$^{+15}_{-18}$ & 94$^{+5}_{-14}$ & 61$^{+16}_{-18}$ & 12$^{+16}_{-9}$ & 32/33 \\
air-broadening widths $\times1.1$ & 0.0 & +0.0165 & 0.0396 & 0.0397 & 70$^{+15}_{-18}$ & 94$^{+5}_{-14}$ & 0$^{+11}_{-0}$ & 0$^{+11}_{-0}$ & 29/33 \\
 & 0.1 & +0.0135 & 0.0374 & 0.0395 & 73$^{+14}_{-18}$ & 85$^{+10}_{-17}$ & 39$^{+18}_{-16}$ & 12$^{+16}_{-9}$ & 29/33 \\
fixed database 1 & 0.0 & +0.0126 & 0.0426 & 0.0396 & 61$^{+16}_{-18}$ & 100$^{+0}_{-11}$ & 0$^{+11}_{-0}$ & 0$^{+11}_{-0}$ & 32/33 \\
 & 0.1 & +0.0102 & 0.0356 & 0.0392 & 67$^{+15}_{-18}$ & 100$^{+0}_{-11}$ & 39$^{+18}_{-16}$ & 0$^{+11}_{-0}$ & 32/33 \\
fixed database 2 & 0.0 & -0.0056 & 0.0362 & 0.0395 & 73$^{+14}_{-18}$ & 97$^{+3}_{-13}$ & 0$^{+11}_{-0}$ & 0$^{+11}_{-0}$ & 30/33 \\
 & 0.1 & +0.0232 & 0.0378 & 0.0396 & 64$^{+16}_{-19}$ & 100$^{+0}_{-11}$ & 52$^{+18}_{-18}$ & 0$^{+11}_{-0}$ & 29/33 \\
fixed database 3 & 0.0 & -0.0206 & 0.0409 & 0.0388 & 64$^{+16}_{-19}$ & 94$^{+5}_{-14}$ & 0$^{+11}_{-0}$ & 0$^{+11}_{-0}$ & 30/33 \\
 & 0.1 & -0.0115 & 0.0320 & 0.0391 & 82$^{+11}_{-17}$ & 100$^{+0}_{-11}$ & 30$^{+18}_{-15}$ & 0$^{+11}_{-0}$ & 30/33 \\
\midrule
\multicolumn{10}{>{\raggedright\arraybackslash}p{16.2cm}}{Observed across the three fixed-database tests, spread of the per-database mean of the null $\approx0.0094$~Tg; within-database SD $\approx0.0409$~Tg.} \\
\bottomrule
\end{tabular}
\end{table*}

\subsection{Per-element floors for the resolved band}
\label{app:tracegas_measured}

The adopted model takes the wavelength dependence of its discrepancy term from the per-element prediction-error standard deviations of the ACE-FTS residual atlas at the $19$--$22$-km science altitudes (Appendix~\ref{app:acefloor}, Fig.~\ref{fig:ace_floor_atlas}), re-measured on the design's element grid centered on $8.80~\mu$m. It uses the measured scatter unscaled, $\approx1.86\times10^{-3}$~OD at $8.80~\mu$m, with its inter-element correlation.

The atlas of Appendix~\ref{app:acefloor} is built from $0.1$-$\mu$m elements, each with its own exclusion, training, and bootstrap, repeated on the design's grid ($7.80$, $7.90$, \ldots, $13.20~\mu$m, one element on the resonance), so every element of the band has its own measured standard deviation with no interpolation. The values run from $\approx1.86\times10^{-3}$~OD at $8.80~\mu$m through $\approx1.9$--$4.1\times10^{-3}$ across $7.8$--$9.3~\mu$m to $\approx10.5\times10^{-3}$ at $13.2~\mu$m (the 47 elements, with the saturated O$_3$ core $9.3$--$10.0~\mu$m excluded as in the retrieval). The floors are structured at the element scale (neighboring elements at $8.20$ and $8.30~\mu$m differ by a factor $\approx1.8$), real gas-residual structure that a coarser atlas averages over and that the resolved-band fit exploits.

The direct $0.1$-$\mu$m measurement already carries the intra-element correlation into the per-element numbers (the diagonal terms of the measured covariance alone would claim $\approx0.79$ against the measured $\approx1.86\times10^{-3}$~OD at $8.80~\mu$m). A full inter-element covariance cannot be extracted from the residual product at the atlas's per-element level. The adopted model therefore carries the measured neighbor correlation through the Gaussian of length $0.14~\mu$m above. Table~\ref{tab:robust_summary} gives the thresholds with independent and exponentially correlated floors and with a constant offset common to all mid-infrared elements. The offset is a tested gray mode, not a worst case, and an error parallel to the silica template would add directly to the amplitude variance.

\subsection{Covariance alternatives}\label{app:tracegas_comparisons}

Table~\ref{tab:error_budget_scenarios} collects the adopted model and its covariance alternatives. The radiometric term matters little; the discrepancy term sets most of the sensitivity, and its spectral correlation and a common gray offset change the band value by a few per cent. Table~\ref{tab:robust_summary} adds the perturbations of the background, the particle model, and the measurement altitude.

\begin{table*}[tp]
\centering
\caption{Numbered budget terms refer to Table~\ref{tab:error_budget}; $S_\mathrm{ref}$ is the reference transmission SNR. Sensitivity of the joint retrieval under the primary measurement model and its covariance alternatives. Masses are $3\sigma$ per $0.5$-km shell at $20$~km, band (47 elements), each with the triplet (band alone in parentheses).}
\label{tab:error_budget_scenarios}
\footnotesize
\setlength{\tabcolsep}{4pt}
\begin{tabular}{>{\raggedright\arraybackslash}p{8.0cm}>{\raggedright\arraybackslash}p{7.4cm}}
\toprule
\multicolumn{2}{>{\raggedright\arraybackslash}p{15.6cm}}{Sensitivity of the joint retrieval, $3\sigma$ per shell [Tg], band with the triplet (band alone)} \\
\midrule
Adopted model (terms 1--5) & $\approx0.116$ ($\approx0.169$); the quoted sensitivities \\
Term 1 separated into detector noise, shot noise and the systematic floor, with the shared reference & $\approx0.114$ \\
Term 3 independent between elements; exponentially correlated over $0.10$ / $0.20$ / $0.25~\mu$m & $\approx0.120$; $\approx0.123$, $\approx0.115$, $\approx0.111$ \\
Without term 3 (spectroscopic model only; elements beyond the ozone core on the adopted floors) & $\approx0.060$\\
Adopted model with a gray offset common to all mid-infrared elements as a 47th parameter & $\approx0.117$ \\
Adopted model at $S_\mathrm{ref}\to\infty$  & $\approx0.108$; the radiometric term adds $\approx8\,\%$ at $S_\mathrm{ref}=2000$ \\
\bottomrule
\end{tabular}
\end{table*}

\section{Vertical resolution and the multi-tangent retrieval}
\label{app:vertical}
\label{sec:dz_scaling}

This appendix converts slant optical-depth errors to extinction for retrieved shells of different thickness. It then carries the joint model through successive tangents and closes with a multi-tangent forward-and-inverse model that retrieves independently varying shells.

The slant-OD error is converted to an extinction by the onion-peeling
formula
\begin{equation}
\sigma_\alpha \;=\; g_\mathrm{peel}\,\frac{\sigma(\tau)}{P_{kk}},\qquad
P_{kk} \;=\; 2\sqrt{2\,R_\oplus\,\delta z},\qquad
g_\mathrm{peel}\approx1.10,
\label{eq:dz_convert}
\end{equation}
with $P_{kk}$ the chord length of the tangent ray through a $\delta
z$-thick shell and $g_\mathrm{peel}$ the white-noise onion-peeling amplification (the exact gain of the edge-bounded retrieval grid, Appendix~\ref{app:validation}). This conversion, and the scaling $\sigma_\alpha\propto\delta z^{-1/2}$ it implies, holds only for errors independent between tangent heights. The gas-removal floor has two parts with opposite vertical behavior. Photon and measurement noise, $\sigma_\mathrm{OE}\approx4.1\times10^{-4}$~OD in the element-observable budget of Appendix~\ref{app:tracegas_element}, is independent between tangents and falls as $\delta z^{-1/2}$. The line-intensity scatter of the database is carried by the same lines at every tangent, so it does not differ away in the onion-peel and survives as a fixed fractional error on the local gas extinction, $\epsilon_\mathrm{line}\alpha_\mathrm{gas}\approx4.1\times10^{-10}$~m$^{-1}$, independent of $\delta z$. The two terms cross at $\delta z_\star=g_\mathrm{peel}^{2}\sigma_\mathrm{OE}^{2}/[8R_\oplus(\epsilon_\mathrm{line}\alpha_\mathrm{gas})^{2}]\approx24$~km. The $0.5$--$1$-km range is therefore on the photon-limited branch, and the floor at $0.5$~km converts with the white onion-peel gain. The discrepancy term converts the same way only under the adopted scenario of independent errors between tangent heights (Table~\ref{tab:error_budget}), which turns the measured ACE-FTS scatter of $\approx1.86\times10^{-3}$~OD into $\approx1.28\times10^{-8}$~m$^{-1}$. Across-event scatter fixes neither the within-event height covariance nor a persistent bias, and the multi-tangent retrieval below tests correlated alternatives. Once $\delta z$ approaches the $\approx2$--$5$~km vertical scale of the gas and of the injected layer, the retrieved quantity becomes a thick-slab average, and the layer is diluted with clean air, so the threshold degrades even where $\sigma_\alpha$ keeps falling.

The thresholds are stated per $0.5$-km retrieved shell, at which the conversion is the white one. A coarser bin would lower the photon-limited part of $\sigma_\alpha$ as $\delta z^{-1/2}$ up to the dilution limit above and would credit the detectable mass through the mass conversion; no such credit is taken anywhere in the paper.

\subsection{Shell-equivalent normalization and coherent database errors}

\label{app:tracegas_geometry}Two further checks carry the geometry of the joint model through successive tangents. First, the silica row Jacobian, the transmission-weighted slant optical depth per teragram of the prescribed profile, is computed at every tangent height from $14$ to $60$~km in $0.5$-km steps and inverted with the exact path matrix of the edge-bounded grid; at the $8.80$-$\mu$m element the peeled profile is $\approx0.93$--$0.95$ of the forward model's layer-centred extinction per teragram between $17.5$ and $23$~km, the difference being the shell convention and the transmission weighting, and the slant-to-shell factor read from the rows at $20$~km is $\approx2.54$, against the $\approx2.55$ used in Appendix~\ref{app:tracegas_element}; the per-shell quantity of the paper is therefore a shell-equivalent normalization of the prescribed profile, not a retrieval of independently varying shells, which needs the multi-tangent forward and inverse model with the field of view, the sampling and the cross-height covariance built below. Second, a vertically coherent $+2\,\%$ error on every O$_3$ line is carried through the element observable at every tangent and peeled. At the $8.80$-$\mu$m element it changes the observable by $\approx4.5\times10^{-3}$~OD at $20$~km and peels to $\approx6.6\times10^{-9}$~m$^{-1}$, $\approx0.19$--$0.27$ of the $\epsilon_\mathrm{line}\,\alpha_\text{gas}$ identity between $17.5$ and $23$~km, because the increment of the observable with tangent height is smaller than that of the mean optical depth once the line cores saturate; the white conversion of the same increment would give $\approx3.1\times10^{-8}$~m$^{-1}$. The $\epsilon_\mathrm{line}\,\alpha_\text{gas}$ form is therefore an upper bound on the coherent term in the element observable, by a factor of about four at these heights, and the independent-error conversion exceeds it by a further factor of five; neither is a universal bound for an arbitrary covariance, which is why the adopted model carries the covariance of each term explicitly.

\subsection{Multi-tangent state and covariance}
The retrieval of independently varying shells is then carried out. The forward model evaluates the element observable at every tangent from $14$ to $40$~km in $0.5$-km steps, with the line-resolved gas model at each chord, and the state holds one silica amplitude per $0.5$-km shell in the per-shell units of Sect.~\ref{sec:problem} with the $20$-km spectral shape, the two sulfate amplitudes per shell with the four size-distribution parameters, and the gas nodes, the temperature offset, the CFC-12 amplitude, the source groups and the response parameters common to all tangents, $199$ parameters for $2600$ rows. The covariance is that of Table~\ref{tab:error_budget}, with the per-line scatter coherent across tangents (one database) and the discrepancy term independent between them, and the shell amplitudes carry no prior.

\subsection{Baseline retrieval}
At $20$~km the retrieved shell has a $3\sigma$ uncertainty of $\approx0.056$~Tg against the shell-equivalent $\approx0.116$~Tg of the single-tangent fit, with a correlation of $\approx-0.18$ between adjacent shells and an averaging kernel of $\approx1.00$ on itself, because the gas state and the size-distribution parameters are pinned by the other tangents and no longer absorb part of the silica at one height; the amplitude of the prescribed profile retrieved from all tangents has $\approx0.010$~Tg.

\subsection{Field of view and sampling}
A $0.5$-km boxcar field of view raises the $20$-km shell to $\approx0.074$~Tg and a $1$-km field of view to $\approx0.090$~Tg at $0.5$-km sampling, and $1$-km shells at $1$-km sampling with a $1$-km field of view give $\approx0.062$~Tg per shell.

The field of view integrates the transmitted radiance over its sub-rays, so the element observable of the field is minus the logarithm of the radiance-weighted mean of the sub-ray transmissions and every Jacobian column is the radiance-weighted mean of the sub-ray columns (the spatial counterpart of the spectral averaging of Eq.~\ref{eq:element_observable}); the quoted $\approx0.074$~Tg for the $0.5$-km field uses $0.125$-km sub-ray spacing. The $0.25$-km grid gives $\approx0.0703$~Tg, a $\approx4\,\%$ quadrature sensitivity; the $1$-km-field result changes by less than $1\,\%$ on halving the spacing. These values retain this numerical-precision qualification.

\subsection{Cross-height covariance scenarios}\label{app:vertical_crossheight}
A systematic floor common to all tangents of the event gives $\approx0.050$~Tg and a discrepancy term correlated over $1$ or $2$~km in height of $\approx0.045$ and $\approx0.037$~Tg, because what is common to neighboring tangents is separable from one shell, and database scatter independent between tangents ($\approx0.057$~Tg) changes nothing. With the sulfate profile prescribed in shape and six parameters common to all tangents, the shell would reach $\approx0.029$~Tg, which quantifies how much of the single-tangent uncertainty is attributable to the separation of silica from sulfate at one height.

\subsection{Scope of the multi-tangent result}
The sensitivities of this paper remain those of the single-tangent fit, which the closure test of Table~\ref{tab:element_mc} covers for that estimator. The multi-tangent inverse, which has no closure test of its own, shows that the single-tangent shell-equivalent convention is conservative by a factor of about two from a point-field perspective and by $1.3$ for a $1$-km one. That comparison is conditional on the common gas and size-distribution state of the inverse and on the declared covariance, in particular the vertical structure of the discrepancy term, which no measurement fixes; it is not a universal bound.

\section{Radiometric budget and detector options}
\label{app:radiometry}
\label{sec:mir_detectors}

This appendix gives the radiometric chain of the mid-infrared spectrograph. It shows that the random detector noise lies below the adopted systematic transmission floor and states the stability requirements that the same-event ratio does not remove. Table~\ref{tab:radiometric_budget}  gives the radiometric chain.

\begin{sloppypar}

The mid-infrared channels of a self-calibrated solar occultation are limited by systematics rather than by the detector. Table~\ref{tab:radiometric_budget} carries the chain for a $10$-cm aperture at $f/2$ (the $f$-number is focal length divided by aperture diameter), a $0.1$-$\mu$m element, $30\,\%$ throughput and the $\approx2.3\,\%$ of the solar disk seen by one $0.5$-km sample, with the solar irradiance anchored to the E490 standard \citep[ASTM International standard~E490;][]{ASTM_E490}. The element collects $\approx2.1~\mu$W at $8.80~\mu$m and $\approx80$~nW at $20.4~\mu$m before attenuation, a shot-noise ceiling of order $10^{6}$. The signal is spread over $2\times112$ pixels and integrated over the $0.17$--$0.5$-s dwell of one sample, and the reference is the mean of $100$ samples above $80$~km. With the sourced detector values, the transmission SNR after the ratio at $8.80~\mu$m is $\approx2.9$--$5.1\times10^{4}$, fifteen to twenty-five times above the adopted systematics cap. Uncooled fore-optics add $\approx0.5\,\%$ at $8.80~\mu$m and $\approx3\,\%$ at $20.4~\mu$m of the solar power per pixel, an offset to be subtracted rather than a noise, and limb emission at $20.4~\mu$m is likewise a bias (Appendix~\ref{app:secondband}).

The same-event ratio cancels the multiplicative response terms common to the two measurements (absolute calibration, throughput, gain if constant over the event) and not additive offsets, nonlinearity or drift within the $\approx23$--$70$~s between the reference and the $20$-km sample; holding those to the $5\times10^{-4}$ budget requires subtracting the $300$-K background on the element to $\approx11\,\%$ of itself, a quadratic nonlinearity below $1.3\times10^{-3}$ over the dynamic range, a gain drift below $7\times10^{-6}$ per second if the whole allowance is given to it over the longest $70$-s interval ($2\times10^{-5}$ per second at the fastest descent) and a focal-plane temperature stable to $\approx12$--$25$~mK over the event, requirements stated here, not demonstrated (the Thermal Emission Imaging System (THEMIS) holds its focal plane to $1$~mK; \citealp{Christensen2004}).

In the spectrograph, a pixel receives half the power of a $300$-K scene imaged at a focal ratio of $f/1$, the regime in which microbolometer noise figures are measured, so no attenuator is needed; a broadband imager pointed at the Sun would receive $\approx400$ times that and saturate.
\end{sloppypar}

The hardware comparison of Table~\ref{tab:radiometric_budget} uses a constant fractional transmission floor at the attenuated sample. For a $0.5$-km shell, this fractional transmission term maps to extinction as $\sigma_\alpha=K_\text{geom}/S_\mathrm{att}$, with $K_\text{geom}\approx6.9\times10^{-6}$~m$^{-1}$ from Eq.~(\ref{eq:alpha_floor}). At $S_\mathrm{att}=2000$ it gives $\sigma_\alpha\approx3.4\times10^{-9}$~m$^{-1}$. The adopted retrieval instead uses the photon-like surrogate $e^{y/2}/S_\mathrm{ref}$ with $S_\mathrm{ref}=2000$ (Table~\ref{tab:error_budget}). For that term alone the attenuated-sample SNR is $S_{\mathrm{att,rad}}=S_\mathrm{ref}e^{-y/2}$. This relation excludes the systematic and discrepancy contributions.

The $20.4~\mu$m co-retrieval floor of Appendix~\ref{app:secondband} ($\approx3.4\times10^{-9}$~m$^{-1}$) is reached only at $S_\mathrm{att}\approx2000$, the cap itself, and there the sourced microbolometer delivers $\approx1.6$--$2.8\times10^{3}$ before the cap (Table~\ref{tab:radiometric_budget}). The far-infrared band is therefore detector-limited at the short dwell, and its detector value at $20~\mu$m is not sourced. The required resolution is low, $R_\mathrm{spec}\approx88$ at $8.80~\mu$m rising to $\approx285$ at $28.5~\mu$m, which is undemanding.

\begin{table*}[tp]
\caption{Radiometric budget per $0.5$-km sample at a $20$-km tangent, with units in the row labels. The $8.80$-$\mu$m attenuation is $y=-\ln\langle\mathcal{T}\rangle$ including sulfate; the other two columns use the mean optical depth as an upper bound. This hardware comparison uses $S_\mathrm{att}=\mathcal{T}/\sigma_{\mathcal{T}}$ at the attenuated sample and a constant fractional systematic floor of $5\times10^{-4}$, applied only in the net-SNR row. It is separate from the adopted retrieval surrogate $e^{y/2}/S_\mathrm{ref}$ at $S_\mathrm{ref}=2000$. Assumptions are $D^*=10^9$~cm\,Hz$^{1/2}$\,W$^{-1}$, $2\times112$ pixels per element, bandwidth $1/(2t)$ for dwell time $t$, a mean reference of $100$ samples above $80$~km, and an uncalibrated covariance for the per-element systematic floor. The dwell values bracket tangent descent speeds of $1$--$3$~km\,s$^{-1}$. Appendix~\ref{sec:mir_detectors} specifies the source, optical power, sampling, stability and saturation assumptions. All entries except the assumed systematic floor are rounded model results.}
\label{tab:radiometric_budget}
\centering\footnotesize
\begin{tabular}{lccc}
\toprule
Quantity & $8.80~\mu$m & $11.40~\mu$m & $20.40~\mu$m \\
\midrule
Solar irradiance used (W\,m$^{-2}\mu$m$^{-1}$) & $0.393$ & $0.144$ & $0.0148$ \\
Element optical depth $y$ at $20$~km (gas; with sulfate) & $0.406$; $0.491$ & $0.258$; $0.317$ & $0.0861$; $0.122$ \\
Power on the element, exo-atmospheric ($\mu$W) & $2.11$ & $0.776$ & $0.0795$ \\
Power on the element, attenuated ($\mu$W) & $1.29$ & $0.565$ & $0.0704$ \\
Warm-optics ($300$~K) power per pixel relative to the attenuated solar power per pixel & $4.6\times10^{-3}$ & $0.0101$ & $0.0307$ \\
Detector noise per sample, $t=0.5$~s (pW) & $25.4$ & $25.4$ & $25.4$ \\
Shot-noise fractional error, attenuated sample, $t=0.5$~s ($\propto e^{y/2}$) & $2.1\times10^{-7}$ & $2.8\times10^{-7}$ & $6.0\times10^{-7}$ \\
Detector-noise fractional error, attenuated sample, $t=0.5$~s ($\propto e^{y}$) & $2.0\times10^{-5}$ & $4.5\times10^{-5}$ & $3.6\times10^{-4}$ \\
Shared-reference fractional error ($100$ samples) & $1.2\times10^{-6}$ & $3.3\times10^{-6}$ & $3.2\times10^{-5}$ \\
Systematic transmission floor (per sample and element) & $5.0\times10^{-4}$ & $5.0\times10^{-4}$ & $5.0\times10^{-4}$ \\
Transmission SNR $\mathcal{T}/\sigma_{\mathcal{T}}$ of the ratio, random terms, $t=0.5$~s & $5.1\times10^{4}$ & $2.2\times10^{4}$ & $2762$ \\
Transmission SNR $\mathcal{T}/\sigma_{\mathcal{T}}$ of the ratio, random terms, $t=0.17$~s & $2.9\times10^{4}$ & $1.3\times10^{4}$ & $1595$ \\
Net SNR with the systematic floor, $t=0.17$~s & $1995$ & $1976$ & $1247$ \\
Random $\sigma_\alpha$, $t=0.17$~s ($10^{-9}$~m$^{-1}$) & $0.234$ & $0.537$ & $4.31$ \\
Calculated far-infrared gas-removal floor ($10^{-9}$~m$^{-1}$) & -- & -- & $3.4$ \\
\bottomrule
\end{tabular}
\end{table*}
\clearpage

Flight heritage brackets the detector choice. At $8.80$ and $11.4~\mu$m an uncooled microbolometer clears the systematic cap (transmission SNR after the ratio $\approx1.3$--$5.1\times10^{4}$), and passively cooled ($80$--$100$~K) HgCdTe is the flown alternative, as on ACE-FTS \citep{Bernath2005}, so solar occultation below $\sim\!13~\mu$m needs no cryocooler. At $20.4$ and $28.5~\mu$m, the only photon detectors are extrinsic silicon detectors, which require $\sim\!6$--$7$~K operation. This is a constraint of detector availability, not of photons, because the source is the Sun. An uncooled microbolometer or thermopile at $D^{*}\sim10^{9}$~cm\,Hz$^{1/2}$\,W$^{-1}$ reaches a transmission SNR of $\approx1.6$--$2.8\times10^{3}$ at $20.4~\mu$m, within a factor $\approx1.4$ of the cap. The far-infrared detector choice is therefore a trade-off between uncooled thermal and cryogenic photon detectors, to be demonstrated at the required wavelength and noise, and the paper does not assume that the far-infrared bands require cryogenics (Sect.~\ref{sec:materials}).

The microbolometer is the baseline because its staring two-dimensional format records the dispersed spectrum and the solar reference simultaneously, and its time constant is $12$~ms, not because it is more sensitive. Measured detectors reach $D^{*}\approx0.8$--$1.7\times10^{9}$~cm\,Hz$^{1/2}$\,W$^{-1}$. These include uncooled VO$_x$ arrays at $17$-$\mu$m pitch with a noise-equivalent temperature difference below $35$~mK at $f/1$ and $30$~Hz \citep{Mizrahi2013}, the E-THEMIS flight array \citep{Christensen2024}, the Mars Climate Sounder thermopiles \citep{Foote2003} and the DLATGS pyroelectric detector of OTES and L'TES \citep{Christensen2018,Christensen2024ltes}. We adopt $D^{*}=10^{9}$~cm\,Hz$^{1/2}$\,W$^{-1}$ at $17$-$\mu$m pitch, a noise-equivalent power of $\approx1.7\times10^{-12}$~W\,Hz$^{-1/2}$ per pixel, an order of magnitude below the limit of an ideal $300$-K thermal detector \citep{Wang2025}. Beyond $\sim\!28~\mu$m, a pixel absorbs inefficiently, and the E-THEMIS $28$--$80~\mu$m sub-array with a broadband absorber \citep{Christensen2024} demonstrates spectral response, not occultation SNR, across the $28.5$-$\mu$m calcite mode.

\subsection{Baseline detector and resource assumptions}
The measurement is a same-event ratio against the exo-atmospheric Sun \citep{Chu1989}, and flown occultation instruments are capped near a per-sample transmission $S_\mathrm{att}\sim2000$ by instrument systematics whose attribution is not established. We adopt this cap for the hardware comparison. The adopted retrieval instead uses the reference value $S_\mathrm{ref}=2000$, at which the radiometric term adds $\approx8\,\%$ to the band sensitivity (Table~\ref{tab:error_budget_scenarios}).

What would move the threshold is a lower per-element residual than the ACE-FTS record shows, onto which the sensitivity maps nearly linearly (halving the discrepancy term lowers the band threshold of the adopted model by $\approx33\,\%$, Table~\ref{tab:robust_summary}). No mass, power, thermal, or duty-cycle budget is made here; ``small-satellite class'' is a design objective supported only by flown analogs (SAGE~III $76$~kg and $80$~W; THEMIS $11$~kg and $14$~W; E-THEMIS $16$~kg and $35$~W; \citealp{Christensen2004,Christensen2024}), not a verified figure.
\section{The ACE-FTS residual floor and the sulfate background}
\label{app:acefloor}

This appendix documents the evidence from the Atmospheric Chemistry Experiment Fourier Transform Spectrometer (ACE-FTS) used in Sect.~\ref{sec:demo}. It first describes the instrument and compares its mission-averaged atlas with the forward model. It then defines the sample and the estimator behind the per-element residual floor quoted in Sect.~\ref{sec:scisat_residuals}, reports the floor's uncertainty, altitude dependence and wavelength dependence, and fits the sulfate background to the epoch composites. Throughout, ``element'' is the design's $0.1$-$\mu$m flat-response element (Sect.~\ref{sec:solution_band}) and all quantities are slant residual-ratio optical depths. The residual product retains the gas removal of the ACE-FTS processing at its native $0.02$~cm$^{-1}$ resolution, so the floor characterizes the background representation and the residual variability of that product, not the low-resolution gas co-retrieval of the proposed instrument (Appendix~\ref{app:joint}). The null and volcanic-control tests on the same spectra are in Appendix~\ref{app:acetests}.

\subsection{ACE-FTS instrument and atlas comparison}\label{app:ace_instrument}\label{sec:scisat_874}

The instrument is ACE-FTS on SCISAT-1 \citep{Bernath2005,Bernath2017}, the only operating solar-occultation spectrometer covering the $8.80~\mu$m silica band. It records $750$--$4400$~cm$^{-1}$ ($2.2$--$13.3~\mu$m) at $0.02$~cm$^{-1}$ resolution ($R_\mathrm{spec}\approx5.7\times10^{4}$ at $8.80~\mu$m), one spectrum per 2~s, with InSb and HgCdTe detectors at $\sim\!80$~K on a passive radiator; its $1.25$~mrad field of view projects to $3$--$4$~km at the limb with $2$--$6$~km vertical sampling, and the single-spectrum signal-to-noise ratio is $\sim\!300$ over most of the band \citep{Bernath2017,Boone2005}. 

The companion Measurement of Aerosol Extinction in the Stratosphere and Troposphere Retrieved by Occultation (MAESTRO) spectrophotometer \citep{McElroy2007} and the two solar imagers \citep{Gilbert2007} provide visible/NIR extinctions with known biases \citep{Vanhellemont2008}.

One $0.1$-$\mu$m element spans ${\sim}650$ independent ACE-FTS samples, so binning alone gives an element signal-to-noise ratio of order $10^{4}$, far above what the per-element errors of the measurement model require ($\approx1.9\times10^{-3}$~OD, Table~\ref{tab:error_budget}). The scatter of the residual product is therefore set by systematics, which Sect.~\ref{sec:scisat_residuals} measures.

Element optical depths here and below are the element observable $-\ln\langle \mathcal{T}\rangle$ of Appendix~\ref{app:tracegas_element}, $\approx0.45$ at the $8.80$-$\mu$m element of the atlas below against a mean resolved optical depth of $\approx0.53$.

\begin{figure*}[t]
\centering
\includegraphics[width=17cm]{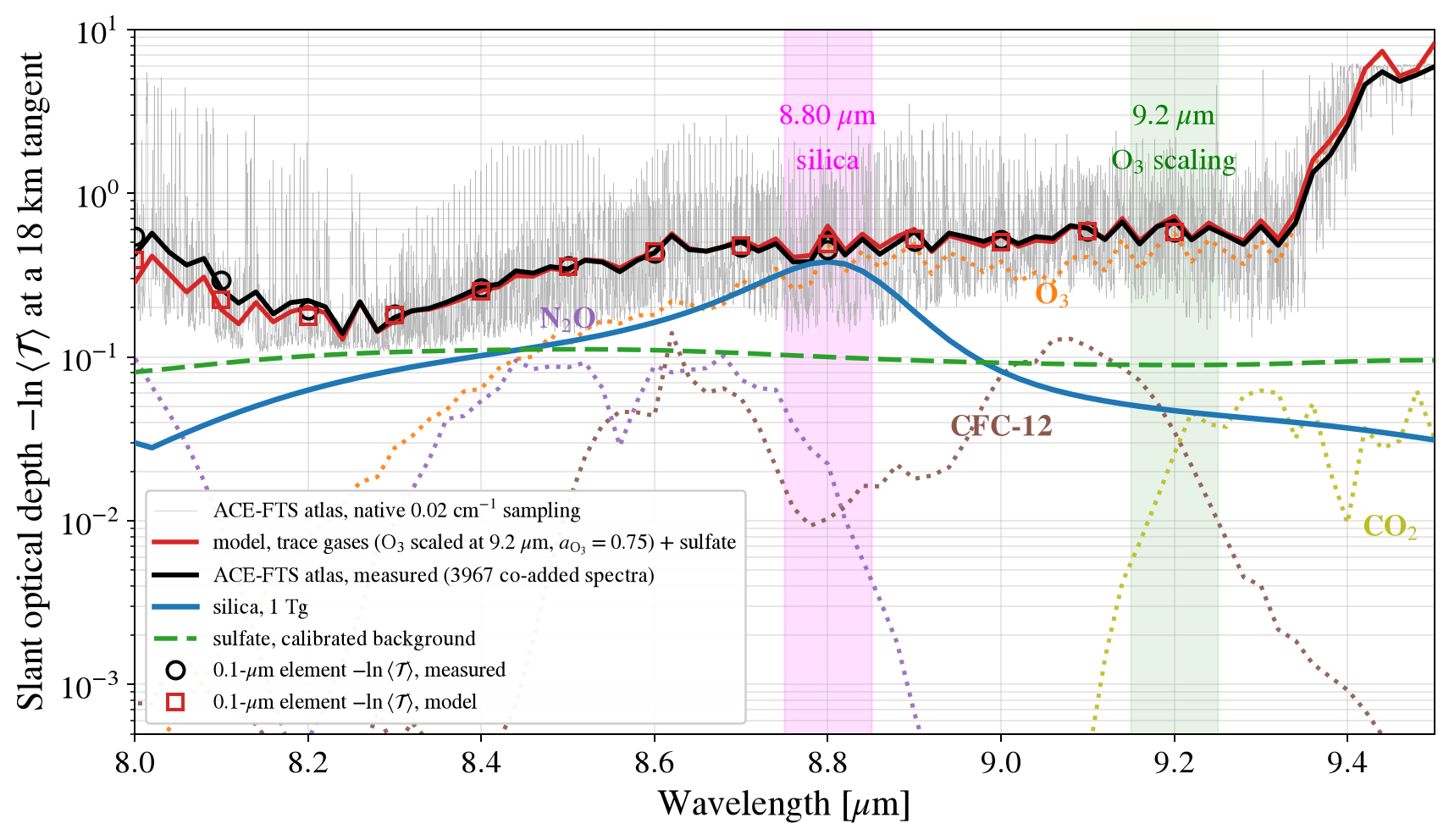}
\caption{Element optical depth $-\ln\langle \mathcal{T}\rangle$ at an $18$-km tangent around the $8.80$-$\mu$m silica element, on $0.02$-$\mu$m boxcars (curves) and on the design's fifteen $0.1$-$\mu$m elements (markers), with both sides in the same convention. The transmittances are averaged over each element before the logarithm. Grey shows the atlas at its native $0.02$-cm$^{-1}$ sampling. Dotted curves show the individual gases of the model (O$_3$ scaled, N$_2$O, CFC-12; CO$_2$ beyond $9.3~\mu$m, outside the range of the explicit gas model). Black shows the ACE-FTS Atmospheric Atlas \citep{Hughes2014}, tropical $16$--$20$~km bin (3967 co-added spectra, $0.02$-cm$^{-1}$ resolution). Red shows the line-resolved forward model (O$_3$, N$_2$O, CH$_4$, H$_2$O, CFC-12 and the calibrated sulfate background) with multiplicative ozone-profile scale $a_{\mathrm{O}_3}\approx0.75$ relative to the reference midlatitude climatology, fitted to the measured $9.2$-$\mu$m element (green band); the $8.80$-$\mu$m element (magenta band) is predicted ($\approx0.491$ against the measured $\approx0.453$). Blue shows $1$~Tg of silica. Green dashed curves show the calibrated sulfate background. The curves are not the mean optical depth $\langle\tau\rangle$ of the resolved lines, which is $\approx1.19$ at the $8.80$-$\mu$m element for the midlatitude climatology at $20$~km (Appendix~\ref{app:tracegas_element}).}

\label{fig:ace_atlas}
\end{figure*}

The public ACE-FTS Atmospheric Atlas \citep{Hughes2014} (data set \citealp{ace_atlas_data}) distributes mission-averaged limb transmittances in 4-km tangent-height bins. Figure~\ref{fig:ace_atlas} compares its tropical $16$--$20$~km bin (3967 co-added spectra, mean tangent height $\approx18.0$~km) with the forward model, both in the element observable. A single ozone scaling is fitted to the ozone-dominated $9.2$-$\mu$m element, $\approx0.75$ with the calibrated sulfate background and $\approx0.99$ for a gas-only model. The predicted $8.80$-$\mu$m element is then $\approx0.491$~OD against the measured $\approx0.453$~OD, or $\approx0.457$~OD for the gas-only model. The difference is the sulfate share of the $9.2$-$\mu$m element, which a one-parameter scaling cannot separate and the full co-retrieval fits. At this tangent the measured gas load, $\approx0.45$~OD, compares with $\approx0.36$~OD from a $1$-Tg silica layer and $\approx0.10$~OD from the calibrated sulfate background. The atlas is mission-averaged, so it tests only the static part of the gas-model error. The per-sounding scale comes from the residual product (Sect.~\ref{sec:scisat_residuals}).

\subsection{Sample}
The residual product \citep{Lecours2022} divides each measured transmittance spectrum by a gas-phase calculation (HITRAN2020 line parameters, ACE-FTS-retrieved volume mixing ratios, collision-induced absorption, and specified far-wing contributions) and bins the result to approximately $2$~cm$^{-1}$; saturated samples are flagged. The distributed files precede the matched-reference calibration used in the published sulfate retrievals \citep{Boone2022,Bernath2026}. We use the v5.3 distribution of the released residual set; the files are byte-identical to their archived v5.2 counterparts (Sect.~\ref{sec:scisat_residuals}). The v5.2 Level-2 release (FRDR, doi:10.20383/103.01245; \citealp{ace_v52_residual_data}) is distributed by the ACE-FTS team; the extracts used in this paper, the 143 occultations of this sample and the 42 ash-flagged occultations of Sect.~\ref{sec:demo}, are not redistributed, and the analysis repository lists the occultations and provides the script that rebuilds the extracts from the release, and the level-1 transmission spectra are not used. The release is a curated seasonal sample, not a global random sample. It contains no occultations between $75^\circ$\,S and $15^\circ$\,N. The core sample used here and in Sect.~\ref{sec:demo} comprises the 143 occultations at $20.1$--$25.0^\circ$\,N in June--August, spanning 2004--2024, with residual spectra in the $19$--$22$~km tangent range, the closest to the tropics the released data allow. For the floor analysis we select exactly one native spectrum per occultation, the available tangent height closest to the midpoint of the specified interval; the $16$--$19$, $19$--$22$, and $22$--$25$~km samples contain 115, 143, and 142 occultations, respectively. Each native spectrum is interpolated to a common $2$-cm$^{-1}$ grid only where both bracketing samples have finite, positive transmittance; flagged gaps remain missing. The primary analysis grid is $750$--$1600$~cm$^{-1}$ (426 bins).

\subsection{The two-mode background model}
Let $\nu$ denote wavenumber and $\mathcal{T}_{\mathrm{res},i}(\nu)$ the measured-to-calculated transmittance ratio for occultation $i$. For its spectral bin at $\nu$, the residual optical depth $y_i(\nu)=-\ln \mathcal{T}_{\mathrm{res},i}(\nu)$ is modeled as
\begin{equation}
y_i(\nu)=x_{1,i}\,m_1(\nu)+x_{2,i}\,m_2(\nu)+A(\nu)+\epsilon_i(\nu),
\label{eq:ace_rank2}
\end{equation}
where the amplitudes $x_{1,i}$ and $x_{2,i}$ are the measured mean ODs over the two cleanest broadband aerosol windows, $8.0$--$8.9$ and $10.5$--$12.2~\mu$m, and the modes $m_1$, $m_2$ and the intercept $A(\nu)$ are estimated bin by bin by ordinary least squares over the ensemble (at least 40 valid occultations per bin), and $\epsilon_i(\nu)$ is the per-occultation residual, whatever the two modes and the intercept do not capture, whether measurement noise, gas-removal error, or aerosol structure beyond rank two; its element-averaged scatter across occultations, under the holdout rules of the next subsection, is the floor this appendix reports. The modes are empirical functions, not prescribed Mie spectra; the intercept absorbs structure common to all occultations, whatever its origin, and is therefore an \emph{empirical} intercept rather than an identified instrumental or gas-removal term. Two modes suffice predictively. With a complete calendar year excluded from training and the held-out spectra evaluated on strict primary-window bins outside both proxy bands, the pooled true rms falls from $\approx0.01195$~OD for one proxy to $\approx0.00327$~OD for two, while a third proxy ($5.2$--$5.5~\mu$m) gives $\approx0.00310$~OD and adding temperature, H$_2$O, O$_3$, tangent-height, sunrise/sunset, and year covariates gives $\approx0.00309$~OD, diminishing returns that support the parsimonious two-mode predictor without establishing exact rank two.

\subsection{The full-element, held-year estimator}
For an element centered at $\lambda_0$ with width $\Delta\lambda=0.1~\mu$m, every contributing bin plus a $4$-cm$^{-1}$ guard on each side is removed from \emph{both} amplitude proxies and from the test-spectrum amplitude fit, so that no part of the target element informs its own prediction; this applies at every target wavelength, including targets inside the $10.5$--$12.2$-$\mu$m proxy. The basis and fitting mask are learned from all calendar years except the evaluated year. With the basis fixed, least squares over eligible $750$--$1600$-cm$^{-1}$ bins outside the exclusion gives the test-spectrum prediction $\widehat y_i=A+a_i m_1+b_i m_2$, where $a_i$ and $b_i$ are amplitudes fitted to the test spectrum outside the exclusion, distinct from the training proxies $x_{1,i}$ and $x_{2,i}$. Training bins require at most $1\,\%$ missing values and $|A|\le0.005$~OD, at least 40 unique training observations per fitted bin, and at least 80 fitting bins per test spectrum; each proxy must retain at least five bins and $80\,\%$ valid coverage in every training observation. The target itself is never screened. \emph{Every} bin contributing to the prescribed element response must be observed and predicted, or the element is unavailable for that occultation. A reported floor requires at least 40 complete predictions spanning five years.

Let $B$ be the set of bins contributing to the element, $j$ a bin index, $y_{ij}=y_i(\nu_j)$ and $\widehat y_{ij}$ its predicted value. For normalized flat-response weights $\omega_{\mathrm{bin},j}$ with $\sum_{j\in B}\omega_{\mathrm{bin},j}=1$ (the wavelength overlaps of the common-grid cells with the element, including fractional edge cells), the element observation and its prediction error are
\begin{equation}
q_i=-\ln\!\sum_{j\in B}\omega_{\mathrm{bin},j}\exp(-y_{ij}),\qquad
 \epsilon_{\mathrm{pred},i}=q_i+\ln\!\sum_{j\in B}\omega_{\mathrm{bin},j}\exp(-\widehat y_{ij}),
\label{eq:ace_element_error}
\end{equation}
and the quoted floor is the centered sample standard deviation of $\epsilon_{\mathrm{pred},i}$ across occultations, an across-sounding element-prediction scatter, not a within-element spectral rms. Because Eq.~(\ref{eq:ace_element_error}) averages the \emph{published residual ratio}, it is a specified average of the available data. A different instrument would measure a ratio of weighted transmittance integrals whose effective weights depend on the gas transmittance itself, and that quantity cannot be reconstructed from the released $2$-cm$^{-1}$ residuals. The statistic characterizes prediction error in the residual product; it does not isolate instrumental noise, establish an absolute gas-removal bias, or exactly emulate the gas-removal pipeline of the instrument designed in Sect.~\ref{sec:design}.

\subsection{Results at \texorpdfstring{$8.80~\mu$}{8.80 µ}m}
\label{app:acefloor_880}
At $8.80~\mu$m all 143 native-height spectra at $19$--$22$~km
supply a complete element. The floor is $\sigma(\tau_{8.80})\approx1.86\times10^{-3}$~OD, with a $95\,\%$ year-bootstrap percentile interval of $\approx[1.63,2.26]\times10^{-3}$~OD. Each of the 500 bootstrap draws resamples entire calendar years and then repeats the full analysis, basis estimation, masking, and amplitude fitting, with all copies of the evaluated year removed from training together, so the interval includes training variability rather than merely resampling a fixed residual vector. All 500 draws are valid for this element. The mean prediction error is $\approx3.9\times10^{-6}$~OD; this small mean does not bound a common absolute bias absorbed during training. The altitude dependence is strong. At $22$--$25$~km the floor improves to $\approx1.24\times10^{-3}$~OD (142 spectra), while at $16$--$19$~km it degrades to $\approx6.32\times10^{-3}$~OD (115 spectra; 488 of 500 draws succeed), so the quoted floor applies at the $19$--$22$~km science altitudes and above. Split by epoch, the floor is $\approx2.0\times10^{-3}$~OD in the undisturbed epoch and $\approx2.2\times10^{-3}$~OD after Hunga Tonga, so it is set by the product's systematics rather than by aerosol variability.

The errors are spectrally correlated. For per-bin prediction errors with sample covariance $\mathbf{C}_\mathrm{emp}$ and a column vector $\bm{\omega}_\mathrm{bin}$ of the normalized bin weights, the linearized element variance $\bm{\omega}_\mathrm{bin}^{\top}\mathbf{C}_\mathrm{emp}\bm{\omega}_\mathrm{bin}$ (superscript $\top$ denotes transpose) gives an SD of $\approx1.86\times10^{-3}$~OD, matching the exact nonlinear statistic, whereas discarding the off-diagonal terms would claim $\approx0.785\times10^{-3}$~OD; with the full $0.1$-$\mu$m exclusion held fixed, narrowing the averaging width to $0.08$ and $0.04~\mu$m gives $\approx1.90$ and $\approx2.01\times10^{-3}$~OD. Wavelength averaging therefore yields far less improvement than independent-bin counting would suggest. This is the quantitative basis for treating the floor as one systematic number per element rather than beating it down with bandwidth. The measured covariance includes background-prediction error, common-grid interpolation, and any physical or instrumental contributions, and does not identify their separate origins.

\subsection{Wavelength dependence and candidate-material bands}
\label{app:acefloor_atlas}
\begin{figure*}[t]
\centering
\includegraphics[width=14cm]{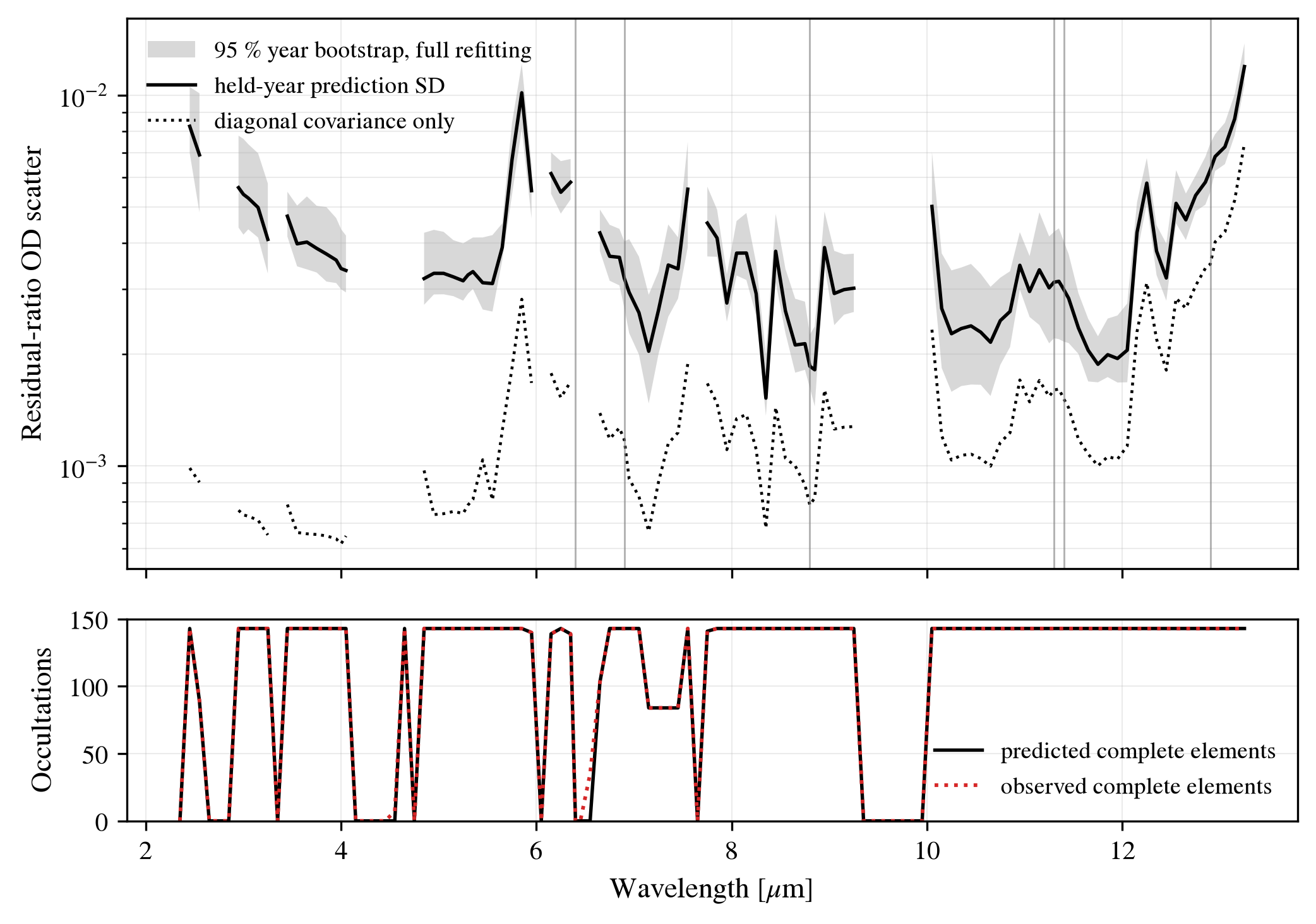}
\caption{Full-element residual floors at $19$--$22$~km for the $0.1$-$\mu$m element. The top panels show SD of the exact residual-ratio element error, with pointwise $95\,\%$ percentile intervals from full-refit year resampling. The dotted curve uses only diagonal terms of the linearized covariance. Vertical guides mark the six in-range material-motivated centers (Table~\ref{tab:ace_floors}). The bottom panels show observed and predicted complete-element counts, exposing spectral coverage failures. Gaps are not assigned zero error; neighboring points can represent different eligible samples.}
\label{fig:ace_floor_atlas}
\end{figure*}

Figure~\ref{fig:ace_floor_atlas} surveys $0.1$-$\mu$m elements with centers spaced by $0.1~\mu$m across the complete-element range $2.35$--$13.25~\mu$m (110 centers), each target receiving its own exclusion, training, and bootstrap; Table~\ref{tab:ace_floors} adds the elements at the candidate-material bands of Sect.~\ref{sec:materials}. The floor is not spectrally uniform at $19$--$22$~km. It is $\approx3.21\times10^{-3}$~OD at $6.9~\mu$m (calcite), $\approx3.13$ and $\approx2.99\times10^{-3}$~OD at $11.3$ and $11.4~\mu$m (dolomite, calcite), and $\approx6.28\times10^{-3}$~OD at $12.9~\mu$m (alumina), against $\approx1.86\times10^{-3}$~OD at the silica band, the silica element sits in the cleanest part of the surveyed range, and alternative-material monitoring at the red end pays a floor penalty of up to $3\times$. Across the 46 elements of the atlas scan across the $7.8$--$13~\mu$m band the floors run from $\approx1.5$ to $\approx11.9\times10^{-3}$~OD\ (on the design's own grid, centred on $8.80~\mu$m and re-measured the same way, the $47$ elements, $7.80$ to $13.20~\mu$m with the $9.3$--$10.0~\mu$m ozone core excluded, which is what ``$7.8$--$13~\mu$m'' denotes throughout, run from $\approx1.9$ to $\approx10.5\times10^{-3}$~OD), and they are structured at the $0.1$-$\mu$m scale. An element at $8.35~\mu$m predicts to $\approx1.5\times10^{-3}$~OD, its neighbor at $8.45~\mu$m to $\approx3.8\times10^{-3}$, reflecting gas-residual structure in the divided spectra that a wider element averages over. The full $6.4$-$\mu$m dolomite element cannot be predicted under the coverage requirements at this height but is evaluable for 124 occultations at $22$--$25$~km, with SD $\approx5.08\times10^{-3}$~OD. Outside $750$--$1600$~cm$^{-1}$, the prediction extrapolates the background model beyond its amplitude-fitting domain, and model inadequacy can contribute substantially to the short-wavelength scatter. Bands at $13.7$ and $14.0~\mu$m and the longer-wavelength candidates at $20.4$ (Appendix~\ref{app:secondband}), $20.7$, $24.9$, $28.5$, and $29.2~\mu$m lie outside ACE-FTS coverage; no empirical floor is assigned to them by extrapolation.

\begin{table}[t]
\caption{Measured residual floors for full $0.1$-$\mu$m elements at $19$--$22$~km, using one native tangent spectrum per occultation and complete calendar-year holdout. Here $N_\mathrm{occ}$ is the number of retained occultations with complete element predictions. SD and $95\,\%$ full-refit year-bootstrap intervals are in $10^{-3}$ residual-ratio OD. The five evaluable bands retain all 143 occultations and all 500 bootstrap draws. A dash denotes insufficient complete predictions, not a zero floor. All SD and interval entries are rounded measured statistics.}
\label{tab:ace_floors}
\centering
\begin{tabular}{llrrr}
\toprule
Motivating material & Center ($\mu$m) & $N_\mathrm{occ}$ & SD & $95\,\%$ interval \\
\midrule
Dolomite & 6.4 & 0 & --- & --- \\
Calcite & 6.9 & 143 & 3.21 & $[2.67, 4.04]$ \\
Silica & 8.80 & 143 & 1.86 & $[1.63, 2.26]$ \\
Dolomite & 11.3 & 143 & 3.13 & $[2.21, 4.28]$ \\
Calcite & 11.4 & 143 & 2.99 & $[2.16, 4.04]$ \\
Alumina & 12.9 & 143 & 6.28 & $[5.48, 7.40]$ \\
\bottomrule
\end{tabular}
\end{table}

\subsection{Consistency checks and scope}
Two families of checks bracket the estimator. First, disjoint occultation pairs matched only on the off-target proxies (native tangent heights within $0.5$~km, greedy selection on standardized proxies, predeclared prefixes of 10--50 pairs, metric and assignments recomputed in every resample) give $\mathrm{rms}[(q_i-q_k)/\sqrt2]\approx1.73\times10^{-3}$~OD at $8.80~\mu$m for the first 30 standard pairs; restricting pairs to different years gives $\approx2.14\times10^{-3}$~OD, and blue- and red-half proxy matching give $\approx2.70$ and $\approx1.88\times10^{-3}$~OD, while weak-window matching gives a much larger $\approx10.94\times10^{-3}$~OD. These variations can reflect background mismatch as well as correlations between the matching variables and the errors, so matching provides conditional corroboration and an assumption test, not an independent noise measure or a rigorous lower bound. Second, model alternatives. Adding a weak-window third mode lowers the $8.80$-$\mu$m point estimate to $\approx1.31\times10^{-3}$~OD (the paired resampling interval for the change, $\approx[0.14,0.78]\times10^{-3}$~OD, excludes zero), a five-mode quadratic alternative gives $\approx1.64\times10^{-3}$~OD, and at $12.9~\mu$m both alternatives remain near $6.4\times10^{-3}$~OD; widening or removing the spectral guard ($0$, $2$, $8$~cm$^{-1}$) moves the estimate within $\approx1.80$--$1.92\times10^{-3}$~OD. We retain these as sensitivity tests and do not select the smallest residual as the preferred floor. At $8.80~\mu$m the third mode would lower it by a quarter, and the quoted two-mode value is the conservative one.

The floor quoted in this paper is therefore a reproducible, conditional statement, the standard deviation of the prediction error of a prescribed $0.1$-$\mu$m element of the released ACE-FTS residual ratio, under a two-mode empirical background model with complete spectral and calendar-year holdout, on a curated northern-subtropical summer sample. It is not an independent validation of the proposed instrument.

\subsection{Epoch composites, two-component sulfate members, and the
GloSSAC anchor}
\label{app:acefloor_anchor}

The same decomposition supports a physical fit of the epoch composites of Sect.~\ref{sec:scisat_residuals}. For each epoch (2016.5--2018.5, 14 occultations; 2022--2023.5, 12), the canonical height-averaged $19$--$22$~km spectra are median-combined, the ensemble intercept $A$, estimated from all 143 occultations, is removed, and the remainder is fit on the 601 trusted bins of the full $750$--$4546$~cm$^{-1}$ grid by a two-component sulfate model. Mie extinction spectra computed from one laboratory H$_2$SO$_4$--H$_2$O optical-constants member (14 members, comprising \citealp{Biermann2000}, $57$--$80$~wt\,\%, $203$--$215$~K; \citealp{LundMyhre2003}, $48$--$76$~wt\,\%, $203$--$243$~K), with one fine and one coarse lognormal mode drawn from a 17-mode grid (median radii $40$~nm--$1.5~\mu$m) and nonnegative amplitudes.

Each member spectrum is normalized so that unit amplitude corresponds to a $525$-nm slant optical depth equal to that of the elevated reference background profile at a $20.5$-km tangent ($\approx0.457$). A fitted amplitude sum is therefore the model's own $525$-nm slant OD in units of that reference, and requiring the fitted sulfate to carry a prescribed $525$-nm extinction is a single linear constraint on the amplitudes. For the anchor, we use GloSSAC~v2.23, subsampled for each month and latitude of each occultation. Each occultation's matched (month, latitude) extinction profile is chorded at that occultation's own $19$--$22$~km tangent heights and averaged, giving epoch-median $525$-nm slant ODs of $\approx0.206$ (undisturbed) and $\approx0.453$ (post--Hunga Tonga). These are the slant-space equivalents of the matched $\mathrm{SAOD}_{525}\approx0.0048$ and $\approx0.0083$ quoted in the element and epoch comparisons below. (The single-tangent amplitude normalization and the height-averaging convention of the anchor agree to within $2\,\%$ for the reference profile shape, small against the GloSSAC-ACE-FTS matching itself.)

The \emph{leading} fit variant is anchor-constrained. The amplitude sum is pinned to the epoch's GloSSAC value, and the best member-mode pair is selected at stratospherically relevant member temperatures ($T\le223$~K). The undisturbed (2016.5--2018.5) composite is fit by the $65$~wt\,\%, $223$-K member of \citet{LundMyhre2003} with a $60$-nm ($\sigma_\mathrm{psd}=1.6$, with $\sigma_\mathrm{psd}$ the geometric size width) fine mode (amplitude $\approx0.369$) plus a $1.5$-$\mu$m ($\sigma_\mathrm{psd}=1.8$) coarse mode ($\approx0.080$), at $\approx0.0035$~OD rms; the post--Hunga Tonga composite by the $72$~wt\,\%, $213$-K member with a $100$-nm ($\sigma_\mathrm{psd}=1.5$) fine mode ($\approx0.947$) plus the same coarse mode ($\approx0.043$), at $\approx0.0029$~OD rms. These are genuine simultaneous solutions of the mid-infrared and $525$-nm records, not small-particle bookkeeping. The fine mode carries $\approx45\,\%$ (undisturbed) and $\approx73\,\%$ (post--Hunga Tonga) of the fitted $8.80~\mu$m element OD. Releasing the temperature restriction changes the rms by less than $2\times10^{-4}$~OD.

Fitting the mid-infrared spectra alone, without the anchor, improves the best rms only to $\approx0.0034$ and $\approx0.0027$~OD, so the anchor costs at most $2\times10^{-4}$~OD rms. The mid-infrared fit, however, does not measure the visible amplitude. Within the two-component family, the implied $525$-nm amplitude ranges over $\approx0.33$--$1.83$ times the anchor (undisturbed) and $\approx0.18$--$1.31$ times (post--Hunga Tonga), while the best rms degrades by less than $10\,\%$. A fixed \citet{Biermann2000} member at $70$~wt\,\% and $215$~K, with a $60$-nm ($\sigma_\mathrm{psd}=1.5$) fine mode and a $1$-$\mu$m ($\sigma_\mathrm{psd}=1.8$) coarse mode, also fits both composites, with rms residuals of $\approx0.0055$ and $\approx0.0035$~OD at $\approx0.81$ and $\approx0.57$ times the anchor.

Pinned to the same anchors, the nominal single-mode model ($100$~nm, $\sigma_\mathrm{psd}=1.6$) underpredicts the $8.80$-$\mu$m element by $\approx2.9\times$ (undisturbed) and $\approx2.0\times$ (post--Hunga Tonga). The mid-infrared excess of Sect.~\ref{sec:scisat_residuals} is therefore a property of that size distribution, not an inconsistency between the ACE-FTS and GloSSAC records. This holds within the member library, two lognormal modes, and the matched-anchor convention.
\section{ACE-FTS null and volcanic-control tests}
\label{app:acetests}

This appendix applies the aerosol retrieval to the presumed-null ACE-FTS occultations of Appendix~\ref{app:acefloor} and to two volcanic positive controls. 

\subsection{Null selection, fitting and scatter}\label{app:ace_null}
Since no silica injection is known to have occurred in the sampled years, the sample is a presumed null sample and the retrieval of Sect.~\ref{sec:solution} run on real occultations fits a silica mass amplitude $M_\text{sil}$ in the slant-fit convention, which should be consistent with zero within the residual scatter, and the scatter of the retrieved masses across occultations is the per-sounding sensitivity, measured rather than computed. The 101 ensemble occultations with a tangent height within $1.5$~km of $20.5$~km and at least two spectra above $30$~km (the only selection rule that excludes any of the 143; 42 fail it, none fails the tangent-height rule or the fit) supply ${\sim}215$ usable $2$~cm$^{-1}$ bins across $8.0$--$13.2~\mu$m ($760$--$1250$~cm$^{-1}$), self-calibrated bin by bin against the same occultation's ${\ge}30$~km spectra.

Each is fit with the six background parameters of Sect.~\ref{sec:solution_threshold} (both mode amplitudes and both modes' radius and width terms, linearized about the calibrated background at the occultation's own tangent height) plus the silica amplitude and a self-calibration constant, eight parameters in all; no visible/NIR datum enters. Every bin is weighted at a constant $8\times10^{-3}$~OD, the measured element floor spread over sixteen native $2$-cm$^{-1}$ bins, with $4\sigma$ bin clipping (which never triggers); the per-bin residual of the fit is $\approx4.4\times10^{-3}$~OD ($\chi^{2}$ per degree of freedom $\approx0.30$, with $\chi^2$ the sum of squared residuals divided by their assumed variances), so the propagated error, $\approx0.023$~Tg, is not a calibrated white-noise error, and rescaled by the residual it is $\approx0.013$~Tg. The quantity quoted is the empirical scatter.

The robust scatter ($1.4826$ times the median absolute deviation) of the retrieved mass is $\sigma(M)\approx0.026$~Tg, the ordinary standard deviation $\approx0.022$~Tg (the nulls are light-tailed, excess kurtosis $\approx-0.4$, no case beyond $2.4\sigma$, so the robust figure is the conservative one), the median is $\approx+0.011$~Tg, and $M_{\min}^{(3\sigma)}\approx0.079$~Tg in the convention of this fit. Normalized by the per-fit propagated error, $\approx69$, $\approx98$ and $100\,\%$ of the 101 lie within $1$, $2$ and $3\sigma$ of the fitted centre, the median ($\approx60$, $\approx94$ and $\approx99\,\%$ about zero).

The 20-year scatter contains a drift of the null level, $+0.023\pm0.003$~Tg per decade, with medians of $\approx-0.003$~Tg in 2004--2015 and $\approx+0.029$~Tg in 2016--2024. A block bootstrap over seasons gives the same standard error of $\approx0.003$~Tg per decade as the ordinary regression, and a fit to the 21 seasonal medians gives $+0.022\pm0.004$~Tg per decade. The origin of the drift, whether product ageing or background evolution against the fixed quiet-epoch linearization, is not determined here. Within either epoch the robust scatter is $\approx0.014$--$0.015$~Tg, close to the rescaled propagated error. The lag-one autocorrelation of the time-ordered nulls, $\approx0.42$, reflects this between-season drift; within a season it is consistent with zero. The 101 occultations span 21 seasons and carry an effective 36 independent samples for the null level (intraclass correlation $\approx0.48$). The per-sounding scatter uses all 101.

The largest excursion, $\approx2.4\sigma$, is what 101 Gaussian draws give, and a sample of this size constrains the null distribution to its $2.5\sigma$ level only; it cannot test the $4.5\sigma$ tail of the alarm level of Sect.~\ref{sec:design_far}.

\subsubsection{Nonlinear background and solver diagnostics}
A nonlinear refit of the same 101 occultations frees both modes' radius and width inside admissible ranges and recomputes the Mie extinction at every iteration. With the baseline ranges it converges for all 101 occultations with both acid optics. Over the two acid optics and over ranges halved or doubled, with every fit retained, the median null stays between $\approx-0.009$ and $\approx+0.010$~Tg and the robust scatter falls to $\approx0.016$--$0.023$~Tg. With the ranges doubled and the amplitudes unconstrained, $83$ and $94$ of the 101 fits converge within the limit of $40$ iterations. The fitted size parameters sit on a boundary of the admissible range in $\approx97$--$100\,\%$ of the fits, because the mid-infrared shape alone does not determine them. The null level therefore depends on the background representation at the $\pm0.01$~Tg level. The linearized scatter, the largest, is retained as the conservative figure. 

\subsubsection{Slant and shell-equivalent conventions}\label{app:ace_conventions}
The $0.079$~Tg empirical threshold is stated per slant fit at a $20.5$-km tangent, which collects the silica column of the whole layer ($\approx0.207$~OD per Tg at the $8.80$-$\mu$m element), whereas the design convention credits a $0.5$-km shell ($\approx0.0914$~OD per Tg; Eq.~\ref{eq:dz_convert}); the ratio is $c_\mathrm{sh}\approx0.207/0.0914\approx2.27$. The empirical threshold, three times the robust scatter, is $\approx0.079$~Tg in the slant convention and $\approx0.18$~Tg per shell; the formal threshold, three times the median propagated error, is $\approx0.070$ and $\approx0.16$~Tg. In the design convention the full-band null reads $\approx0.18$~Tg ($\approx0.14$--$0.20$~Tg over the placement of the element grid when the spectra are first averaged into the design's elements), close to the adopted joint-model band-alone value of $\approx0.169$~Tg.

Adding the visible/NIR triplet gives the adopted baseline of $\approx0.116$~Tg. The conversion is a change of convention, not a retrieval of independent $0.5$-km ACE-FTS layers.

\subsubsection{Incremental injection recovery}\label{app:ace_injections}
The injection-recovery test establishes incremental, baseline-relative recovery. Multiplying a synthetic silica layer of $0.05$, $0.1$, $0.2$ and $0.3$~Tg into the residual transmittance of each occultation and refitting raises the median retrieved mass by the injected mass (exactly: the native-bin fit is linear and no clipping triggers) with the scatter unchanged ($\approx0.026$~Tg). It does not remove the zero-injection offsets, which every recovered mass retains, $\approx+0.011$~Tg for the full-band fit, to be read against the pre-SAI record.

Because the injected layer is the same template that the linear estimator fits, the test is an implementation and linearity check, not an independent validation of absolute bias or of gas removal; a closure test with independently drawn truths, forward-modeled at line resolution before the instrument response, is reported for the modeled instrument in Appendix~\ref{app:joint}; it draws the discrepancy term from the declared covariance.

\subsection{Volcanic control statistics}\label{app:ace_controls}
Two positive controls test the composition discriminator on real solid and volcanic aerosol (Table~\ref{tab:ace_control_detailed}). The Ruang eruption (17~April 2024, $2^\circ$\,N) roughly doubled the mid-infrared aerosol optical depth in the June--August 2024 occultations (optical-depth increment $\Delta\tau_{8.80}\approx+0.038$ at $19$--$22$~km), an increment known independently to be sulfate after the first days \citep{Dodangodage2025}. Fit with the full background family the increment is read as sulfate (silica $-0.025\pm0.009$~Tg, ash mass-equivalent column $|M_\text{ash}|\lesssim0.03$~Tg); with the mode amplitudes but no shape terms it leaves a $\approx2.7\sigma$ silica-like residual, the false composition claim the marginalization exists to prevent.

The second control is a selected positive sample. \citet{Lecours2026} retrieve submicron volcanic ash mixed with sulfate from ACE-FTS residual spectra after the Puyehue-Cord\'on Caulle 2011 and Calbuco 2015 eruptions, and 41 of their flagged occultations (56 spectra at $9$--$14.5$~km, Southern Hemisphere) are in the v5.2 release. Run with the same eight parameters plus an ash column (Calbuco optical constants of \citealp{Deguine2020}; median radius $r_\mathrm{med}=0.085~\mu$m and geometric width $\sigma_\mathrm{psd}=1.6$), the discriminator returns ash above $3\sigma$ in 53 of the 56 spectra (median $\approx18\sigma$) against one of the 101 null occultations, prefers the ash shape in 54 of 56, and recovers a positive ash column in eight of the nine spectra with a published retrieval (eight occultations), larger than the published one in seven.

The mean log ratio over the eight pairs with a positive fitted column is $0.85\pm0.21$, a factor $\approx2.3$ with a $95\,\%$ interval of $\approx1.6$--$3.6$ (dispersion $\approx0.65$ in the log; an occultation-level resampling gives the same interval), six of the nine agree within the combined formal errors and seven within $2\sigma$, but a $\chi^{2}$ over the nine pairs rejects agreement at a common scale ($\approx50$ for $9$ degrees of freedom; $\approx40$ with our errors inflated by the fit residual), carried by one spectrum $\approx6\sigma$ above the published column and one for which our fit returns a negative column.

The comparison is between different size-distribution conventions and fitting ranges on the same source spectra, so it shows the sign and order of magnitude of the columns, not agreement at the formal-error level. The fits are not adequate at the per-bin level (median $\chi^{2}$ per degree of freedom $\approx4.1$ for the sulfate-only fit, $\approx2.6$ with ash); inflating the errors by that residual leaves $53$ of $56$ above $3\sigma$ (median significance $\approx18\sigma\to\approx11\sigma$), the shape preference ($54$ of $56$) unchanged, and the null sample at one of $101$. The silica channel is not fooled.

With the silica template alone, the fit is negative in $54$ of the $56$ flagged spectra, and neither positive value reaches $3\sigma$. With ash co-fitted, the silica mass returns to null ($-0.01\pm0.10$~Tg-equivalent). These are positive controls on selected samples that share the ACE-FTS source observations; they show that a solid component is read as such by this fit, not what fraction of injections a mission would detect, and they establish neither a mission-wide false-positive rate nor completeness.

\begin{table*}[tp]
\caption{The ACE-FTS control tests of the composition fit (six background parameters, the silica amplitude and a self-calibration constant, plus an ash column in the positive control; masses in the slant convention of the fits unless stated). Each row states what the test establishes and what it does not. For the uncertainties, $\sigma(M)$ is the robust scatter across occultations; $\pm$ values on single fits are formal propagated errors; the ash-column ratio carries the error of the mean over the eight matched spectra with a positive fitted column, while the $\chi^{2}$ and the agreement counts use all nine.}
\label{tab:ace_control_detailed}
\centering
\small
\begin{adjustbox}{max width=\textwidth}
\begin{tabular}{p{3.0cm}p{3.6cm}p{5.2cm}p{4.6cm}}
\toprule
Sample & What is tested & Result & Not established \\
\midrule
Null, 101 occultations near $20.5$~km, 2004--2024 (21 seasons, effective 36 independent samples for the level) & Retrieved silica with no silica present; scatter as the empirical sensitivity & $\sigma(M)\approx0.026$~Tg, median $\approx+0.011$~Tg; $M_{\min}^{(3\sigma)}\approx0.079$~Tg (slant), $\approx0.18$~Tg per $0.5$-km shell; null level drifts $\approx+0.023$~Tg per decade, within-epoch scatter $\approx0.014$--$0.015$~Tg & The adopted $\approx0.116$-Tg baseline (needs the visible/NIR triplet; band alone $\approx0.169$~Tg); the $R_\mathrm{spec}\sim100$ gas co-retrieval; the $4.5\sigma$ tail \\
Injection recovery, the same 101 with $0.05$--$0.3$~Tg of synthetic silica & Incremental recovery and linearity of the pipeline & Median rises by the injected mass (exactly for native bins; $\approx3\times10^{-4}$~Tg at $0.3$~Tg on the fifteen elements); scatter unchanged ($\approx0.026$~Tg) & Absolute offsets ($\approx+0.011$, $\approx-0.047$, $\approx-0.038$~Tg) are retained; gas removal; behaviour of a real, non-synthetic signal \\
Ruang 2024, seven June--August 2024 occultations, $\Delta\tau_{8.80}\approx+0.038$ & A real factor-two sulfate increment read by the discriminator & Read as sulfate, with silica $-0.025\pm0.009$~Tg, ash $\lesssim0.03$~Tg; without shape terms a spurious $\approx2.7\sigma$ silica residual & Discrimination of a solid against sulfate (the increment is sulfate) \\
Ash positive control, 56 spectra of 41 occultations flagged by \citet{Lecours2026}, $9$--$14.5$~km & A real solid component read with the background free & Ash above $3\sigma$ in 53/56 (1/101 in the null sample); ash shape preferred in 54/56; column $\approx2.3\times$ ($95\,\%$ interval $\approx1.6$--$3.6$) the published value for the 9 matched spectra, 6/9 within the combined errors, $\chi^{2}\approx50$ for 9 d.o.f.; silica with ash co-fitted $-0.01\pm0.10$~Tg-eq & Detection completeness, column agreement at the formal-error level, a mission false-positive rate, given the selected positive sample, lower altitudes, shared ACE-FTS source observations \\
\bottomrule
\end{tabular}
\end{adjustbox}
\end{table*}

\section{Sensitivity analyses}
\label{app:sensitivity}

This appendix presents the robustness scans for the adopted joint retrieval in Table~\ref{tab:error_budget}. Each perturbation is rebuilt in the forward model and evaluated through the joint retrieval with the triplet, the calibrated background, six free sulfate parameters, and a fitted silica amplitude. Unless stated otherwise, results refer to $20$~km and $0.1$-$\mu$m elements (the 47 elements of the band).

\subsection{Summary of the scans}

\begin{table*}[tp]
\caption{Single-sounding $3\sigma$ shell-equivalent thresholds in Tg at $20$~km, with the triplet, six free sulfate parameters and fitted silica amplitude. The band is $7.8$--$13~\mu$m at $0.1~\mu$m sampling. All entries use the adopted model of Table~\ref{tab:error_budget}. Parentheses distinguish the floor and altitude variants defined in the text. The empirical discrepancy is transferred from ACE-FTS; it is not an instrument performance measure. All entries are rounded model results.}
\label{tab:robust_summary}
\centering
\footnotesize
\setlength{\tabcolsep}{4pt}
\begin{adjustbox}{max width=\textwidth}
\begin{tabular}{p{7.0cm}c}
\toprule
Perturbation & Adopted model, band [Tg] \\
\midrule
Baseline & 0.116 \\
\midrule
Sulfate microphysics, post--Hunga Tonga calibration & 0.117 \\
Sulfate member optics, Biermann $70$~wt\,\%, $215$~K & 0.117 \\
Constant offset common to all mid-infrared elements, free & 0.117 \\
Uniform floors (adopted model, discrepancy term at the $8.80$-$\mu$m level everywhere) & 0.105 \\
mid-infrared floors $\times2$ / $\times0.5$ (adopted model, discrepancy term; all terms in parentheses) & 0.193 / 0.078 (0.210 / 0.068) \\
Floors exponentially correlated, $\ell_\lambda=0.1$ / $0.25~\mu$m (independent in parentheses) & 0.123 / 0.111 (0.120) \\
Background loading $\mathrm{SAOD}_{525}=0.003$--$0.010$ & 0.116--0.117 \\
Enlarged background family, third sulfate mode free ($r_\text{med}$, $\sigma_\mathrm{psd}$, amplitude; ten aerosol parameters, $49$ in the joint state) & 0.175 \\
Enlarged background family, second optics member (Biermann) as a free amplitude (eight aerosol parameters, $47$ in the joint state) & 0.130 \\
\midrule
Silica PSD width $\sigma_\text{psd}=1.5$ / $1.8$ & 0.128 / 0.198 \\
Silica $r_\text{med}=150$ / $600$~nm & 0.117 / 0.180 \\
Silica optics, \citet{Franta2016} & 0.135 \\
Coagulation, $1$ / $8$~Tg\,yr$^{-1}$ & 0.117 / 0.120 \\
Sulfate shell, $0.1$ / $0.3$ of the silica mass (Appendix~\ref{sec:res_psd}) & 0.144 / 0.196 \\
Reststrahlen peak, $r_\text{med}=150\to600$~nm & $8.79\to8.84~\mu$m \\
\midrule
Visible/NIR noise $\times0.5$ / $\times4$ & 0.116 / 0.117 \\
Altitude $16.5$ / $23.5$~km & 0.078 / 0.187 (0.179 / 0.142) \\
\bottomrule
\end{tabular}
\end{adjustbox}
\end{table*}

Table~\ref{tab:robust_summary} collects the scans; the subsections below give their conventions and interpretation.

\subsection{Scan conventions}

In Table~\ref{tab:robust_summary}, floor scaling acts on the discrepancy term alone; the values in parentheses scale all three mid-infrared terms. Constant-offset and exponential-correlation variants follow Table~\ref{tab:error_budget_scenarios}. The multi-tangent retrieval of Appendix~\ref{app:vertical_crossheight} represents the vertically coherent database case. The altitude rows hold the discrepancy term constant with altitude, and their parenthesized values instead scale it by the measured $16$--$ 19$-km and $22$--$25$-km bins in Appendix~\ref{app:acefloor}. These are alternative covariance assumptions, not independent measurements of the proposed instrument.

\subsection{The spectral element width}
\label{sec:element_width}

The detection uses the resolved band shape, so the width of the spectral elements that record it is a design parameter. We repeated the null test of Sect.~\ref{sec:scisat_nulltest} on the 101 ACE-FTS occultations with the spectra averaged into elements of each width, mid-infrared alone, and quote medians over five placements of the element grid (Table~\ref{tab:element_width}).

\begin{table*}[t]
\caption{Single-sounding threshold $M_{\min}^{(3\sigma)}$ [Tg] against the spectral element width $\Delta\lambda$, for the $7.8$--$13~\mu$m band (design calculation with the triplet and six background parameters free besides the silica amplitude). The columns give the number of elements $N_\mathrm{el}$ and the empirical ACE-FTS null test (mid-infrared only, the eight-parameter fit of Sect.~\ref{sec:scisat_nulltest}; median and range over the same five placements, per-shell convention). The ACE-FTS entries are rounded measured statistics.}
\label{tab:element_width}
\centering
\small
\begin{adjustbox}{max width=\textwidth}
\begin{tabular}{c cc}
\toprule
& \multicolumn{2}{c}{band $7.8$--$13~\mu$m} \\
\cmidrule(lr){2-3}
$\Delta\lambda$ [$\mu$m] & $N_\mathrm{el}$ & ACE-FTS [range] \\
\midrule
$0.05$ & 95 & $0.15$ [0.13--0.15] \\
$0.08$ & 60 & $0.16$ [0.15--0.16] \\
$0.1$ & 47 & $0.17$ [0.14--0.20] \\
$0.15$ & 32 & $0.19$ [0.11--0.27] \\
$0.2$ & 24 & $0.24$ [0.15--0.34] \\
$0.25$ & 19 & $0.22$ [0.14--0.34] \\
$0.3$ & 16 & $0.31$ [0.15--0.50] \\
\bottomrule
\end{tabular}
\end{adjustbox}
\end{table*}

Two results decide the choice. First, the real spectra saturate below $\sim\!0.1~\mu$m. The residuals of neighbouring $0.1$-$\mu$m elements are correlated at $\approx0.61$, at $0.2~\mu$m separation at $\approx0.14$, and are uncorrelated beyond $0.3~\mu$m, so halving the element from $0.1$ to $0.05~\mu$m gains $\approx15\,\%$ on the band. Second, coarsening costs steadily and becomes fragile. From $0.1$ to $0.25~\mu$m, the band's empirical threshold rises from $\approx0.17$ to $\approx0.22$~Tg per shell, and its dependence on the element-grid placement increases from $\approx0.14$--$0.20$~Tg to $\approx0.14$--$0.34$~Tg. One sampling of $0.1~\mu$m across the whole band therefore sits at the knee. It is the sampling at which the trace-gas co-retrieval was tested by synthetic closure. Residual scatter was measured separately in the high-resolution gas-processed ACE-FTS product. A flight design may settle on another width for detector or grating reasons; the scans show what that would cost. 

\subsubsection{Resonance placement and element averaging}
For the baseline silica size distribution the silica \emph{aerosol-extinction} peaks fall at $\approx8.80~\mu$m (primary band) and $\approx20.4~\mu$m (secondary band), blueward of the imaginary-index maxima at ${\sim}9.1$ and ${\sim}21.2~\mu$m, because the Mie cross section maximizes where the real index dips to its minimum. We place the channels at these extinction peaks. Unlike everything in the visible/NIR, these band positions are almost independent of the PSD.

At $8.80~\mu$m the particles are deep in the Rayleigh regime ($x = 2\pi r/\lambda \approx 0.19$ for $r_\text{med}=268$~nm), so the band is an absorption feature of the \emph{material}, not a size resonance. Across $r_\text{med}=100$--$500$~nm and $\sigma_\text{psd}=1.05$--$1.8$, far beyond any plausible dispersion, the primary extinction peak moves by less than $0.06~\mu$m and the secondary peak not at all, while the per-Tg extinction collected by the fixed $8.80~\mu$m element varies by less than $12\,\%$ except for the widest distributions, whose large-particle tail carries mass out of the resonance ($\approx-27\,\%$ at $\sigma_\text{psd}=1.8$ for the nominal radius, $\approx-55\,\%$ at $500$~nm). The residual PSD sensitivity, through the band \emph{width}, is quantified in Sect.~\ref{sec:res_psd}.

The primary extinction peak has a full width at half maximum of approximately $0.26~\mu$m. The detection analysis uses its resolved spectral shape. The band is recorded over $7.8$--$13~\mu$m at one sampling, $0.1~\mu$m ($R_\mathrm{spec}\approx80$--$130$; 47 elements, the photon-saturated O$_3$ core at $9.3$--$10.0~\mu$m excluded). Its $7.8$--$9.3~\mu$m core, the trace-gas retrieval range of Sect.~\ref{sec:solution_tracegas} at the same sampling (15 elements), is the minimal configuration that covers the silica peak together with the O$_3$ shoulder it sits on; the long-wavelength half adds the sulfate structure and the bands of the alternative injection materials (Sect.~\ref{sec:materials}). Each element is evaluated as a boxcar average. The averaging matters only near the sharp reststrahlen peak, where the visible/NIR channels change by less than $1\,\%$. The per-Tg extinction collected by the reference element at $8.80~\mu$m is $\approx6.3\!\times\!10^{-7}~\text{m}^{-1}\,\text{Tg}^{-1}$ at the $0.1$-$\mu$m element against $\approx5.0\!\times\!10^{-7}$ at $0.25~\mu$m ($\approx6.7\times10^{-7}$ monochromatic). Figure~\ref{fig:spectral_shapes_hires} shows the spectral context.

\subsection{The sulfate side, its microphysics, optics and floors}
\label{sec:rho_prior}

The sulfate density and temperature enter the retrieval only through the laboratory optics of the two components. With both amplitudes free, only the shape of the optics remains, which we bracket directly. Replacing the calibrated Lund-Myhre $65$~wt\,\%, $223$-K member by the Biermann $70$~wt\,\%, $215$-K tabulation leaves the band threshold at $\approx0.117$~Tg. The post--Hunga Tonga calibration, a different member ($72$~wt\,\%, $213$~K) \emph{and} a different mode split, gives $\approx0.117$~Tg. The background loading moves the band by less than $1\,\%$ from $\mathrm{SAOD}_{525}=0.003$ to $0.010$.

The discrepancy floors are the sensitive ingredient. Doubling or halving them yields $\approx0.193$ and $\approx0.078$~Tg for the band, and replacing their measured wavelength dependence with a uniform level equal to the $8.80$-$\mu$m value yields $\approx0.105$~Tg. Their correlation matters as well. A constant offset common to all mid-infrared elements, added as a free nuisance parameter, leaves the band at $\approx0.117$~Tg, because its long-wavelength half separates a gray pedestal from the coarse sulfate mode (Appendix~\ref{app:fisher_rosters}). This test bounds a gray error only. An error component parallel to the silica template adds directly to the amplitude variance and is not bounded by the offset test; the exponential spectral-correlation rows of Table~\ref{tab:robust_summary} and the vertically coherent database term of Appendix~\ref{app:tracegas_geometry} are the two other covariance modes tested. Whether the measured floors carry such a common mode is a question for the flight instrument's calibration; the ACE-FTS atlas gives no evidence for one at the $8.80$-$\mu$m element (Appendix~\ref{app:acefloor}).

The most consequential background-side result is the enlarged family. Freeing a third sulfate mode (its amplitude, median radius and width, ten aerosol parameters) raises the band threshold to $\approx0.175$~Tg, and adding the second laboratory optics member as a free amplitude (eight aerosol parameters) gives $\approx0.130$~Tg. The threshold is set by the silica component orthogonal to the nuisance span, so a wider family can only raise it.

\subsection{The silica side, its size distribution, optics and coagulation}
\label{sec:res_psd}
\label{sec:ri_sens}
\label{sec:agglomerate}

Size distribution and sulfate coating are the major target-side sensitivities. Broadening the nominal \citet{Segev2026} dispersion ($r_\text{med}=268$~nm, $\sigma_\text{psd}=1.31$) smears the reststrahlen resonance into a wider, red-shifted composite. It raises the band threshold to $\approx0.128$~Tg at a width of $1.5$ and $\approx0.198$~Tg at $1.8$. A larger median radius acts the same way, with $\approx0.117$~Tg at $150$~nm and $\approx0.180$~Tg at $600$~nm for the band. The whole band is less exposed than its core because it records the signal a broadened or shifted peak moves into neighbouring elements. No re-tuning of the band is needed, since the monochromatic extinction peak sits at $\approx8.80~\mu$m for the nominal radius and moves only from $\approx8.79$ to $\approx8.84~\mu$m as $r_\text{med}$ ranges over $150$--$600$~nm, because it is anchored to the silica material resonance rather than to a size parameter.

Replacing the adopted Kitamura+Popova optical constants (Appendix~\ref{app:forward}) with the \citet{Franta2016} tabulation raises the band threshold from $\approx0.116$ to $\approx0.135$~Tg. This is small against the swing from $\approx1.7$ to $\approx12.3$~Tg of the visible/NIR-only $N_\mathrm{ch}=16$ threshold between the same two datasets (Sect.~\ref{sec:problem}), which is the deeper reason the design is anchored to the reststrahlen band. Coagulation, represented after \citet{Lederer2026} by the equilibrium mass fractions of agglomerates containing $N_\mathrm{mon}$ monomers, with the agglomerates treated as volume-equivalent spheres ($r_\text{med}\to268\,N_\mathrm{mon}^{1/3}$~nm; their Fig.~2, $1$ and $8$~Tg\,yr$^{-1}$), moves the band threshold to $\approx0.117$ and $\approx0.120$~Tg, because the reststrahlen extinction per teragram is nearly size-independent.

A sulfuric-acid shell of the background's own member on each silica core (Bohren--Huffman coated-sphere optics, validated against the homogeneous Mie code to $5\times10^{-5}$) shifts the monochromatic peak by at most $0.13~\mu$m for sulfate masses up to three times the silica mass. Per teragram of silica it raises the band threshold to $\approx0.144$~Tg at a sulfate mass of one tenth of the silica mass and $\approx0.196$~Tg at three tenths, and to $\approx0.304$ and $\approx0.352$~Tg at one and three times the silica mass (Table~\ref{tab:coating_scans}), because the shell's own $8$--$9~\mu$m sulfate absorption and the grayer visible/NIR extinction of the larger particle are partly absorbed by the free background. How much sulfate an injected particle acquires over its residence is a microphysical question outside this paper \citep{Vattioni2023}. The coating scan tests prescribed shell masses rather than predicting coating rates or bounding the microphysical uncertainty.

A calcium-carbonate core inside an amorphous-silica shell, the composite design, is quoted per teragram of total particle mass with the outer radius at the reference dispersion (Table~\ref{tab:coating_scans}). The pure calcite particle gives $\approx0.40$~Tg and the pure silica particle $\approx0.116$~Tg. A thin silica shell does not help. At silica volume fractions of $0.25$ and $0.5$ the band threshold is $\approx0.46$ and $\approx0.49$~Tg, because the resonance of a thin shell is a surface mode shifted to $\approx9.0$--$9.2~\mu$m, onto the ozone shoulder, while the shell's mass dilutes the calcite $\nu_2$ band at $11.4~\mu$m that carries the detection. Only when the shell holds most of the particle volume does the threshold fall ($\approx0.36$~Tg at a fraction of $0.75$). For a composite particle the threshold therefore lies near or above the core material's, and the core's far-infrared lattice band (Appendix~\ref{app:secondband}) rather than the shell's $8.80~\mu$m band would be the lever. The calcite core enters through the orientation-averaged optics inside the isotropic coated-sphere formula, a Rayleigh-limit approximation whose error beyond that limit is not quantified.

\begin{table*}[t]
\centering
\caption{Coated-sphere tests (Bohren--Huffman coated-sphere optics; the adopted joint retrieval of Table~\ref{tab:error_budget}, $z=20$~km, six background parameters free). The top block describes a sulfuric-acid shell of the calibrated background's member on each silica core, the sulfate mass $\mu$ times the silica mass; the threshold is per teragram of \emph{silica}. The bottom block describes a calcium-carbonate core inside an amorphous-silica shell with the outer radius at the reference dispersion ($r_\text{med}=268$~nm, $\sigma_\text{psd}=1.31$), $f_\text{sil}$ the silica volume fraction; the threshold is per teragram of \emph{total particle mass}; the calcite core enters through the orientation-averaged optics of Appendix~\ref{sec:uniaxial_optics}, a Rayleigh-limit approximation for an anisotropic core inside the isotropic coated-sphere formula, whose error beyond the Rayleigh limit is not quantified (Appendix~\ref{sec:uniaxial_optics}). Shell thickness at the median radius; peak is the monochromatic extinction peak in $8.3$--$9.3~\mu$m. All entries except $\mu$ and $f_\text{sil}$ are rounded model results.}
\label{tab:coating_scans}
\small
\begin{tabular}{lccccc}
\toprule
\multicolumn{6}{l}{Sulfate shell on silica (threshold per Tg of silica)} \\
$\mu$ (sulfate/silica mass) & 0 & 0.1 & 0.3 & 1 & 3 \\
\midrule
Shell at $r_\text{med}$ [nm] & 0 & 12 & 32 & 89 & 190 \\
Peak [$\mu$m] & 8.80 & 8.82 & 8.85 & 8.90 & 8.93 \\
Band $M_{\min}^{(3\sigma)}$ [Tg] & 0.116 & 0.144 & 0.196 & 0.304 & 0.352 \\
\midrule
\multicolumn{6}{l}{Calcite core in a silica shell (threshold per Tg of particle mass)} \\
$f_\text{sil}$ (silica volume fraction) & 0 & 0.25 & 0.5 & 0.75 & 1 \\
\midrule
Shell at $r_\text{med}$ [nm] & 0 & 25 & 55 & 99 & 268 \\
Silica mass fraction & 0 & 0.21 & 0.45 & 0.71 & 1 \\
Peak [$\mu$m] & -- & 9.17 & 9.07 & 8.97 & 8.80 \\
Band $M_{\min}^{(3\sigma)}$ [Tg] & 0.40 & 0.46 & 0.49 & 0.36 & 0.116 \\
\bottomrule
\end{tabular}
\end{table*}

\subsubsection{Coagulation and dilution conventions}
Agglomerates are a feature of sustained injection. In the equilibrium distributions of \citet{Lederer2026}, $\approx11\,\%$ of the mass is in agglomerates at $1$~Tg\,yr$^{-1}$ and $\approx41\,\%$ at $8$~Tg\,yr$^{-1}$, and treating them as volume-equivalent spheres moves the thresholds by at most $4\,\%$ (Table~\ref{tab:robust_summary}). This tests the optical effect of those prescribed distributions, not the uncertainty in their formation rate. The agglomeration state is itself weakly readable. With a mixing parameter $a_\mathrm{agg}$ from the monomer spectrum ($a_\mathrm{agg}=0$) to the $8$-Tg\,yr$^{-1}$ equilibrium spectrum ($a_\mathrm{agg}=1$) added to the joint retrieval, its standard deviation is $\sigma_{a_\mathrm{agg}}\approx0.98/M$ for the band, with $M$ the per-shell silica mass in Tg, so the state is read at about $1\sigma$ per teragram. The release concentration and dilution history, which decide whether isolated particles or agglomerates reach the sampled layer, are not modeled here.

\subsection{Instrument noise and measurement altitude}
\label{sec:scalings_computed}

Two instrument-side dependences remain. First, the visible/NIR noise is irrelevant to the threshold. Scaling the triplet's fractional errors and its $\mathrm{SNR}=2000$ floor together by $c_\mathrm{vis}=0.5$--$4$ moves the band threshold by less than one per cent, because the triplet's job is to fix the directions of the background, which its colour does at any of these noise levels, while the silica constraint is carried by the mid-infrared band. Second, the measurement altitude. The constant-mixing-ratio layer puts more silica per unit volume where the air is denser, and the spectroscopic terms shrink as the path clears the ozone maximum. With the spectroscopic terms re-evaluated at each tangent and the discrepancy term held at its $19$--$22$-km level, the band goes from $\approx0.078$~Tg at $16.5$~km to $\approx0.187$~Tg at $23.5$~km, a factor $\approx1.12$ per kilometer below $20$~km and $\approx1.15$ above it. With the discrepancy term at its measured altitude bins the $16.5$-km value is $\approx0.18$~Tg and the $23.5$-km value $\approx0.14$~Tg (Table~\ref{tab:altitude_scan}).

\begin{table}[t]
\caption{Single-sounding threshold $M_{\min}^{(3\sigma)}$ against the tangent altitude for the $7.8$--$13~\mu$m band (triplet, six background parameters free beside the silica amplitude, calibrated undisturbed background). The adopted model uses the joint retrieval of Table~\ref{tab:error_budget} re-evaluated at each tangent, with the discrepancy term constant with altitude (in parentheses, scaled by the measured $16$--$19$ and $22$--$25$-km bins of Appendix~\ref{app:acefloor}). All thresholds are rounded model results.}
\label{tab:altitude_scan}
\centering
\small
\begin{tabular}{cc}
\toprule
$z$ [km] & Band, adopted [Tg] \\
\midrule
$16.5$ & 0.078 (0.179) \\
$18$ & 0.092 (0.224) \\
$20$ & 0.116 (0.116) \\
$22$ & 0.151 (0.116) \\
$23.5$ & 0.187 (0.142) \\
\bottomrule
\end{tabular}
\end{table}

With the discrepancy term held constant, measuring lower in the stratosphere therefore improves the single-sounding threshold by roughly a factor $1.5$ over $3.5$ kilometres, which is what makes the lower tangent bins of Sect.~\ref{sec:2d} valuable for a plume whose core sits at $20$--$21$~km. With the measured altitude bins of the discrepancy term, the gain below $19$~km disappears.

\subsection{From precision to an alarm level}
\label{sec:design_far}

The $3\sigma$ sensitivity is a precision metric, not a decision rule. A monitor searching every sounding and height bin makes many trials. For $361{,}350$ searches per year, a Gaussian cutoff of $\approx4.54\sigma$ gives one expected false alarm per year. Using the design variance alone, this corresponds to about $\approx0.18$~Tg. A true signal at the $3\sigma$ sensitivity exceeds the cutoff in only about $6\,\%$ of trials, and $90\,\%$ completeness is reached at $\approx0.23$~Tg. The annual figure is an expected count under the stated Gaussian model. It does not require independent trials, whereas the probability of at least one false alarm does.

Each sounding fits its sulfate background anew, so no background template is subtracted. Decisions must instead be referred to the null level of the same estimator, which drifts slowly in the ACE-FTS record (Sect.~\ref{sec:scisat_nulltest}). How to forecast that level and how to calibrate the extreme tail and a persistence rule are left to future work. Operational monitoring therefore needs calibrated false-alarm rates, detection probabilities, and sampling in addition to precision.

\section{Uniaxial materials and the far-infrared extension}
\label{app:materials_optics}

This appendix presents the optical treatment of the three uniaxial candidate materials, their source conventions and threshold comparison, the sensitivity of the comparison to the optical constants, and the optional far-infrared extension. It supports Sect.~\ref{sec:materials}.

\subsection{Optical constants of the uniaxial materials}
\label{sec:uniaxial_optics}

The three alternative materials of Sect.~\ref{sec:materials} are uniaxial. In the electrostatic (Rayleigh) limit, a sphere whose dielectric tensor has principal relative permittivities $\varepsilon_j$, with $j$ indexing its axes and $r$ its radius, has a diagonal polarizability tensor $\alpha_{\mathrm{pol},j}=4\pi r^{3}F_j$ with dimensionless factor $F_j=(\varepsilon_j-1)/(\varepsilon_j+2)$ \citep[Sect.~5.6]{BohrenHuffman1983}. Here $\mathrm{Im}$ denotes the imaginary part, and subscripts $o,e$ denote ordinary and extraordinary axes. For randomly oriented particles in an unpolarized beam, each axis is sampled with probability one third, so the ensemble absorption is set by $\mathrm{Im}(2F_o+F_e)/3$ and the ensemble scattering by $(2|F_o|^2+|F_e|^2)/3$; \citet[Sect.~8.2]{BohrenHuffman1983} average the cross sections in this way for spheres small compared with the wavelength and do not extend the rule to arbitrary size.

The forward model enters each material through the effective index whose Clausius--Mossotti factor equals the mean polarizability $(2F_o+F_e)/3$. This reproduces the Rayleigh absorption exactly. It does not reproduce the Rayleigh scattering, whose factor it replaces with $|(2F_o+F_e)/3|^2$, smaller than the orientation average by $2|F_o-F_e|^2/9$. At the band peaks the shortfall is $\approx46\,\%$ (calcite, $11.4~\mu$m), $\approx36\,\%$ (dolomite, $11.3~\mu$m) and $\approx54\,\%$ (alumina, $12.9~\mu$m) of the true Rayleigh scattering factor.

On the reference size distribution, the consequence is small because the bands are absorption features. Integrated over the distribution, scattering is $\approx3.2$, $\approx2.3$ and $\approx2.2\,\%$ of the extinction at the three peaks under the effective index and $\approx6.2$, $\approx3.9$ and $\approx5.3\,\%$ under the cross-section average $(2\sigma_o+\sigma_e)/3$, with $\sigma_o$ and $\sigma_e$ the ordinary- and extraordinary-ray extinction cross sections, of Mie calculations with each ray index, which carries the Rayleigh scattering exactly; the two prescriptions differ in the peak extinction by $\approx8.8$, $\approx0.1$ and $\approx3.6\,\%$. In the calcite band's weak elements, where scattering is up to $59\,\%$ of a small extinction, the two differ by up to $36\,\%$ in the extinction, which the fit does not weight.

Neither prescription is exact beyond the Rayleigh regime, which the reference distribution reaches, and the difference between them is a model-sensitivity comparison. The anisotropic approximation error beyond the Rayleigh limit is therefore left unquantified, and the thresholds of the three uniaxial materials carry that unquantified uncertainty.

\label{app:materials}
\subsubsection{Material assumptions and source conventions}
The constants are the tabulations of \citet{Long1993} (calcite, Lorentz-oscillator fits evaluated from $0.1$ to $1000~\mu$m), \citet{Querry1987} (dolomite, extended flat through the visible at the handbook indices; \citealp{HandbookMineralogy}) and \citet{Querry1985} (alumina), all room-temperature laboratory data (Table~\ref{tab:optical_provenance}), with densities $2710$, $2860$ and $3980$~kg\,m$^{-3}$ \citep{HandbookMineralogy}. Because no material-specific stratospheric size distribution exists for any of them, all three reuse the silica reference distribution ($r_\text{med}=268$~nm, $\sigma_\text{psd}=1.31$).

The threshold is the calculation of Sect.~\ref{sec:solution_threshold} with the material in place of silica, the triplet plus the $7.8$--$13~\mu$m band with its measured per-element floors and the six background parameters free.

\subsubsection{Baseline comparison and optical perturbations}
The ranking follows from where each resonance falls. The carbonates bring their $\nu_2$ out-of-plane bends, calcite at $11.4$ and dolomite at $11.3~\mu$m, into the atmospheric window, where HNO$_3$ and CFC absorption can interfere; their stronger bands at $6.4$--$6.9$ and $13.7$--$14.0~\mu$m lie under the H$_2$O and CO$_2$ bands. Alumina brings the surface-mode peak of its phonon complex at $12.9~\mu$m, in the gap between the O$_3$ and CO$_2$ bands; the $13.25~\mu$m edge of the band catches it.

The carbonate peaks carry a sixth (calcite) and a twelfth (dolomite) of silica's $8.80~\mu$m extinction per teragram ($\approx1.0$ and $\approx0.5\times10^{-7}$ against $\approx6.2\times10^{-7}$~m$^{-1}$) and alumina's half ($\approx3.1\times10^{-7}$~m$^{-1}$ at the $12.9~\mu$m element), and the thresholds follow, though not proportionally. Alumina pays for the large floors at the long-wave edge of the band ($\approx10.5\times10^{-3}$~OD at $13.2~\mu$m) and for a broad mode whose shape resembles the coarse-mode sulfate continuum.

Their sensitivity to the optical constants is not uniform. Under the adopted model, shifting each material's tabulation by $\pm0.05~\mu$m and scaling its imaginary index by $\pm20\,\%$ across the band give threshold envelopes of $\approx0.116$--$0.182$~Tg for silica, $\approx0.167$--$0.36$~Tg for alumina, $\approx0.32$--$0.47$~Tg for calcite and $\approx0.32$--$0.77$~Tg for dolomite. Dolomite is the most sensitive, a $20\,\%$ stronger imaginary index lowering its threshold from $\approx0.77$ to $\approx0.32$~Tg, and alumina follows, because the strength and position of its surface mode depend on where the real part of the dielectric function crosses $-2$. Silica remains below both carbonates under all perturbations. The alumina envelope overlaps those of silica and calcite, and the two carbonate envelopes overlap, so the ordering among alumina, calcite and dolomite is not resolved by the present constants.

The $7.8$--$9.3~\mu$m range around the silica peak contains no band of the three alternatives and has very poor sensitivity to them. The full band gives the instrument a resonance for each of the four computed materials. Table~\ref{tab:materials_comparison} collects the material thresholds.

\begin{table*}[tp]
\centering
\caption{Alternative materials through the baseline design ($z=20$~km, marginalized $3\sigma$ single-sounding threshold for the same $1$~Tg-normalized layer at the silica detection PSD; calibrated two-component background with the six sulfate parameters and the material's amplitude fitted; triplet plus the $7.8$--$13~\mu$m band at $0.1~\mu$m sampling). ``Adopted model'' is the joint retrieval under the measurement model of Table~\ref{tab:error_budget}. The uniaxial materials enter through the orientation-averaged polarizability (Sect.~\ref{sec:materials}), whose error beyond the Rayleigh limit is not quantified (Appendix~\ref{sec:uniaxial_optics}). $\lambda_\text{peak}$ and $\alpha_\text{peak}$ are the material's strongest resonance inside the band (the band-grid element nearest it) and its extinction per Tg at $20$~km (for silica, the $8.80$-$\mu$m element, on which the design grid is centered). Appendix~\ref{sec:uniaxial_optics} discusses the material comparison. The $\alpha_\text{peak}$ and threshold entries are rounded model results.}
\label{tab:materials_comparison}
\footnotesize
\begin{tabular}{lccc}
\toprule
Material & $\lambda_\text{peak}$ & $\alpha_\text{peak}$ & design band, adopted model \\
 & [$\mu$m] & [$10^{-7}$~m$^{-1}$\,Tg$^{-1}$] & $M_{\min}^{(3\sigma)}$ [Tg] \\
\midrule
Silica (reference) & 8.80 & 6.3 & 0.116 \\
Calcite & 11.4 & 1.0 & 0.40 \\
Dolomite & 11.3 & 0.52 & 0.77 \\
Alumina & 12.9 & 3.2 & 0.18 \\
\bottomrule
\end{tabular}
\end{table*}

\subsection{Optional far-infrared extension}\label{app:secondband}
The far-infrared extension adds a resolved $5$-$\mu$m-wide band of $0.1$-$\mu$m elements across each material's long-wave resonance (silica $18$--$23~\mu$m, alumina $18.25$--$23.25~\mu$m, dolomite $22.5$--$27.5~\mu$m, calcite $26$--$31~\mu$m), each element carrying the calculated per-element gas-removal floor of Appendix~\ref{app:tracegas}, bounded below by the $\mathrm{SNR}=2000$ transmission floor ($\approx3.4\times10^{-9}$~m$^{-1}$), since no measured floor exists beyond the $13.3~\mu$m limit of the ACE-FTS record; every far-infrared result is repeated with the floors multiplied by $3$ and $10$.

Each material's strongest long-wave resonance lies beyond the design band, at $\approx20.4~\mu$m for silica, $\approx20.0~\mu$m for alumina, and $\approx24.6$ and $\approx28.5~\mu$m for dolomite and calcite, the carbonate lattice modes carrying $\approx2.4$ (calcite) and $\approx3.6$ times (dolomite) their $\nu_2$ peaks. Adding the $5$-$\mu$m far-infrared band to the design band under the adopted model improves the thresholds to $\approx0.037$ (silica), $\approx0.025$ (calcite), $\approx0.030$ (dolomite) and $\approx0.074$~Tg (alumina) at the calculated floors (Table~\ref{tab:materials_farir}). These gains rest on calculated rather than measured floors and on a detector not yet demonstrated at these wavelengths (Appendix~\ref{app:radiometry}), remain a scenario, and erode quickly.

With the floors three times higher, the combined thresholds are $\approx0.082$, $\approx0.074$, $\approx0.089$ and $\approx0.118$~Tg, and $\approx0.110$, $\approx0.20$, $\approx0.25$ and $\approx0.141$~Tg at ten times, where the far infrared adds $\approx5\,\%$ for silica; the far-infrared-only column does not involve the design band and is unchanged.

The far-infrared band works best beside the $7.8$--$13~\mu$m band, which pins the coarse sulfate mode from the other side of its smooth long-wave continuum, so the combined thresholds saturate at the design-band value as the far-infrared floors degrade, while the far-infrared-only thresholds scale almost linearly with them. Three qualifications keep the far-infrared columns indicative.

The per-element floors, set by the H$_2$O rotation forest and the HNO$_3$ $\nu_9$ band, reach the transmission floor only between the H$_2$O lines; the sulfate member optics end at $26~\mu$m, so the calcite row extrapolates the background optics; and the limb's own thermal emission is $\approx1.1$ times the co-retrieval floor at $20.4~\mu$m, so it must be carried in the forward model, where a $10\,\%$ model leaves $\le0.2$ times the floor at every far-infrared element.

Whether an instrument reaches the calculated floors at these wavelengths is a detector trade-off to be demonstrated at the required wavelength and noise, between cooled photon detectors (extrinsic silicon at $6$--$7$~K) and uncooled thermal detectors (Appendix~\ref{app:radiometry}); the sensitivity of each result to the floor is reported alongside for that reason.

\begin{table*}[tp]
\centering
\caption{The far-infrared extension of Table~\ref{tab:materials_comparison}, comprising a $5$-$\mu$m-wide band of $0.1~\mu$m elements (range listed), with the range of the calculated per-element gas-removal floors (the median element of every band sits at the lower bound, the $\mathrm{SNR}=2000$ floor). ``Far-infrared only'' is that band with the triplet and without the design band; the combined column adds it to the design band under the measurement model of Table~\ref{tab:error_budget}, every row in the per-shell convention of Sect.~\ref{sec:problem}. Brackets give the values for far-infrared floors $3\times$ and $10\times$ the calculated ones. The far-infrared floors are calculated, not measured, and the far-infrared elements carry no empirical residual term. The floor and threshold entries are rounded model results.}
\label{tab:materials_farir}
\footnotesize
\begin{tabular}{lcccc}
\toprule
Material & far-infrared band & far-infrared floor & far-infrared only & band + far-infrared, adopted model \\
 & [$\mu$m] & [$10^{-8}$~m$^{-1}$] & $M_{\min}^{(3\sigma)}$ [Tg] & $M_{\min}^{(3\sigma)}$ [Tg] \\
\midrule
Silica (reference) & 18--23 & 0.34--8.1 & 0.047 [0.14, 0.47] & 0.037 [0.082, 0.110] \\
Calcite & 26--31 & 0.34--256 & 0.037 [0.11, 0.37] & 0.025 [0.074, 0.20] \\
Dolomite & 22.5--27.5 & 0.34--29 & 0.062 [0.19, 0.62] & 0.030 [0.089, 0.25] \\
Alumina & 18.25--23.25 & 0.34--6.3 & 0.10 [0.31, 1.0] & 0.074 [0.118, 0.141] \\
\bottomrule
\end{tabular}
\end{table*}

Detector requirements and thermal-emission terms are specified in Appendix~\ref{sec:mir_detectors}. No empirical residual floor is measured beyond the ACE-FTS spectral limit.
\section{Spatial sensitivity and sampling}\label{app:spatial}

This appendix specifies the transport field and the calculations behind Sect.~\ref{sec:2d}. It covers chord weighting and vertical response, dependence on background amplitude, latitude and altitude scenarios, and campaign inference.

\subsection{Transport field and declared model level}
We use the steady-state zonal-mean silica field of the two-dimensional transport model of \citet{Lederer2026} for a realistic sustained-injection scenario, continuous injection of particles of $0.5~\mu$m diameter at equal rates at $\pm41^\circ$ and $51$~hPa ($\approx\!20.5$~km). The scenario excludes coagulation and has a steady-state lifetime of $\approx1.1$~yr. We compare detectability at the \emph{same total resident mass} as the homogeneous case. We fold in the occultation sampling of realistic orbits \mbox{\citep{COESA1976}}.

The realization is the yearly-mean mass-mixing-ratio field of the model's last twelve months on its $2^\circ$ latitude and 50-level pressure grid, for the two injection latitudes summed at equal rates (the transport is linear; lifetimes $\approx1.148$ and $\approx1.077$~yr, resident mass $\approx22.2$~Tg for $2\times10^{10}$~kg\,yr$^{-1}$). Pressure levels are converted to altitude using the United States Standard Atmosphere. The field is scaled linearly to the quoted resident mass without vertical interpolation. Every fixed-level number in this section refers to the model level at $51.4$~hPa, $20.47$~km, which we call the $20.5$-km level. The core at the injection latitude is this one level.

The enhancement $f_\mathrm{spatial}$ of Eq.~(\ref{eq:f_def}), the dimensionless ratio of the local silica mass density to that of the homogeneous layer of equal total mass, is $\approx3.80$ on it over the northern core,  $\approx1.86$ on the level below ($19.6$~km) and $\approx0.25$ on the level above ($21.4$~km), so the material occupies the $0.9$-km-thick injection level and sediments downward. Over the southern core the three values are $\approx3.07$, $\approx1.80$ and $\approx0.38$.

The maps are evaluated under the measurement model of Table~\ref{tab:error_budget} at every tangent height. The joint retrieval is re-evaluated at each tangent using the background amplitude and the ozone load at that latitude in the forward model. The silica is the $20$-km reference spectrum placed in the tangent shell (the per-shell convention of Sect.~\ref{sec:problem}). The discrepancy term is either held at its $19$--$22$-km level, as stated in the model, or scaled by the measured altitude bins in Appendix~\ref{app:acefloor}.

We compare a reference-atmosphere gas budget with a budget rescaled using the available ACE-FTS ozone observations. The second case tests the sensitivity to the assumed gas load. Its extension beyond the measured latitude--season sample is a scenario assumption and should not be read as year-round empirical validation.

Campaign gains also assume that the selected spatial signal pattern is appropriate and that the errors combined in the matched filter are independent as stated. We report these gains separately from the single-sounding thresholds and from the mission's latitude coverage.

\subsection{Chord weighting and vertical response}
With Eq.~(\ref{eq:f_def}), the local per-Tg extinction is exactly $f_\mathrm{spatial}(\phi,z)$ times the homogeneous value at the $z_a=20$~km reference. On the $20.5$-km level the enhancement reaches $f_\mathrm{spatial}\approx3.80$ over the northern injection latitude and $\approx3.07$ over the southern one, where the threshold is $\approx0.037$~Tg (Fig.~\ref{fig:2d_mass_contours}a). The core values below are for the northern core; poleward of the cores the layer subsides, so that on the same level $f_\mathrm{spatial}$ falls to $\approx0.23$--$0.29$ at the poles. The column alone would put the peak near $1.6$, so most of the gain is vertical.

Two approximations of the local treatment were quantified. A solar-occultation ray tangent at the $20.5$-km level traverses the layer over $\pm250$~km, $\pm2.3^\circ$ of latitude for a meridional line of sight. Weighting $f_\mathrm{spatial}$ along the chord with the onion-peel shell weights changes the core enhancement by $\approx-1.5\,\%$ in that worst case and by less than $0.3\,\%$ elsewhere. A zonal line of sight sees no gradient. The vertical response matters more, because the core is one level thick.

A triangular response of $1$~km full width reduces the core enhancement to $\approx0.86$ of its value and a $2$-km response to $\approx0.73$, raising the core threshold by $\approx16$ and $\approx37\,\%$ (Sect.~\ref{sec:design}).

\subsection{Background-amplitude dependence}
\label{sec:2d_invariance}
The sulfate background is latitude- and altitude-dependent (the GloSSAC $525$-nm extinction at $20$~km is $\approx0.73$--$1.11$ of its $20$--$25^\circ$N anchor across latitudes), but this barely moves the per-latitude threshold. At a latitude with background amplitude $b_\mathrm{bg}(\phi,z)$, the six background columns of the Jacobian scale together, so the subspace they span is unchanged, the fractional visible/NIR errors scale with the same factor, and the mid-infrared floors, the absolute systematics that dominate the fit, do not move. Scanning $b_\mathrm{bg}=0.25$--$4$ at $20$~km changes the band threshold by at most $1.8\,\%$, and across the GloSSAC latitudes of the undisturbed epoch the homogeneous-layer band threshold varies by less than $0.1\,\%$.

In Eq.~(\ref{eq:2d_master}), $\sigma_{A_\text{sil}}$ is the marginalized bound of Sect.~\ref{sec:solution_threshold} with the local background and noise model and $f_\mathrm{spatial}(\phi,z)$ the enhancement of Eq.~(\ref{eq:f_def}). At $20$~km, the post--Hunga Tonga microphysics bracket moves the band threshold by less than $1\,\%$ (Table~\ref{tab:robust_summary}).

\subsection{Latitude and altitude scenarios}\label{app:spatial_scenarios}
On the $20.5$-km level Eq.~(\ref{eq:2d_master}) reduces to $M_{\min}^{(3\sigma)}(\phi)\approx M_{\min}^{(3\sigma),\text{1D}}/f_\mathrm{spatial}(\phi)$ with $\approx0.115$~Tg for the band on that level ($\approx0.116$~Tg at the $20$-km reference of Sect.~\ref{sec:solution}; the spectroscopic terms are $\approx2\,\%$ lower half a kilometre higher) (Fig.~\ref{fig:2d_mass_contours}b, dotted). The latitude bins below $0.1$~Tg on that level cover $\approx88\,\%$ of the area, and the threshold rises to $\approx0.40$~Tg at $89^\circ$N, where the layer has subsided beneath it.

\textit{Altitude dependence.} Per unit of local silica concentration the threshold depends on tangent altitude only through the noise model, and for the visible/NIR triplet neither the fractional errors nor the $\mathrm{SNR}=2000$ floor moves it measurably. 

The measured ACE-FTS floors of Appendix~\ref{app:acefloor} are $\approx3.40$ and $\approx0.67$ times the $19$--$22$~km value in the $16$--$19$ and $22$--$25$~km bins. The $16$--$19$~km bin is the one closest to the tropopause ($115$ against $143$ occultations), so we carry both the constant and the altitude-scaled discrepancy term.

Under the adopted model, the per-shell threshold in $20$-km units, with the spectroscopic terms re-evaluated at each tangent and the discrepancy term held at its $19$--$22$-km level, is $\approx19\,\%$ above the $20$-km value at $12$--$16$~km and $\approx9$ and $\approx15\,\%$ below it at $24$ and $28$~km. With the discrepancy term at its measured bins, it is $\approx2.7$ times the $20$-km value below $19$~km and $\approx0.72$ of it above $22$~km.

Combining the altitude-resolved noise model with the local enhancement $f_\mathrm{spatial}(\phi,z)$ maps the single-sounding sensitivity over the meridional plane (Fig.~\ref{fig:2d_mass_contours}a) and singles out the best tangent bin per latitude (Fig.~\ref{fig:2d_mass_contours}b). On the fixed level, the threshold runs from $\approx0.030$ to $\approx0.50$~Tg and is below $0.1$~Tg over $61^\circ$S--$61^\circ$N ($\approx69\,\%$ of the latitude bins). The best height brings $\approx98\,\%$ of the bins below $0.1$~Tg with the discrepancy term constant with altitude and $\approx77\,\%$ with the term at its measured altitude bins, and the largest best-height threshold is then $\approx0.10$ and $\approx0.21$~Tg. The optimal altitude descends from $20.5$~km to $\sim\!16$~km poleward of $70^\circ$ as the layer subsides. This is where the measured altitude bins matter.

Bins below $12$~km are excluded as cirrus-contaminated, and tropopause obscuration flags only tropical bins below $\sim\!17$~km.

The same injection placed at $103$~hPa ($\approx\!16$~km) blinds the $20.5$-km level (best $\approx2.2$~Tg), while bins near $16$~km recover $\approx0.015$~Tg at the cores, or $\approx0.034$~Tg with the discrepancy term at its measured altitude bins.

The maps above use the United States standard ozone profile at every latitude (Appendix~\ref{app:forward}). The ACE-FTS v5.2 ozone retrievals of the occultations of Sect.~\ref{sec:demo} \citep{ace_v52_residual_data} give the slant $\tau_{\text{O}_3}$ above a $20$-km tangent as $\approx0.92$ of the United States standard value at $20$--$25^\circ$N and $\approx0.94$ at $35$--$55^\circ$N in summer, but $\approx0.50$ inside the Antarctic vortex in August--September. The ozone layer is thinner in the tropics, and the measured load reflects this. At $20$--$25^\circ$N the ratio runs from $\approx0.69$ at a $16$-km tangent to $\approx1.23$ at $24$~km, close to the tropical reference atmosphere of the same AFGL set ($\approx0.72$ and $\approx1.16$). With the measured ozone load in the forward model, which changes the gas optical depth, the line responses, and the radiometric term but not the discrepancy term, the $20$-km thresholds move by $\approx-0.6\,\%$ outside the vortex and $\approx-4\,\%$ inside it.

We re-run the map with this load, applied symmetrically in latitude, interpolated between the three sample latitudes and held constant beyond them. The seasonal samples are taken to stand for the whole year. The plume core stays at $\approx0.030$~Tg, the fixed-level range becomes $\approx0.030$--$0.48$~Tg, the fixed-level coverage stays at $\approx69\,\%$ of the bins, the best-height coverage rises from $\approx98$ to $100\,\%$ ($\approx77$ to $\approx78\,\%$ with the measured altitude bins), and the independent-error campaign gains move from $\approx1.90$/$\approx1.57$ to $\approx1.90$/$\approx1.56$. The measured ozone load therefore matters little once the discrepancy term, rather than gas removal, determines the sensitivity; outside the sampled latitudes and seasons, it remains an assumption.

The full-spectrum null test of Sect.~\ref{sec:demo} gives the same picture. The same fit gives $\sigma(M)\approx0.026$~Tg at $20.5$~km at $20$--$25^\circ$N and $\approx0.018$~Tg both at $35$--$55^\circ$N and inside the vortex. 

\subsection{Campaign inference}\label{app:spatial_campaign}
Let $e$ label an occultation event at latitude $\phi_e$, and $\sigma_M^\mathrm{camp}$ denote the standard deviation of the campaign mass estimate (superscript 1D refers to the homogeneous reference). The local mass standard deviation for event $e$ is $\sigma_{M,e}\equiv\sigma_{A_\text{sil}}(b_\mathrm{bg}(\phi_e))$ in Tg, evaluated with the six background parameters free. We combine a year of simulated occultation events with a matched filter in latitude. For independent events, the matched-filter campaign uncertainty and gain are

\begin{equation}
\sigma_{M}^\text{camp}
=\Bigl[\sum_e f_\mathrm{spatial}^2(\phi_e)\,/\,\sigma_{M,e}^2\Bigr]^{-1/2},
\qquad
\text{gain} = \frac{\sigma_M^\text{camp,\,1D}}{\sigma_M^\text{camp}}
= \sqrt{\frac{\sum_e f_\mathrm{spatial}^2(\phi_e)/\sigma_{M,e}^2}{\sum_e 1/\sigma_{M,e}^2}},
\label{eq:matched_filter}
\end{equation}

with a year-one campaign gain over the homogeneous layer of $\approx1.90$ for an ISS-like orbit ($51.6^\circ$, $\sim\!420$~km; $\approx30.2$ occultations per day sweeping $\pm70^\circ$) and $\approx1.57$ for a dedicated $70^\circ$ orbit ($\approx25.4$ per day, to $\pm87^\circ$), on the declared level with the entire per-event error treated as independent. These are ideal-geometry gains under that assumption, not the full campaign covariance for the adopted shared database.

\subsubsection{Shared event errors}
With a shared error component the event covariance is $C_{ee\prime}=\sigma_{\mathrm{ind},e}^2\delta_{ee\prime}+c_e c_{e\prime}$, where $\sigma_{\mathrm{ind},e}$ is the independent standard deviation of event $e$, $\delta_{ee\prime}$ is the Kronecker delta, and $c_e$ is its loading on one shared unit-variance error component. The ranking follows from where an orbit dwells, at its turning latitudes, which for the ISS-like orbit sit on the plume cores; a $70^\circ$ orbit is worse for everything equatorward of $\sim\!50^\circ$. Equation~(\ref{eq:matched_filter}) holds only for independent event errors; the general information is $\bm{f}_\mathrm{spatial}^{\top}\mathbf{C}_\text{event}^{-1}\bm{f}_\mathrm{spatial}$, where $\bm{f}_\mathrm{spatial}$ contains the event enhancements and $\mathbf C_\mathrm{event}$ has entries $C_{ee\prime}$; an error component common to all events (shared spectroscopy or calibration) does not average down. Twenty events with unit independent and unit common variance give $\sqrt{1+1/20}$, not $\sqrt{2/20}$. 

\subsubsection{Dependence on injection geometry}\label{app:spatial_geometry}
The gain belongs to this injection geometry. A single-latitude injection, with a narrower and higher core ($f_\mathrm{spatial}$ up to $9$), gains more per sounding and less per campaign. The latitude structure is therefore worth more per sounding than per campaign.

The spatial distribution itself also belongs to the injection geometry. For equal injections at $\pm1^\circ$ and $89$~hPa ($\approx17$~km), near the tropical tropopause, the same transport model concentrates the material over the equator, with $f_\mathrm{spatial}\approx6.9$ at $16.9$~km and a steady-state lifetime of $\approx0.7$~yr. With the discrepancy term constant with altitude, the best tangent bin then gives $\approx0.02$--$0.04$~Tg within $20^\circ$ of the equator and stays below $0.1$~Tg from $69^\circ$S to $73^\circ$N. With the term at its measured altitude bins, it gives $\approx0.045$--$0.099$~Tg there and stays below $0.1$~Tg only from $25^\circ$S to $19^\circ$N. The $20.5$-km level lies above most of that material and gives no better than $\approx0.25$~Tg. For the same injection at $51$~hPa, the enhancement reaches $\approx13.9$ at the equator and the threshold there falls to $\approx0.008$~Tg, but only the latitudes within $29^\circ$ of the equator stay below $0.1$~Tg.

The plume core helps a single sounding placed on it by up to $\sim\!4\times$, whereas a campaign averages that gain over the sparse, latitude-biased occultation sampling and keeps $\approx1.6$--$1.9$$\times$ of it under independent errors. This is the orbit requirement of Table~\ref{tab:design}.
\noappendix

\authorcontribution{DK conceived the study, developed the retrieval and the analysis, and wrote the paper. YL provided the transport-model simulations. AS and MS contributed to the instrument concept and to the interpretation of the results. All authors reviewed and edited the paper.} 

\competinginterests{DK, AS and YL are employed by Stardust Labs, a company that develops technology for stratospheric aerosol injection. MS declares that he has no competing interests.}

\begin{acknowledgements}
We thank Robert Yahav for comments on the manuscript. The Atmospheric Chemistry Experiment (ACE), also known as SCISAT, is a Canadian-led mission mainly supported by the Canadian Space Agency. An AI assistant was used for coding and for editing the text; the authors reviewed all results and take full responsibility for the content.
\end{acknowledgements}

\financialsupport{This research has been supported by Stardust Labs.}

\bibliographystyle{copernicus}
\bibliography{references}

\end{document}